\documentclass[12pt]{article}
\usepackage[english]{babel}
\usepackage[onehalfspacing]{setspace}
\usepackage[margin=1in]{geometry}
\usepackage{amsmath,amssymb,amsthm,mathtools}
\usepackage{enumitem}
\usepackage{hyperref}
\usepackage{booktabs}
\usepackage{microtype}
\usepackage[round,authoryear]{natbib}
\hypersetup{colorlinks=true,linkcolor=blue,citecolor=blue,urlcolor=blue}

\usepackage{tikz}
\usepackage{subcaption}
\usepackage{xcolor}
\usetikzlibrary{arrows.meta,decorations.markings}

\usepackage{mathtools,graphicx,tikz}

\usepackage{bbm}

\newcommand{\R}{\mathbb R}
\newcommand{\Z}{\mathbb Z}
\newcommand{\conv}{\operatorname{conv}}
\newcommand{\dom}{\operatorname{dom}}
\newcommand{\argmax}{\operatorname*{arg\,max}}

\newcommand{\suppp}{\operatorname{supp}_{+}}
\newcommand{\suppm}{\operatorname{supp}_{-}}
\newcommand{\aff}{\operatorname{aff}}
\newcommand{\relint}{\operatorname{relint}}

\newcommand{\BK}{\mathrm{BK}_{\Omega}}
\newcommand{\DC}{\mathrm{DC}_{\Omega}}
\newcommand{\SI}{\mathrm{USI}_{\Omega}}
\newcommand{\GS}{\mathrm{UGS}_{\Omega}}
\newcommand{\UD}{\mathrm{UD}_{\Omega}}

\newcommand{\Xomit}[1]{}

\theoremstyle{definition}
\newtheorem{definition}{Definition}

\theoremstyle{plain}
\newtheorem{lemma}{Lemma}
\newtheorem{proposition}{Proposition}
\newtheorem{theorem}{Theorem}
\newtheorem{corollary}{Corollary}

\usetikzlibrary{calc,arrows.meta}

\definecolor{roofblue}{HTML}{5A9FC3}
\definecolor{roofcyan}{HTML}{A9DCEB}
\definecolor{sunorange}{HTML}{C2611A}
\definecolor{sunyellow}{HTML}{F3C080}

\newcommand{\CubeCoordinates}{%
  \coordinate (v000) at (0,0);
  \coordinate (v100) at (1.7145,0.3939);
  \coordinate (v010) at (-1.3379,0.5161);
  \coordinate (v110) at (0.3766,0.9101);
  \coordinate (v001) at (0.0000,1.9227);
  \coordinate (v101) at (1.7145,2.3167);
  \coordinate (v011) at (-1.3379,2.4389);
  \coordinate (v111) at (0.3766,2.8328);
}

\newcommand{\CubeSkeleton}{%
  \draw[gray!55,thin]
    (v000)--(v100) (v000)--(v010) (v000)--(v001)
    (v100)--(v110) (v100)--(v101)
    (v010)--(v110) (v010)--(v011)
    (v001)--(v101) (v001)--(v011)
    (v110)--(v111) (v101)--(v111) (v011)--(v111);
}

\newcommand{\CubeVertices}{%
  \foreach \p in {v000,v100,v010,v110,v001,v101,v011,v111}
    \fill[black!55] (\p) circle (1.35pt);
}

\newcommand{\FivePointVertices}{%
  \fill[blue!70] (v000) circle (2.5pt);
  \fill[blue!70] (v001) circle (2.5pt);
  \fill[blue!70] (v010) circle (2.5pt);
  \fill[blue!70] (v011) circle (2.5pt);
  \fill[blue!70] (v111) circle (2.5pt);
}

\newcommand{\FivePointLabels}{%
  \node[below left] at (v000) {\scriptsize $000$};
  \node[left] at (v010) {\scriptsize $010$};
  \node[left] at (v011) {\scriptsize $011$};
  \node[right] at (v001) {\scriptsize $001$};
  \node[right] at (v111) {\scriptsize $111$};
}

\newcommand{\CubeAxisLabels}{%
  \node[gray!75,fill=white,inner sep=1pt] at (1.1698,0.0393) {\scriptsize $x_1$};
  \node[gray!75,fill=white,inner sep=1pt] at (-0.9494,0.1203) {\scriptsize $x_2$};
  \node[gray!75,fill=white,inner sep=1pt] at (0.4847,1.3061) {\scriptsize $x_3$};
}

 \newcommand{\SquarePyramidHull}{%
\fill[cyan!10, fill opacity=0] (v000)--(v001)--(v011)--(v010)--cycle;
 
\fill[cyan!16, fill opacity=0.2] (v000)--(v001)--(v111)--cycle;
\fill[cyan!22, fill opacity=0.2] (v001)--(v011)--(v111)--cycle;
\fill[cyan!28, fill opacity=0.2] (v011)--(v010)--(v111)--cycle;
\fill[cyan!34, fill opacity=0.2] (v010)--(v000)--(v111)--cycle;

\draw[blue!10!black]
  (v000)--(v001)--(v011)--(v010)--cycle
  (v000)--(v111) (v001)--(v111) (v011)--(v111) (v010)--(v111);
}

\title{{\large{Utility Functions, Competitive Equilibrium, and Indivisibility}}
\footnote{The first author is supported by the National Natural Science Foundation of China (NSFC No. 72573097). 
He also wishes to thank the Centre for Institution and Mechanism of the University of Macau for its financial support and hospitality.
The second author is supported by 2025-2026 CPG and UMDF grants of the University of Macau and 2016-2025 RIS grants of DERS of the University of York. This
paper was presented at the University of Macau workshop on Efficient, Incentive-Compatible and Practical Mechanism Design, 30th October 2026.
We thank several participants for their helpful comments.} 

\author{ Xu Lang\thanks{Center for Economic Research, Shandong University, Jinan, China. Email: {\it langxu1011@gmail.com}} \,\ and \,\, Zaifu Yang\thanks{Department of Economics, University of Macau, Macau. Email: {\it zaifuyang@um.edu.mo}}}

\date{}

}

\begin{document}
\maketitle

\begin{center}
November 2026
\end{center}

\noindent \textbf{Abstract:} This paper introduces utility functions for studying economies with indivisible commodities,  based on unimodular exchange systems. Such a system $\Omega$ is a finite set of primitive integer vectors in the discrete commodity space. A function is called \(\Omega\)-discrete concave if it satisfies a discrete analogue of the law of diminishing marginal utility through elements in \(\Omega\).  We establish equivalence between $\Omega$-discrete concavity, universal gross substitutes, universal single improvement, and unimodular demand types. We prove the existence of equilibrium (also with integer equilibrium prices) for every feasible integer supply and a necessity theorem for universal equilibrium existence. These functions substantially extend existing utility classes, yield rich new specifications, and have implications for welfare analysis and market design. Several applications of practical interest are provided. 



\newpage

\section{Introduction}

Utility functions serve as the basic building blocks for analyzing individual welfare, strategic behavior, and market outcomes.
A utility function represents how an agent evaluates alternative allocations and, in quasilinear environments, measures the
welfare associated with different bundles. Utility representations are central to game theory, where players' preferences over outcomes determine strategic incentives and equilibrium behavior;
see \cite{Nash1950} and \cite{FudenbergTirole1991}. Classical welfare and
general equilibrium theory show that assumptions on preferences and utility
functions are vital to the efficiency and existence of competitive
equilibria; see  \cite{Arrow1951}, \cite{ArrowDebreu1954}, and \cite{Debreu1959}. More broadly, utility functions are  primitives of microeconomic theory;
see \cite{Varian1992}, \cite{MasColellWhinstonGreen1995}, and \cite{JehleReny2011}. Demand, indirect utility, consumer surplus, and welfare gains or losses are derived from these primitives. Thus, identifying and understanding utility functions is essential not only for describing
behavior, efficiency, and equilibrium, but also for welfare analysis and the
design of market institutions.

In the study of economies with divisible commodities, convex feasible sets and concave utility functions have played a central role in establishing the existence and efficiency of competitive equilibrium. Many important commodities, however—including houses, aircraft, cars, buildings, and machinery—are inherently indivisible. Currencies and labor are commonly traded in discrete units. Even physically divisible goods, such as water and oil, are often sold in bottles and barrels as discrete units. The economic importance of indivisibilities and the analytical challenges they pose have long been recognized, notably by \citet[p.53]{KB1957} and \citet[p.36]{Debreu1959}.
With indivisible goods, feasible sets are nonconvex, demand may change discontinuously with
prices, and allocations in the convexified economy may fail to decompose into
feasible integer bundles. The standard assumptions used for divisible goods must therefore be replaced by conditions that capture the value of each bundle of indivisible goods while respecting the integer structure of feasible bundles.

A celebrated condition for equilibrium existence is the gross substitutes (GS) condition, introduced by \citet{KelsoCrawford1982} for a job matching model. The GS roughly says that when the salaries of some workers increase, a firm can continue to hire  the workers 
whose salaries have not changed. It is therefore a comparative statics restriction on
the demand generated by a valuation, rather than on primitive utility values.~\footnote{Note that utility functions are typically used for unit-demand or assignment markets; see e.g. \cite{KB1957}, \cite{SS1971}, \cite{CrawfordKnoer1981}, 
\cite{Quinzii1984}, and \cite{KanekoYamamoto1986}.}
\citet{GulStacchetti1999} introduced single improvement as a distinct condition equivalent to GS.  
This condition plays an important role in the design of dynamic auction; see \cite{GulStacchetti2000} and  \cite{Ausubel2006}.  
\citet{SunYang2006, SunYang2009} extended this approach by introducing gross substitutes and complements (GSC), a broader class of demand correspondences that accommodates both substitutes and complements. In a striking analysis, \citet{BaldwinKlemperer2019} proposed the notion of demand type to describe the primitive integer directions along which demand changes after small price perturbations. Using tropical geometry, they showed that competitive equilibrium exists for every feasible supply if and only if there is a common unimodular
demand type for all agents in the market. Their classification also reveals that there are far more classes of complements than of substitutes.

These demand-based results presuppose that each agent has a utility function generating her demand at every price vector. The existence of utilities with the required demand properties is itself a substantive question. Explicit utility specifications are also needed to calculate consumer surplus, indirect utility, and welfare gains and losses, since demand restrictions alone do not specify bundle values. We address these complementary needs by developing primitive utility functions that yield the desired demand properties, equilibrium existence, and welfare results.
For GS, this question has a definitive answer. \citet{KelsoCrawford1982} and
\citet{BeviaQuinziiSilva1999}, for example, constructed special classes of
utility functions satisfying the GS condition. A complete characterization was obtained by \citet{FujishigeYang2003}, who
showed that the demand correspondence of any utility function satisfies GS if and only if 
the function is \(M^\natural\)-concave, introduced by
\citet{MurotaShioura1999,Murota2003} in the field of discrete optimization.  
\cite{ShiouraYang2015} introduced a class of utility functions that  
are an extension of \(M^\natural\)-concave functions and fully characterize the gross substitutes and complements condition.

We aim to develop primitive utility functions that provide a natural and direct basis for deriving demand, establishing equilibrium existence, measuring surplus and welfare, evaluating efficiency, and studying markets involving a wide variety of indivisible goods.

This paper makes three contributions. First, it introduces a class of primitive utility functions that generate the demand properties needed for equilibrium existence and fully characterize all unimodular demand types identified by \cite{BaldwinKlemperer2019}. The central geometric object is a unimodular exchange system \(\Omega\), a nonempty finite set of primitive vectors in the discrete commodity space \(\mathbb{Z}^n\) specifying the elementary bundle adjustments permitted by the economic environment. A utility function is called \(\Omega\)-discrete concave if it satisfies a discrete analogue of the familiar law of diminishing marginal utility through these adjustments, accommodating substitutes, complements, and their mixtures. For a given \(\Omega\), we relate \(\Omega\)-discrete concavity, a condition imposed directly on primitive utility values, to three distinct demand-side conditions: the corresponding unimodular demand type, universal gross substitutes, and universal single improvement. Despite their different formulations and interpretations, we prove that all four properties are equivalent. We also establish several welfare results that characterize changes in consumer surplus following price increases and decreases and quantify the gains or losses available through elementary bundle adjustments, linking the demand-side conditions to a direct assessment of individual welfare.

Second, we establish that a competitive equilibrium exists for every feasible integer supply whenever all agents have \(\Omega\)-discrete concave utilities for a common unimodular exchange system \(\Omega\). Conversely, under a mild richness assumption on the utility class, we show that this structure is necessary for equilibrium existence across a varying number of agents and varying feasible integer supplies. Together, these results identify a precise utility foundation for universal equilibrium existence. They substantially enrich and extend the classical equilibrium results for gross substitutes to all unimodular demand types, accommodating diverse patterns of substitution and complementarity within a unified framework based on primitive utility functions.

Third, we establish a discrete separation theorem: whenever an integer-valued \(\Omega\)-discrete concave function lies below an integer-valued \(\Omega\)-discrete convex function, an affine function with integer coefficients separates them. This theorem substantially generalizes the well-known separation results of \cite{Frank1982} for submodular and supermodular functions and \cite{Murota1998,Murota2003} for \(M\)-concave and \(M\)-convex functions. We also establish the existence of competitive equilibrium with integer prices when all agents have integer-valued \(\Omega\)-discrete concave utilities. Integer prices admit the indivisibility of money and connect our framework to dynamic auctions developed by 
\cite{DGS1986,GulStacchetti2000,Ausubel2006,SunYang2009,ShiouraYang2015,FujishigeYang2026}.

Beyond these main contributions, we establish a transformation theorem that represents multi-unit elementary adjustments through linked copies of goods while preserving unimodularity. We also develop a rich collection of utility models illustrating the framework’s applicability to a broad range of economically important allocation problems. Two new constructions are particularly noteworthy. General consecutive circular systems extend the previously studied two-good circular case to complementary blocks of arbitrary length on cycles whose lengths are integer multiples of the block size. They capture complementarities in recurring resource allocation, such as uninterrupted cloud-computing reservations that may cross midnight. Component complements model network synergies through connected components of arbitrary internal structure. They offer a framework for studying the allocation of operating rights in telecommunications, transportation, electricity, and gas networks, where a complete operational network can create value beyond that of its separate parts. Further models include path complements, bihierarchical complements, directed supply networks, consecutive intervals, specialist–supervisor utilities, and substitutes and complements involving multiple types of goods.

The rest of the paper is organized as follows. Section 2 introduces the market model. Section 3 defines unimodular exchange systems and \(\Omega\)-discrete concavity and develops their basic properties. Section 4 derives the welfare and demand properties of $\Omega$-discrete concave functions and their relationships with unimodular demand types, universal gross substitutes and universal single improvement. Section 5 proves the existence of equilibrium and the necessity result for the existence of universal equilibrium. Section 6 develops the discrete separation theorem and establishes integer equilibrium prices. Section 7 presents the transformation theorem for representing multi-unit adjustments through linked copies of goods. Section 8 develops several practical applications. Section 9 concludes. Proofs are given in the appendices.

\section{\texorpdfstring{The indivisible good market}{The indivisible goods market and BK condition}}
\label{sec:environment}

We begin with a market for indivisible goods/items. Let \(
N=\{1,\ldots,n\}\) be the set of all goods. 
So we assume that each good has only one unit. This is
done without loss of generality, as is well known from \cite{KelsoCrawford1982}
and \cite{BikhchandaniMamer1997} that if a good has multiple units, we can label all units differently
and expand the commodity space. 
We identify a bundle of items with a $0$--$1$ vector \(
x=(x_1,\ldots,x_n)\in\{0,1\}^n\),
where \(x_h=1\) means that item $h$ is contained in the bundle and
\(x_h=0\) means that it is not.  
For each $h\in N$, let $e(h)$ denote the $h$-th unit vector in $\R^n$.

There is a finite set $M=\{1,\ldots,m\}$ of agents. Each agent $j\in M$ has a quasilinear utility function $u^j: \{0,1\}^n\to\R\cup\{-\infty\}$.\footnote{For models with income effect, we refer to \cite{Gale1984}, \cite{Quinzii1984}, \cite{KanekoYamamoto1986}, \cite{LTY1997,LTY2002}, \cite{Yang2000}, \cite{DanilovKoshevoyMurota2001}, \cite{FujishigeYang2002},  \cite{BJKT2023}, \cite{GPZ2024}, and \cite{NV2024}.} The value $u^j(x)=-\infty$ means that bundle $x$ is infeasible or unacceptable to agent $j$. The effective domain is $B^j=\dom (u^j)=\{x\in\{0,1\}^n\mid u^j(x)>-\infty\}$. Throughout the paper, the effective domain of every utility function is assumed to be nonempty. We will not repeat this
assumption in each situation.
We use a nonnegative integer vector $q\in\Z^n_+$ to denote
a market supply of goods and treat $q$ as a variable. It includes the case of $q=\sum_{h\in N}e(h)$.
The economy is denoted by $\mathcal M=(u^j,\ j\in M;q)$.

A price vector $p=(p_1,\ldots,p_n)\in\R^n$ specifies a common linear and anonymous pricing rule. At prices $p$, agent $j$ chooses a bundle maximizing quasilinear surplus. The demand set is
\[
D_{u^j}(p)=\argmax_{x\in B^j}\{u^j(x)-p\cdot x\}.
\]
Because $B^j$ is finite and nonempty, the demand set is nonempty at every price vector.

An allocation $X=(x^j,\ j\in M)$ is feasible at supply $q\in \Z^n_{+}$ if $x^j\in B^j$ for all $j$ and $\sum_{j\in M}x^j=q$. We assume the market has at least one feasible allocation.
Given a supply $q\in \Z^n_{+}$, let $\mathcal{A}(q)$ denote the set of all feasible allocations at $q$. An allocation $X=(x^j,\ j\in M)\in \mathcal{A}(q)$
is \emph{efficient} if 
\[
\sum_{j\in M}u^j(x^j)\ge \sum_{j\in M}u^j(y^j)
\]
for all $Y=(y^j,\ j\in M)\in \mathcal{A}(q)$.

\begin{definition}[Competitive equilibrium]\label{def:competitive-equilibrium}
A competitive equilibrium, or Walrasian equilibrium, is a pair $(p,X)$, where $p\in\R^n$ is a price vector and $X=(x^j,\ j\in M)$ is a feasible allocation at an integer supply $q$  such that $x^j\in D_{u^j}(p)$ for every $j\in M$.
\end{definition}

The definition combines individual optimality and market clearing. A common price vector must support every assigned bundle, and the assigned bundles must use exactly the aggregate supply $q$.
It is easy to show that if $(p,X)$ is a competitive equilibrium, then allocation $X$ must be efficient. That is, the first welfare theorem holds.

\section{$\Omega$-discrete concavity}
\label{sec:omega}

Our notion of a discrete concave utility function rests on two ingredients: a unimodular
exchange system  and an exchange inequality. A unimodular exchange
system is the primitive geometric object that makes the induced polyhedral geometry compatible with the integer lattice, and an exchange inequality controls adjustments and rebalancing of different bundles for a given unimodular exchange system.

\subsection{Unimodular exchange systems}

A square integer matrix is unimodular if its determinant is $+1$ or $-1$. A matrix is totally unimodular if all its minors are $0$ or $\pm1$. A unimodular basis of $\Z^n$ is a set of $n$ integer vectors that forms a basis of $\R^n$ with determinant $\pm1$. An integer vector is primitive if the greatest common divisor of its entries is 1.

\begin{definition}[Unimodular exchange system]\label{def:unimodular}
A nonempty finite set $\Omega\subseteq\Z^n\setminus\{0\}$ is a \emph{unimodular exchange system} if it satisfies
\begin{enumerate}[label={\rm (\roman*)}]
\item \emph{Symmetry:} $d\in\Omega$ implies $-d\in\Omega$.
\item \emph{Basis extension:} Every linearly independent subset of $\Omega$ can be extended to a unimodular basis of $\Z^n$.
\end{enumerate}
\end{definition}

 The vectors in $\Omega$ are called \emph{elementary exchanges/adjustments}. Symmetry means that every admissible adjustment can be reversed. The basis-extension requirement has an equivalent lattice interpretation: whenever $d^1,\ldots,d^r\in\Omega$ are linearly independent, $\sum_{k=1}^r\alpha_kd^k\in\Z^n$ implies $\alpha_k\in\Z$ for all $k$. Unimodular systems and their properties have been studied by  \cite{Heller1963} and used by \cite{BaldwinKlemperer2019}. Note that every vector in $\Omega$ is primitive, because a vector that belongs to a unimodular basis must itself be primitive.

The following result follows from Proposition 1 in \cite{FujishigeYang2026}. It
provides an alternative characterization of any unimodular exchange system which is easy
to verify.

\begin{theorem}[Uniform extension property]\label{thm:extension}
Let $\Omega\subseteq\Z^n\setminus\{0\}$ be nonempty, finite and symmetric.
Then $\Omega$ is a unimodular exchange system if and only if there
exists a set $\Omega^*\supseteq\Omega$ of nonzero primitive integer
vectors such that every $1\le k\le n$ linearly independent vectors
from $\Omega^*$ can be extended by $n-k$ vectors from $\Omega^*$
to form a unimodular matrix.
\end{theorem}
The theorem allows the same finite larger system $\Omega^*$ to be used
for every independent collection of vectors, rather than choosing an
extension separately in each case.

Given a set $X$ in $\R^n$, let $\conv (X)$ denote the convex hull of $X$.
If $X$ is a finite set, then $\conv(X)$ is a polytope-a convex hull of
a finite number of vectors in $X$. The extreme points
of the polytope are called \emph{vertices.}  Two vertices are \emph{adjacent} if they are
connected by an edge of the polytope.

The following proposition relates the elementary exchanges in $\Omega$ to
differences between adjacent demanded bundles. At a price  with multiple demanded bundles, the consumer can move directly from any demanded bundle to an adjacent demanded bundle by making a single elementary exchange. The unimodularity ensures that this direct switch is an actual elementary exchange in $\Omega$.

\begin{proposition}\label{lem:adjacent-elementary} 
Let $\Omega$ be a unimodular exchange system and $u:\{0,1\}^n\to \R\cup\{-\infty\}$. For every $p\in\mathbb R^n$ and any distinct
adjacent vertices $x,y$ of $\conv(D_u(p))$, we have $x-y=\lambda d$ for some $d\in\Omega$ and $\lambda\in \R$ if and only if $\lambda=\pm 1$. 
\end{proposition}

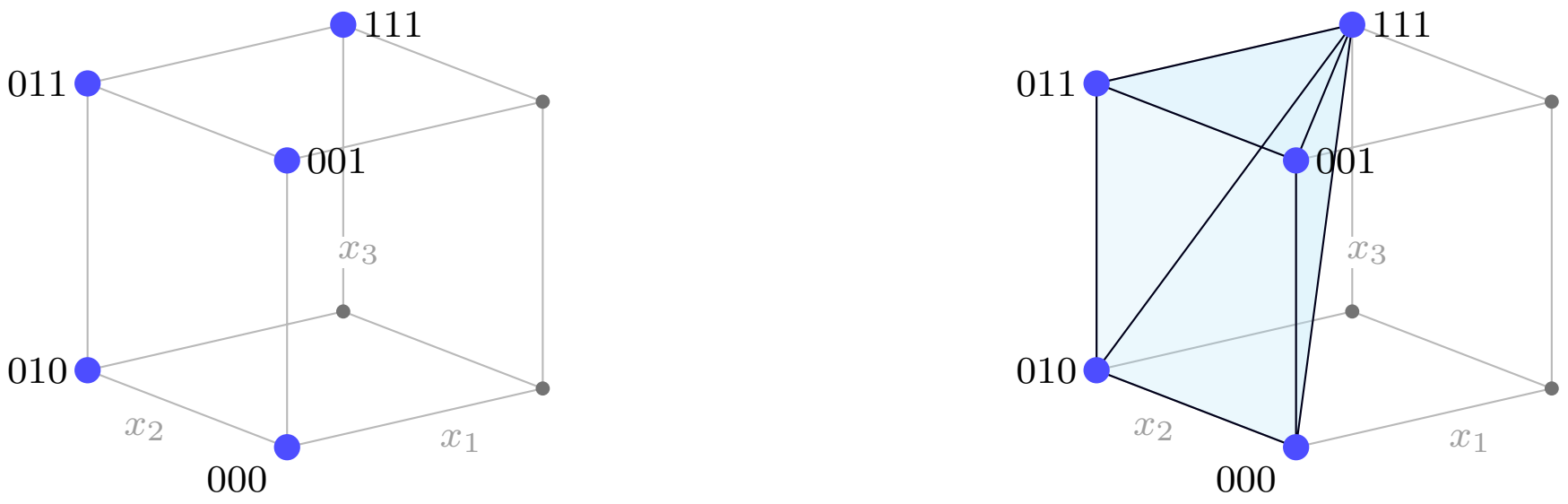
\begin{figure}[htbp]
\centering
\begin{tikzpicture}[scale=1.1,>=Latex]
  \CubeCoordinates
  \CubeSkeleton
  \CubeVertices
  \FivePointVertices
  \FivePointLabels
  \CubeAxisLabels
\end{tikzpicture}\quad\quad\quad\quad\quad\quad\quad\quad\begin{tikzpicture}[scale=1.1,>=Latex]
  \CubeCoordinates
  \CubeSkeleton
  \SquarePyramidHull
  \CubeVertices
  \FivePointVertices
  \FivePointLabels
  \CubeAxisLabels
\end{tikzpicture}

\vspace{2mm}
\caption{The demand set and its convex hull.}
\label{fig:square-pyramid-example}
\end{figure}

For illustration, consider an example of three goods and let $\Omega$ be a unimodular exchange system, given by the following columns (including both signs of each column),
\[
\begin{pmatrix}
1&0&0&1&1&1\\
0&1&0&1&0&1\\
0&0&1&0&1&1
\end{pmatrix}.
\]
Let the effective domain $B=\{000,001,010,011,111\}$ have five bundles. Suppose $u\equiv 0$ and $p=0$. Then $D_u(p)=B$. Figure~\ref{fig:square-pyramid-example} shows the set \(D_u(p)\) and its convex hull.

The edge directions of \(\conv(B)\) are
$\{100,010,001,110,101,111\}$, all of which are all $\Omega$. This example also illustrates that elements in $\Omega$  concern adjacent pairs of vertices, not arbitrary pairs. 
For example, the vertices $x=111$ and $y=001$ are adjacent in \(\conv(B)\), and $x-y=111-001=110\in\Omega$.
By contrast, the vertices $x=011$ and $y=000$ are not adjacent: these two points are opposite corners of the square base.
Their difference is $x-y=011-000=011\notin\Omega$.

\subsection{\texorpdfstring{$\Omega$-discrete concave functions}{Omega-discrete concave functions}}

For $x\in\R^n$, define the positive and negative supports of $x$ by
\[
\suppp(x)
=
\{h\in N \mid x_h>0\}
\mbox{ \,and\, }
\suppm(x)
=
\{h\in N \mid x_h<0\}.
\]
When $x,y\in\{0,1\}^n$, $h\in\suppp(x-y)$ means that bundle $x$ contains at least one unit more good $h$ than bundle $y$.

We now introduce the class of $\Omega$-discrete concave functions which are constructed from every given unimodular exchange system $\Omega$ and serve as the key building block of this paper.

\begin{definition}[\(\Omega\)-discrete concave function]\label{def:omega-dc}
For a given unimodular exchange system $\Omega\subset \Z^n$, a utility function
\(
u:\{0,1\}^n\to\R\cup\{-\infty\},
\)
with $\dom (u)\ne \emptyset$, is called \emph{\(\Omega\)-discrete concave} ($\DC$) if, for every \(x,y\in \dom(u)\)
and every \(h\in\suppp(x-y)\), there exists \(d\in \Omega\) such that $d_h>0$, $x-d,y+d\in \dom(u)$, and
\begin{equation}\label{eq:exchange-inequality}
u(y+d)-u(y)\ge u(x)-u(x-d).
\end{equation}
\end{definition}

The formula \eqref{eq:exchange-inequality} is called \emph{the $\Omega$-exchange inequality}.
It captures the spirit of the law of diminishing marginal utility:  when the bundle $x$ contains good $h$ while $y$ does not, there exists a feasible elementary adjustment from $x$ to $y$, with good $h$ included, so that the marginal utility gained by $y$ is at least the marginal utility lost by $x$. It generalizes the familiar concavity property of utility to indivisible goods while allowing for substitution and complementarity through elementary adjustments.

The following proposition reveals a direct relationship between
the sign patterns of elementary exchanges and the substitution
or complementarity relationships between goods. In particular,
whenever two goods have coordinates with the same sign in
some element $d\in\Omega$, their marginal utilities satisfy
an increasing differences inequality (i.e., supermodularity), indicating
complementarity. When their coordinates have opposite signs,
their marginal utilities satisfy a diminishing differences
inequality (i.e., submodularity), indicating substitutability. Thus, $\Omega$-discrete
concavity provides a unified framework for capturing both
substitution and complementarity. 

 \begin{proposition} \label{prop:substitutes-complements} 
 Let $\Omega$ be a unimodular exchange system
with $\pm e(h)\in\Omega$ for all $h\in N$, and let $u$ be $\Omega$-discrete concave. For any $d\in\Omega$ and distinct $i,j\in N$, let
$z,z+e(i),z+e(j),z+e(i)+e(j)\in\dom(u)$.
Then
\begin{enumerate}
    \item[1.]  {\rm [Complements]} If $i,j\in\suppp(d)$ or
    $i,j\in\suppm(d)$, then supermodularity is satisfied by $u$, i.e.,
    \[
   u(z+e(i))-u(z)  
    \leq
   u(z+e(i)+e(j))-u(z+e(j)).
    \]

    \item[2.] {\rm [Substitutes]} If $i\in\suppp(d)$ and
    $j\in\suppm(d)$, then submodularity is satisfied by $u$, i.e., 
    \[
   u(z+e(i))-u(z)  
    \geq
   u(z+e(i)+e(j))-u(z+e(j)).
    \]
\end{enumerate}
\end{proposition}

This proposition gives a clear, intuitive and meaningful economic interpretation of a given unimodular exchange system $\Omega$ in
a familiar language. The following result provides another useful characterization of $\Omega$-discrete concavity.

\begin{proposition}\label{prop:dc-characterization} Let $\Omega$ be a unimodular exchange system. A utility function $u$ is $\Omega$-discrete concave if and
only if, for every $p\in\mathbb R^n$,  for any $x,y\in D_u(p)$ and
any $h\in\suppp(x-y)$, there exists $d\in\Omega$ such that
$d_h>0$ and $x-d,y+d\in D_u(p)$.
\end{proposition}

The proposition says that for any two different demanded bundles $x$ and $y$ and good $h$ on which $x$ exceeds $y$, one can find an elementary adjustment $d$
in $\Omega$ such that all four bundles $x$, $y$, $x-d$, and $y+d$ are feasible and equally good. 


A set $S\subseteq \Z^n$ is \emph{hole free} or \emph{discrete convex} if $S=\conv(S)\cap \Z^n$. Note that
for any given utility function $u:\{0,1\}^n\to \R\cup\{-\infty\}$
with a nonempty domain, the demand set $D_u(p)$ is always hole free at every $p\in \R^n.$
Let $u:S\to \R\cup \{-\infty\}$ be a function with a finite nonempty domain, where $S$ is a subset of $\Z^n$.
This function is \emph{concave extensible} if
there exists a concave function  ${\widetilde u}:\conv(\dom(u))\to \R$ 
that coincides with $u$ on all integer points in $\dom(u)$. 

Given function $u:S\to \R\cup \{-\infty\}$ with  $S\subset \Z^n$, we can extend it to the entire lattice $\Z^n$
by setting its value to $-\infty$ outside $\dom(u)$ and define its \emph{concave closure} by

\begin{equation}\label{eq:envelope}
\widetilde u(x)=\inf_{p\in\R^n,\ \alpha\in\R}
\left\{p\cdot x+\alpha\;\middle|\;
 p\cdot y+\alpha\ge u(y)\quad\text{for every }y\in\Z^n\right\}.
\end{equation}
The function $\widetilde u$ is the pointwise infimum of the affine functions $p\cdot x+\alpha$ with values no less than $u(x)$ on
all integer points $x$. It is therefore concave in $\R^n$ \citep[Theorem~5.5]{Rockafellar1970}. 
It is convenient to use a function's concave closure to obtain its concave extensibility.

We have the following property of $\Omega$-discrete concave functions.

\begin{proposition}\label{prop:basic-properties}
Let $\Omega$ be a unimodular exchange system and let $u:\{0,1\}^n\to \R\cup \{-\infty\}$ be $\Omega$-discrete concave. Then $u$ is concave extensible and every edge direction of $\conv(D_u(p))$ at any $p\in \R^n$ belongs to  $\Omega$. 
\end{proposition}

Let us consider three important and typical classes of
$\Omega$-discrete concave functions. We will discuss them and others in Section 8 in more details.

\paragraph{Gross substitutes systems.}

 The gross substitutes condition was introduced by \citet{KelsoCrawford1982}. Consider the set
\[
\Omega_{GS}
=
\{\pm e(h)\mid h\in N\}
\cup
\{\pm (e(h)-e(l))\mid h,l\in N,\ h\neq l\}.
\]
This set is a unimodular exchange system that represents gross substitutes. 
It can be seen from Propostion~\ref{prop:substitutes-complements}
that any two goods $h,l\in N$ are indeed substitutes, because they have opposite signs.
\cite{MurotaShioura1999} and \cite{Murota2003} construct their $M^{\natural}$-concave functions
based on this system $\Omega_{GS}$.

Following Definition~\ref{def:omega-dc},  $u$ is $\Omega_{GS}$-discrete concave  if,
for every $x,y\in \dom(u)$ and every $h\in\suppp(x-y)$, at least one of the following alternatives holds:
\begin{enumerate}[label={\rm (\alph*)}]
\item $x-e(h),y+e(h)\in \dom(u)$ and
\[
u(x)+u(y)
\leq
u(x-e(h))+u(y+e(h));
\]
\item there exists $l\in N, l\neq h$ such that $x-e(h)+e(l),\ y+e(h)-e(l)\in \dom(u)$ and 
\[
u(x)+u(y) \leq u(x-e(h)+e(l))+u(y+e(h)-e(l)).
\]
\end{enumerate}
This  function is an equivalent reformulation of the $M^\natural$-concave function developed by
\citet{MurotaShioura1999,Murota2003}; See Section 8 for more discussion.

\paragraph{Gross substitutes and complements systems.}
Gross substitutes and complements allows complementarity across two classes of goods while retaining substitutes exchanges within each class. This class was introduced by \citet{SunYang2006} and further developed by \citet{SunYang2009}.

Let $N=S_1\sqcup S_2$ be a partition. Consider the
set
\[
\begin{aligned}
\Omega_{GSC}
={}
\{\pm e(h)\mid h\in N\}&\cup
\{\pm(e(h)-e(l))\mid
h,l\in S_k,\ h\neq l,\ k\in\{1,2\}\}\\
&\cup
\{\pm(e(h)+e(l))\mid h\in S_1,\ l\in S_2\}.
\end{aligned}
\]
This set is a unimodular exchange system that represents gross substitutes and complements.
It follows from Propostion~\ref{prop:substitutes-complements}
that any two goods $h,l\in S_k$ are substitutes for any $k\in \{1,2\}$, because they have opposite signs,
and any two goods $h\in S_1$ and $l\in S_2$ are complements, because they have the same sign.
Then $u$ is $\Omega_{GSC}$-discrete concave if,
for every $x,y\in \dom(u)$, every $k\in\{1,2\}$, and every
$h\in\suppp(x-y)\cap S_k$, at least one of the following alternatives holds:
\begin{enumerate}[label={\rm (\alph*)}]
\item $x-e(h),y+e(h)\in \dom(u)$ and
\[
u(x)+u(y)
\leq
u(x-e(h))+u(y+e(h));
\]
\item there exists $l\in S_k, l\neq h$ such that $x-e(h)+e(l),\ y+e(h)-e(l)\in \dom(u)$ and 
\[
u(x)+u(y)\leq u(x-e(h)+e(l))+u(y+e(h)-e(l));
\]
\item there exists $l\in S_k^c$ such that $x-e(h)-e(l),\ y+e(h)+e(l)\in \dom(u)$ and  
\[
u(x)+u(y)\leq u(x-e(h)-e(l))+u(y+e(h)+e(l)).
\]
\end{enumerate}

The $\Omega_{GSC}$-discrete concave function is an equivalent reformulation of the GM-concave function developed by \citet{ShiouraYang2015}.

\paragraph{Complements unimodular systems.}

Let $\mathcal B$ be a nonempty family of nonempty subsets
of $N$. For a nonempty subset $B$ of $N$, let $\mathbf{1}_B:=\sum_{h\in B}e(h)$. Suppose that
\[
\Omega_{\mathrm{CU}}
=
\left\{\pm
\mathbf{1}_B
\;\middle|\;
B\in\mathcal B
\right\}
\]
is a unimodular exchange system. This system was introduced by
\cite{BaldwinKlemperer2019}.
For $v\in\mathbb R^n$,
write $v^+$ for its coordinatewise positive part, that is,
$v_h^+=\max\{v_h,0\}$ for each $h\in N$. 
It follows from Propostion~\ref{prop:substitutes-complements}
that all goods $h\in B$ for any $B\in \cal B$ are complements, because they all have the same sign in $\pm \mathbf{1}_B$.
Then $u$ is $\Omega_{\mathrm{CU}}$-discrete concave if
 for every $x,y\in \dom(u)$,  every
$h\in\suppp(x-y)$, there exists $B\in \cal B$ with $h\in B$, $\mathbf{1}_B\le (x-y)^{+}$, and
\begin{equation}
\label{eq:dc-pure-complement}
\begin{aligned}
u(x)+u(y)
\leq u(x-\mathbf{1}_B)+
u(y+\mathbf{1}_B).
\end{aligned}
\end{equation}

\section{Demand and welfare analysis}
\label{sec:demand-analysis}

We present three demand-side characterizations of $\Omega$-discrete concavity and derive several
welfare properties. Given a utility function $u$ with its nonempty domain $B\subseteq \{0,1\}^n$, 
define the corresponding net utility or surplus and the indirect utility, respectively,  as 
\[
v(p,x):=u(x)-p\cdot x \,\,\mbox{and}\,\, V_u(p):=\max_{x\in B}\{u(x)-p\cdot x\}.
\]
Given a unimodular exchange system $\Omega$ and  $h\in N$, define $\Gamma_h:=\{d\in\Omega \mid d_h=1\}$.
Define two restricted subsets of $B$ by 
\[
B_1:=\{y \in B \mid y_h=1\}\,\,\mbox{and}\,\, B_0:=\{y \in B \mid y_h=0\},
\]
and the associated marginal indirect utility $g:\R^n\to \R$ by
\begin{align*}
g(p):&=
\max_{x\in B_1}\{u(x)-p\cdot x\}
-\max_{y\in B_0}\{u(y)-p\cdot y\}\\
&=V_{1}(p)-V_{0}(p)
\end{align*}

The following result shows that when prices change from $p$ to $q$, the change in the marginal indirect value of the selected good $h$ is bounded by the largest change in the expenditure of an admissible elementary exchange involving good $h$. 
A similar property was presented for a model with divisible goods in \cite[p.~872]{Varian1985}.

\begin{lemma}
\label{lem: Omega-DC welfare}
If  $u$ is $\Omega$-discrete concave, then for any $h\in N$ such that both $B_0$ and $B_1$ are nonempty and for any $p,q\in\R^n$, we have
\begin{equation}
g(p)-g(q)
\leq
\max_{d\in\Gamma_h}(q-p)\cdot d.
\label{eq:price-welfare-path}
\end{equation}
\end{lemma}

\subsection{Universal GS}

The following condition characterizes the responses of the demand to an arbitrary increase in the price of a single good by requiring that every change in demand occur through elementary adjustments in the set $\Omega$.

\begin{definition}[Universal GS ($\mathrm{UGS}_{\Omega}$)]\label{def:gs} A utility \(
u:\{0,1\}^n\to\R\cup\{-\infty\},
\) satisfies
Property $\mathrm{UGS}_{\Omega}$  if for every $p\in\R^n$, $h\in N$, $\delta>0$, and $x\in D_u(p)$,
either $ x\in D_u(p+\delta e(h))$ or there exists $d\in\Omega$ with $d_h=1$ and $x-d\in D_u(p+\delta e(h))$.
\end{definition}

The property requires that when the price of good $h$ rises, every previously demanded bundle either remains demanded or can be changed into a new demanded bundle by a single elementary adjustment in $\Omega$. This adjustment removes good $h$ and may change other goods as prescribed by the selected adjustment.

A remark is in order. Proposition~3.3 of \citet{BaldwinKlemperer2019} characterizes
demand types by requiring that when a generic price change
in an arbitrary direction moves prices across a single boundary
between unique-demand regions, the difference between the
demanded bundles is an integer multiple of a vector in $\Omega$.
Our universal $\mathrm{UGS}_{\Omega}$ condition instead applies
to every coordinatewise price increase of any size.
Thus, while their proposition considers the direction of demand
changes under general price perturbations, our condition considers
the existence of a specific elementary adjustment at the
boundary of a coordinatewise price change.

\begin{definition}[Classical GS, \citet{KelsoCrawford1982}]\label{def:classic-gs}
A finite-valued utility $u:2^N\to\R$ satisfies \emph{gross substitutes} if, for every $p,p'\in\R^n$ with $p'\ge p$ and every $A\in D_u(p)$, there exists $C\in D_u(p')$ such that \(
\{h\in A \mid p'_h=p_h\}\subseteq C\).
\end{definition}

Now we apply Definition~\ref{def:gs} to the gross substitutes system $\Omega_{GS}$ to derive the Gross Substitutes condition. Suppose that the price of good $h$ is increased by an arbitrary
amount $\delta>0$. If a previously demanded bundle $x\in D_u(p)$
is no longer demanded at $p+\delta e(h)$,
condition~$\mathrm{UGS}_{\Omega_{GS}}$ guarantees that
there exists a bundle in $D_u(p+\delta e(h))$ of one of the two forms $x-e(h)$ and $x-e(h)+e(l)$ $(l\neq h)$. Thus, whenever an adjustment is necessary, the agent can respond to
any increase in the price of good $h$ by either dropping good $h$
or exchanging it for one other good.
Now let $p'\ge p$ and $A\in D_u(p)$. Increase the prices one coordinate
at a time from $p$ to $p'$. No good whose price is unchanged between
$p$ and $p'$ is ever removed. The final demanded bundle $C\in D_u(p')$ consequently satisfies $\{h\in A \mid p'_h=p_h\}\subseteq C$. Thus, universal \(\mathrm{UGS}_{\Omega_{GS}}\) implies the classical GS: the former requires that at most one additional good enter the new demanded bundle, whereas the latter imposes no such restriction.

 The universal gross substitutes condition has the following
welfare implication on an agent's demand responses to a price increase. The agent knows that her surplus will decrease and can calculate her welfare loss.

\begin{proposition}
\label{prop:ugs-welfare}
Suppose that $u$ satisfies $\mathrm{UGS}_{\Omega}$.
For any $p\in\mathbb R^n$, $h\in N$, $\delta>0$, and
$x\in D_u(p)$, let $p'=p+\delta e(h)$. Then  either $x\in D_u(p')$ and $v(p',x)= v(p,x)-\delta x_h$,  or there exists $d\in\Omega$ with $d_h=1$ and
$x-d\in D_u(p')$ such that $v(p,x)-\delta< v(p',x-d)\leq v(p,x)$.
\end{proposition}

The proposition gives sharp bounds on the surplus change following
a price increase of $\delta$. If the original bundle remains demanded, the surplus change equals $-\delta x_h$ and if an elementary adjustment is required, the surplus change lies in $(-\delta,0]$. Note that in the second case,
\[
v(p',x-d)-v(p,x)=- g(p).
\]
Thus, $g(p)$ gives the exact surplus loss after the price increase $p'=p+\delta e(h)$.

Equivalently, $\mathrm{UGS}_{\Omega}$ can be formulated using
price decreases: for every $p\in\R^n$, $h\in N$, $\delta>0$,
and $x\in D_u(p)$, either
$x\in D_u(p-\delta e(h))$ or there exists $d\in\Omega$
with $d_h=1$ such that $x+d\in D_u(p-\delta e(h))$. The next result
indicates the welfare gain when the price of a good is decreased.

\begin{proposition}
\label{prop:ugs-price-decrease}
Suppose that $u$ satisfies $\mathrm{UGS}_{\Omega}$.
For any $p\in\R^n$, $h\in N$, $\delta>0$, and
$x\in D_u(p)$, let $p'=p-\delta e(h)$. Then either $x\in D_u(p')$ and  $v(p',x)-v(p,x)=\delta x_h$, or there exists $d\in\Omega$ with $d_h=1$ and $x+d\in D_u(p')$ such that
$v(p,x)<v(p',x+d)
\le v(p,x)+\delta$.
\end{proposition}

\subsection{Universal SI}

The following condition was introduced by \citet[Definition 5.2]{BaldwinKlemperer2014} as a
generalization of the single improvement property of \cite{GulStacchetti1999}.

\begin{definition}[Universal SI ($\mathrm{USI}_{\Omega}$)]\label{def:si} A utility \(
u:\{0,1\}^n\to\R\cup\{-\infty\},
\) with $\dom (u)\neq \emptyset$ satisfies
Property $\mathrm{USI}_{\Omega}$ if, for every $p\in\R^n$ and $x\in \dom (u)\setminus D_u(p)$, there exists
$d\in\Omega$ such that $ x+d\in \dom (u)$ and $v(p,x+d)>v(p,x).$ 
\end{definition}

The condition requires an elementary improvement from $x$: whenever
$y$ has strictly higher surplus than $x$, there is an elementary
adjustment $d\in\Omega$ that moves $x$ to another feasible bundle with
strictly higher surplus.

\begin{definition}[Classical SI, \cite{GulStacchetti1999}]
\label{def:classic-si}
A finite-valued utility $u:2^N\to\R$ satisfies
\emph{single improvement} if, for every $p\in\R^n$ and every
$A\subseteq N$ with $A\notin D_u(p)$, there exists $C\subseteq N$ such that $v(p,C)>v(p,A)$,
$|A\setminus C|\le1$, $|C\setminus A|\le1$.
\end{definition}

 Identify each set
with its incidence vector. If $C$ is an improving bundle relative to
$A$, then $C$ either adds one good to $A$, removes one good from $A$, or removes one good
from $A$ and adds another good to $A$. These are exactly the vectors in
$\Omega_{GS}$. Hence $\mathrm{USI}_{\Omega_{GS}}$ says
precisely that an inferior set can be improved by adding one good,
removing one good, or making a one-for-one exchange.

The universal single improvement condition also provides a lower
bound and an upper bound on the surplus improvement from a single elementary adjustment. The agent
can calculate her welfare gain.

\begin{proposition}
\label{prop:usi-welfare} Suppose $u$ satisfy $\mathrm{USI}_{\Omega}$.
For any $p\in\mathbb R^n$ and $x\in\dom(u)\setminus D_u(p)$, there exists $d\in\Omega$ such that $x+d\in\dom(u)$ and
$\frac{1}{n}(V_u(p)-v(p,x))
\le v(p,x+d)-v(p,x)
\le V_u(p)-v(p,x)$.
\end{proposition}

\subsection{Unimodular demand types}

\citet{BaldwinKlemperer2019} introduced demand types as a geometric description of the possible ways in which an agent's demand can change in response to small price perturbations. 
Formally, consider the demand correspondence $D_u$ under a function $u:\Z^n\to\R\cup\{-\infty\}$ with a nonempty finite effective domain $B$,
where $D_u(p)=\argmax_{x\in B} \{ u(x)-p\cdot x\}$ is the demand set at prices $p\in\R^n$ under $u$. Define the locus of indifference prices (LIP) by
\[
\mathcal T_u=\{p\in\R^n\mid\sharp D_u(p)>1\}.
\]
Now consider a facet of $\mathcal T_u$. Such a facet lies in a hyperplane of the form $\{p\in\R^n \mid p\cdot d=\alpha\}$ for some primitive integer vector $d\in\Z^n$ and $\alpha\in\R$. The vector $d$ is a normal to that facet and captures the net demand change when prices cross the facet. A finite symmetric set $\mathcal D$ of primitive integer vectors is a \emph{demand type} for $u$ if every facet of $\mathcal T_u$ has a normal vector in $\mathcal D$.

\begin{definition}[\citealp{BaldwinKlemperer2019}]\label{def:concave-demand-type}
Let $\Omega\subseteq\Z^n$ be a unimodular exchange system. A utility $u:\Z^n\to\R\cup\{-\infty\}$  with a finite domain $\dom (u)\ne\emptyset$ satisfies
the Baldwin-Klemperer condition (\(\mathrm{BK}_{\Omega}\)) if 
 the following three hold:
\begin{enumerate}[label={\rm (\roman*)}]
\item \emph{Hole freeness (HF):} $\dom (u)$ is hole free;
\item \emph{Concave extensibility (CE):} $u$ is concave extensible;
\item \emph{Unimodular demand type ($\mathrm{UD}_{\Omega}$):} every facet of the locus of indifference prices $\mathcal T_u$ has a normal vector in $\Omega$.
\end{enumerate}
\end{definition}

By Proposition~2.20 \citep{BaldwinKlemperer2019}, the unimodular demand type condition ($\mathrm{UD}_{\Omega}$) is equivalent to requiring that every edge direction of $\conv (D_u(p))$ at every $p\in\R^n$ is parallel to a vector in $\Omega$. See also \cite{NV2024} for this alternative formulation. We use these two conditions interchangeably below.

The three conditions in the above definition are logically independent when the utility function $u$ is defined on a general set $S\subseteq \Z^n$.
It should be noted that, as we work with utility functions defined in the basic set $\{0,1\}^n$,
only the third condition is essential, and the first two are automatically satisfied.

\subsection{Equivalence Theorem}

We now establish an equivalence theorem linking \(\Omega\)-discrete concavity, a condition imposed directly on primitive utility values, to three distinct demand-side characterizations. Although formulated independently, all four properties are equivalent and each has a natural economic interpretation, as discussed above.

\begin{theorem}[Equivalence theorem]\label{thm:bk-demand}
Let $\Omega$ be a unimodular exchange system and let
$u:\{0,1\}^n\to\R\cup\{-\infty\}$ have a nonempty effective domain
$B$. The following statements are equivalent:
\begin{enumerate}[label={\rm (\roman*)}]
\item $u$ satisfies universal gross substitutes
($\mathrm{UGS}_{\Omega}$);
\item $u$ satisfies universal single improvement
($\mathrm{USI}_{\Omega}$);
\item $u$ satisfies the Baldwin-Klemperer condition (\(\BK\));
\item $u$ is $\Omega$-discrete concave ($\DC$).
\end{enumerate}
\end{theorem}

The equivalence between universal single improvement and the Baldwin-Klemperer condition was given by \citet[Corollary 5.5]{BaldwinKlemperer2014}. Our characterization and proofs further reveal the relationship between all of these four conditions.

\section{Equilibrium existence}
\label{sec:equilibrium}

Let \(\Omega\) be a unimodular exchange system and let \(u^1,\ldots,u^m:\{0,1\}^n\to\mathbb R\cup\{-\infty\}\) be \(\Omega\)-discrete concave. Define their max convolution \(U=u^1\oplus\cdots\oplus u^m:\mathbb Z^n\to\mathbb R\cup\{-\infty\}\) by
\[
U(q)=
\max\left\{
\sum_{j=1}^m u^j(x^j) \mid 
x^j\in\{0,1\}^n,\ 
\sum_{j=1}^m x^j=q
\right\},
\]
where the maximum over an empty set is \(-\infty\). Writing \(B^j=\dom (u^j)\), the effective domain of \(U\) is $\dom (U)
=B^1+\cdots+B^m \subseteq\{0,1,\ldots,m\}^n$.

\begin{proposition}
\label{prop:max-convolution-closure}Let \(\Omega\) be a unimodular exchange system, and let \(u^1,\ldots,u^m:\{0,1\}^n\to\mathbb R\cup\{-\infty\}\) be \(\Omega\)-discrete concave. The max convolution \(U\) has the following properties: (i)  \(U\) satisfies the \(\Omega\)-exchange inequality \eqref{eq:exchange-inequality}; (ii) \(U\) is concave extensible;
(iii) \(\dom (U)\) is hole free.  
\end{proposition}

The following theorem establishes the existence of competitive equilibrium when all agents have $\Omega$-discrete concave utility functions for
a common unimodular exchange system $\Omega$. 

\begin{theorem}\label{thm:equilibrium}
Let $\Omega$ be a unimodular exchange system and let $u^1,\ldots,u^m:\{0,1\}^n\to\mathbb R\cup\{-\infty\}$ be  $\Omega$-discrete concave.
For every supply $q\in\dom (U)$, the economy admits a competitive equilibrium.
\end{theorem}

The theorem holds for all unimodular exchange systems, including gross substitutes systems, gross substitutes and complements
systems, and pure complement unimodular systems. Its assumption says that agents may have different utility functions, but all belong to the same unimodular exchange system $\Omega$. It is a condition imposed separately on each agent, making it easier to verify than the earlier necessary and sufficient conditions introduced by \citet{BikhchandaniMamer1997}, \citet{Ma1998}, and \citet{SunYang2002}. The results also differ in their treatment of the supply vector. 
The three papers treat supply as a fixed aggregate determined by initial endowments. In contrast, \citet{BaldwinKlemperer2019} treat supply as an exogenous, variable parameter and obtain equilibrium existence results robust to supply vectors. Our theorem follows this latter approach and holds for every feasible integer supply.  

\begin{theorem}\label{thm:necessity}
Let $\mathcal U$ be a nonempty class of functions
$u:\{0,1\}^n\to\mathbb R\cup\{-\infty\}$
with nonempty effective domains $B_u$. Assume that functions in $\mathcal U$ satisfy the following two conditions: 

(i) for every $u\in\mathcal U$ and every $c\in\R^n$,  $u+c\cdot x\in\mathcal U$  has the
same effective domain as $u$.

(ii) for every $1\le m\le n$, every $u^1,\ldots,u^m\in\mathcal U$, and every integer supply $q\in \Z^n$ for which there are vectors $z^j\in\conv (B^j)$ for all $j\in M$ such that $\sum_{j=1}^m z^j=q$, there exists a competitive equilibrium in the economy $\mathcal M=(u^j,\ j\in M;q)$.

Then there is a single unimodular exchange system $\Omega$ such that every $u\in\mathcal U$ is $\Omega$-discrete concave.
\end{theorem}
The necessity statement varies both the number of agents and the integer supply, and requires equilibrium at every integer supply lying in the convexified aggregate feasible set, whether or not an integer allocation is known in advance. 
Note that in $(ii)$, $x^j$ in the equilibrium allocation $(x^j\mid j\in M)$ is an integer vector in $B^j$ but $z^j\in\conv(B^j)$ need not be
an integer vector, where $\sum_{j=1}^mz^j=\sum_{j=1}^mx^j$. The affine-perturbation hypothesis is needed to isolate the demand edge directions of arbitrary utilities in the class.

\section{Discrete separation and integer prices}
\label{sec:separation}
The equilibrium theorem supports aggregate utility by a price hyperplane. The next result separates two functions and, moreover, obtains an affine separator with integer coefficients.
Let $f:\{0,1\}^n\to\Z\cup\{-\infty\}$ and $g:\{0,1\}^n\to\Z\cup\{+\infty\}$ have effective nonempty domains.  
We call $g$ \emph{$\Omega$-discrete convex} if $-g$ is $\Omega$-discrete concave.

\begin{theorem}[Discrete separation theorem]

\label{thm:separation}Let $\Omega$ be a unimodular exchange system. Suppose that \(
f:\{0,1\}^n\to\Z\cup\{-\infty\} \) is $\Omega$-discrete concave, and \(g:\{0,1\}^n\to\Z\cup\{+\infty\}\)
is $\Omega$-discrete convex, and $f(x)\leq g(x)$ for every $x\in\dom (f)\cap\dom (g)\neq\emptyset$. Then there exist $a\in\Z$ and $p\in\Z^n$ such that
\[
f(x)\leq a+p\cdot x\leq g(x)
\qquad
\text{for every }x\in\{0,1\}^n.
\]
\end{theorem}
This theorem extends the discrete separation results of \cite{Frank1982} for submodular and supermodular functions and \cite{Murota1998,Murota2003} for \(M\)-concave and \(M\)-convex functions.
We have the following stronger equilibrium existence theorem with integer equilibrium prices when every agent has an
integer-valued utility function.

\begin{theorem}[Competitive equilibrium with integer prices]\label{thm:integer-price-equilibrium}
If all agents have integer-valued $\Omega$-discrete concave utilities for a common unimodular system $\Omega$ and the integer supply $q$ is feasible, then there is a competitive equilibrium with integer prices $p\in\Z^n$.
\end{theorem}
The integrality of prices permits money to be treated as an indivisible commodity, reflecting the reality. Previous results are obtained by dynamic auctions in \cite{DGS1986}, \cite{GulStacchetti2000}, \cite{Ausubel2006}, \cite{SunYang2009, SunYang2014}, and \cite{ShiouraYang2015},
for markets with unit-demand, or gross substitutes, or gross substitutes and complements, or multiple complements.

\begin{theorem}[The second welfare theorem with integer prices]\label{thm:second-welfare}
If all agents have integer-valued $\Omega$-discrete concave utilities for a common unimodular system $\Omega$ and $X$ is an efficient allocation at each  integer supply $q\in \dom(U)$, then there exists
an integer price vector $p\in\Z^n$ to support $X$.
\end{theorem}
The above result is proved by applying the discrete separation theorem. Recall from \cite{Varian1992} that the classical second welfare
theorem for economies with divisible goods is proved by using the continuous separation theorem.

\section{Transformation of a unimodular exchange system}

A column in a unimodular exchange system $\Omega$ may contain
a nonzero integer not necessarily $1$ or $-1$. 
This means that an elementary exchange involves the quantity of one good
by more than one unit. 
Because we define utility functions on $\{0,1\}^n$, we have to
increase the dimension of the commodity space in order to accommodate such cases. 
To do so, we need to transform $\Omega$ to
a new unimodular exchange system $\widehat \Omega$  whose elements
are $0$, $-1$, or $+1$.

Given a unimodular exchange system $\Omega$, for each $h\in N$, let 
\begin{equation}
 a_h:=\max\bigl(\{1\}\cup\{|d_h| \mid d\in\Omega\}\bigr),
 \qquad k:=\sum_{h=1}^n a_h,
\end{equation}
and label the transformed coordinates by
\[
 I:=\{(h,t) \mid 1\le h\le n,\ 1\le t\le a_h\}.
\]
Let $e(h,t)$ denote the corresponding unit vector in
$\mathbb Z^I$ and $I_n$ the identity matrix of order $n$.
Define the within-good exchange system
\[
 \mathcal K:=\{\pm (e(h,t)-e(h,1)) \mid 1\le h\le n,\ 2\leq t\leq a_h\}.
\]

\begin{theorem}
\label{thm:splitting}
Let $\Omega\subseteq\mathbb Z^n$ be a unimodular exchange system.
With $(a_h)_{h=1}^n$ and $\mathcal K$ defined above, there exists
$F\in\mathbb Z^{k\times n}$ such that the system $\widehat\Omega:=F\Omega\cup\mathcal K\subseteq\{-1,0,1\}^I$ is a unimodular exchange system. 
\end{theorem}

Let us consider an example of three different goods: 
\[
 \Omega=\pm\{(1,1,1),(2,1,2),(1,2,2)\}.
\]
The vector $(2,1,2)$ means that two units of good 1, one unit of good 2 and two units of
good 3 form an elementary exchange. The vector $(1,2,2)$ means that one unit of good 1, two units of good 2 and two units of
good 3 form another elementary exchange.
The three displayed vectors form a unimodular basis of $\mathbb Z^3$,
and $a_1=a_2=a_3=2$. So we have three different blocks $\{1,2\}$, $\{3,4\}$, and $\{5,6\}$.
The first blocks represent copies of good 1, the second block copies of good 2 and the third block copies of
good 3. We can take
\[
F=
\begin{pmatrix}
1&1&-1\\
0&-1&1\\
1&1&-1\\
-1&0&1\\
1&1&-1\\
-1&-1&2
\end{pmatrix}.
\]
Then
\[
F\Omega
=
\pm\left\{(1,0,1,0,1,0),(1,1,1,0,1,1),(1,0,1,1,1,1)
\right\}.
\]
Consequently, the transformed exchange system is
\[
\widehat\Omega
=
\pm\left\{
\begin{aligned}
&(1,0,1,0,1,0),(1,1,1,0,1,1),(1,0,1,1,1,1),\\
&(-1,1,0,0,0,0),
(0,0,-1,1,0,0),
(0,0,0,0,-1,1)
\end{aligned}
\right\}\\
\]
From the last three vectors of this new system,
we understand that good 1 and good 2 are substitutes,
good 3 and good 4 are substitutes, and good 5 and good 6 are substitutes.
The first three vectors reflect complementarities of the goods.
So the new unimodular exchange system preserves the basic properties of the original system.

\section{Several Applications}
\label{sec:examples}

In this section, we offer several applications of practical importance and interest and examples of $\Omega$-discrete concave functions.
They include $M^{\natural}$-concave functions, $GM$-concave functions, path complements, consecutive circular systems,
component complements, consecutive intervals, specialist–supervisor utilities, and gross substitutes and complements with
multiple types of goods, directed supply networks, and bihierarchical complements. Throughout this section, 
all functions are defined on \(\{0,1\}^n\) and have nonempty effective domains. For brevity, we do not repeat this assumption in each definition.

\subsection{Gross substitutes and $M^\natural$-concavity}
\label{sec:gs-mnatural}

The gross substitutes condition was introduced by \citet{KelsoCrawford1982}; see Definition~\ref{def:classic-gs}. 
It has been widely studied for auction, equilibrium, and matching models by \cite{GulStacchetti1999,GulStacchetti2000}, \cite{Milgrom2000},
\cite{HatfieldMilgrom2005}, \cite{Ausubel2006},  \cite{MilgromStrulovici2009}, and \cite{ShiouraTamura2015} among others.
The notion of  $M^\natural$-concavity was introduced by \citet{MurotaShioura1999} and 
extensively discussed in \cite{Murota2003}. \citet{FujishigeYang2003} established the equivalence between gross substitutes and $M^\natural$-concavity.

\begin{definition}[$M^\natural$-concavity]
\label{def:mnatural}
A utility \(
u:\{0,1\}^n\to\R\cup\{-\infty\},
\)
with $B=\dom (u)$, is \emph{$M^\natural$-concave} if, for every $x,y\in B$ and every $h\in\suppp(x-y)$, at least one of the following alternatives holds:
\begin{enumerate}[label={\rm (\alph*)}]
\item $x-e(h),y+e(h)\in B$ and
\[
u(x)+u(y)
\leq
u(x-e(h))+u(y+e(h));
\]
\item there exists $l\in\suppm(x-y)$ such that $x-e(h)+e(l),\ y+e(h)-e(l)\in B$ and 
\[
u(x)+u(y) \leq u(x-e(h)+e(l))+u(y+e(h)-e(l)).
\]
\end{enumerate}
\end{definition}

Alternative (a) transfers good $h$ from $x$ to $y$. Alternative (b) swaps good $h$ for a good $l$ held by $y$ but not by $x$. 

\begin{proposition}
\label{prop:exact-mnatural}
A utility \(
u:\{0,1\}^n\to\R\cup\{-\infty\}\)
with a nonempty effective domain is $\Omega_{GS}$-discrete concave if and only if it is $M^\natural$-concave.
\end{proposition}

Combining Proposition~\ref{prop:exact-mnatural} and the theorem of \citet{FujishigeYang2003}, we obtain the following equivalence. 

\begin{corollary}[Gross substitutes]
\label{cor:gs-equivalence}
Let \( u:\{0,1\}^n\to\R \cup \{-\infty\}\) be a function with a nonempty effective domain.  Then the following are equivalent:

(i) $u$ is $\Omega_{GS}$-discrete concave;

(ii) $u$ is $M^\natural$-concave;

(iii) $u$ satisfies gross substitutes.

\end{corollary}

It is worth pointing out that the matrix whose columns are the vectors of the set  $\Omega_{GS}$
is totally unimodular. The class of totally unimodular matrices has found applications in general implementation models;
see, e.g., \cite{PyciaUnver2015} and \cite{LangYang2026}.

For exposition, in the remainder of this section,
we may not specify the effective domain for every utility construction,
with each utility understood to equal $-\infty$ outside its
effective domain. The following function gives an example of $M^\natural$-concave functions. It combines a standard quadratic \(M^\natural\)-concave function with a fixed cost perturbation by a bundle $z$. Let $a\in\mathbb R^n$ and $0<\beta< 1$. Fix $z\in\{0,1\}^n$. Define $u: \{0,1\}^n\to \R\cup \{-\infty\}$ by
\[
u(x)=a\cdot x
-\frac12\left[
\sum_{i=1}^n x_i^2
+\left(\sum_{i=1}^n x_i\right)^2
\right]
-\beta\,\mathbbm 1_{z}(x),
\]
where $\mathbbm 1_{z}(x)=1$ if $x=z$, otherwise it is $0$.

\subsection{Gross substitutes and complements}
\label{sec:gm-concavity}

Gross substitutes and complements (GSC) accommodate complementarity across two classes of goods while retaining substitutability within each class. This condition was introduced 
and formulated by \citet{SunYang2006} using demand correspondences and further developed by \citet{SunYang2009,HKMOW2013,HKMOW2019}.   
Recall that  \(
N=S_1\sqcup S_2
\) is a partition of items and 
\[
\begin{aligned}
\Omega_{GSC}
={}
\{\pm e(h)\mid h\in N\}&\cup
\{\pm(e(h)-e(l))\mid
h,l\in S_k,\ h\neq l,\ k\in\{1,2\}\}\\
&\cup
\{\pm(e(h)+e(l))\mid h\in S_1,\ l\in S_2\}.
\end{aligned}
\]

The following function was introduced by \citet{ShiouraYang2015}.
\begin{definition}[GM-concavity]
\label{def:gm-concavity}
A utility \(
u:\{0,1\}^n\to\R\cup\{-\infty\}\) with $B=\dom (u)$ is 
\emph{GM-concave}, if, for every $x,y\in B$, every
$h\in\suppp(x-y)$, and the class $S_k$ containing $h$,
\[
\begin{aligned}
u(x)+u(y)
\leq
\max\Bigl\{&
u(x-e(h))+u(y+e(h)),\\
&
\max_{l\in\suppm(x-y)\cap S_k}
\bigl[
u(x-e(h)+e(l))+u(y+e(h)-e(l))
\bigr],\\
&
\max_{l\in\suppp(x-y)\cap S_k^c}
\bigl[
u(x-e(h)-e(l))+u(y+e(h)+e(l))
\bigr]
\Bigr\},
\end{aligned}
\]
where infeasible terms are interpreted as $-\infty$.
\end{definition}

The first alternative transfers good $h$ alone. The second exchanges $h$
for a good in the same class, while the third transfers $h$ together with
a good in the other class. Thus goods within the same class behave as
substitutes, whereas goods across the two classes behave as complements.

\begin{proposition}
\label{prop:exact-gm}
Let \(u:\{0,1\}^n\to\R\cup\{-\infty\}
\) be a function with a nonempty effective domain. Then the following statements
are equivalent:

(i) $u$ is  ${GM}$-concave;

(ii) $u$ is $\Omega_{GSC}$-discrete concave;

(iii) $u$ satisfies gross substitutes and complements.
\end{proposition}

\subsection{GSC with two or more types of goods}

It is natural to ask whether and how GSC can be extended to more than two different types of
goods in the sense that goods of the same type are substitutes, but goods across different types are
complements. For example, goods of type, class, or group 1 are cars, goods of class 2 are houses, and goods of class 3 are laptops.

Let $S_1,\ldots, S_m$ be $m\ge 2$ disjoint sets and let $N=S_1\sqcup\cdots\sqcup S_m$. 
Assume that goods in each group are substitutes and can be complements across any two different
groups. Let $\Omega_{mGSC}$ contain $\pm (e(h)-e(l))$ for all $h,l\in S_i$ with $h\ne l$ and for each $i\in \{1,\cdots, m\}$, 
$\pm (e(h)+e(l))$ for at least one $h\in S_i$ and at least one $l\in S_j$ for any $i,j\in \{1,\cdots, m\}$ with $i\ne j$, and $\pm e(h)$ for
all $h\in N$.

We say that $S_1,\ldots, S_m$ form \emph{essentially gross substitutes and complements}(EGSC) if
there exists a partition $(\widehat{S}_1,\widehat{S}_2)$ of $\cup_{h=1}^mS_h$ such that
the system $\Omega_{mGSC}$ satisfies 
\[
\begin{array}{cll}
\Omega_{mGSC} &\subseteq & \{\pm(e(h)-e(l))\mid  h,l\in \widehat{S}_k, \, h\ne l, \,\, k=1,2\}\\
& & \cup \{\pm(e(i)+e(j))\mid  i\in \widehat{S}_1, j\in \widehat{S}_2 \}\cup \{\pm e(h)\mid h\in N\}.
\end{array}
\]
Clearly, if  $S_1,\ldots, S_m$ form {essentially gross substitutes and complements}, 
they can be easily extended  to gross substitutes and complements. 

\begin{proposition}\label{prop:mGSC}The system $\Omega_{mGSC}$ is unimodular if and only if 
$S_1,\ldots, S_m$ form essentially gross substitutes and complements.
\end{proposition}

\cite{BaldwinKlemperer2014}, \cite{Teytelboym2014}, and \cite{SunYang2011} independently give
 the sufficiency part of the proposition.  

Consider an example of three types of goods: tables, chairs,
and lamps, each with two varieties. They are represented by $A=\{a_1,a_2\}$,
$B=\{b_1,b_2\}$, and $C=\{c_1,c_2\}$. There are three within-group substitute adjustments  $e(a_1)-e(a_2)$, $e(b_1)-e(b_2)$, and $e(c_1)-e(c_2)$. 
There are three cross-two-group complement adjustments $e(a_1)+e(b_2), e(b_1)+e(c_2)$, and $e(c_1)+e(a_2)$.
 The resulting matrix is given by

\[
\left(\;\begin{matrix}
 1             & 0             & 0             &1&0&0\\
 \mathllap{\scalebox{0.8}[1]{$-$}}1  & 0             & 0             &0&0&1\\
 0             & 1             & 0             &0&1&0\\
 0             & \mathllap{\scalebox{0.8}[1]{$-$}}1  & 0             &1&0&0\\
 0             & 0             & 1             &0&0&1\\
 0             & 0             & \mathllap{\scalebox{0.8}[1]{$-$}}1  &0&1&0
\end{matrix}\right).
\]
The matrix is not unimodular. This example violates the condition of the above proposition.

In spite of the previous negative example, the gross substitutes
and complements condition can be generalized in the following way.   
Assume that there are $m\ge 2$ different classes of goods such as cars, houses, chairs, etc.
They are represented by $S_1$, $\cdots$, $S_m$. Each class contains at least one item. 
Let $N=\{1,\cdots, n\}=\cup_{k=1}^m S_k$.   Fix an ordering of the classes and
choose a designated good $b_k\in S_k$ for each $k=2,\ldots,m-1$. Let  $\mathcal C_1=\{\pm e(h) \mid h\in N\}$ and 
$\mathcal S_m=\{\pm (e(i)-e(j))\mid i,j\in S_k, i\ne j, k=1,\cdots,m\}$. Define the complementary elementary adjustments by
\[
\begin{aligned}
\mathcal C_{12}
&=\{\pm (e(i)+e(j))\mid i\in S_1, j\in S_2\},\\
\mathcal C_{1t}
&=\{\pm (e(i)+\sum_{k=2}^{t-1}e(b_k)+e(j))\mid
i\in S_1,\ j\in S_t\},
&& 3\leq t\leq m,\\
\mathcal C_{st}
&=\{\pm(\sum_{k=s}^{t-1}e(b_k)+e(j))\mid
j\in S_t\},
&&2\leq s<t\leq m.
\end{aligned}
\]
Consider the set
\[
\Omega_m=\mathcal C_1 \cup  \mathcal S_m\cup (\cup_{t=2}^m\mathcal C_{1t})
\cup (\cup_{2\leq s<t\leq m}\mathcal C_{st}).
\]
Thus, each complementary elementary adjustment  selects one good from
each class in a consecutive block, using designated goods
in the intermediate classes.  

\begin{proposition}\label{prop:delivery-network}
For every choice of classes, their ordering, and designated
goods, the set $\Omega_m$ is a unimodular exchange system.  
\end{proposition}

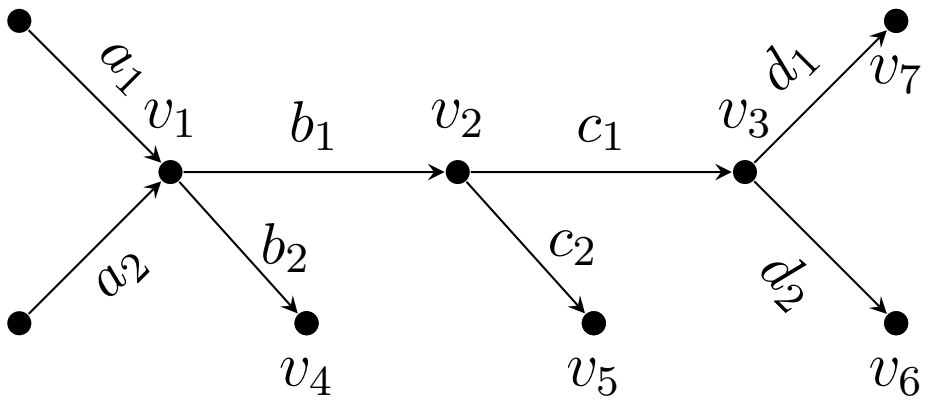
\begin{figure}[!ht]
\begin{center}
\begin{tikzpicture}[>=stealth,scale=1,transform shape,
  dot/.style={circle,fill=black,inner sep=1.6pt},
  good/.style={font=\small},
  class/.style={font=\small\bfseries}]

\node[dot] (a1) at (-1,1) {};
\node[dot] (a2) at (-1,-1) {};
 \node[dot,label=above:$v_1$] (v1) at (0,0) {};
  \node[dot] (b2) at (0.9,-1) {};

  \node[dot,label=above:$v_2$] (v2) at (1.9,0) {};
  \node[dot] (c2) at (2.8,-1) {};

  \node[dot,label=above:$v_3$] (v3) at (3.8,0) {};
\node[dot] (d1) at (4.8,1) {};
\node[dot] (d2) at (4.8,-1) {};

  \draw[->] (a1)--node[good,above,sloped] {$a_1$}(v1);
  \draw[->] (a2)--node[good,below,sloped] {$a_2$}(v1);

  \draw[->] (v1)--node[good,above] {$b_1$}(v2);
  \draw[->] (v1)--node[good,right] {$b_2$}(b2);

  \draw[->] (v2)--node[good,above] {$c_1$}(v3);
  \draw[->] (v2)--node[good,right] {$c_2$}(c2);

  \draw[->] (v3)--node[good,above,sloped] {$d_1$}(d1);
  \draw[->] (v3)--node[good,below,sloped] {$d_2$}(d2);

  \node[dot,label=below:$v_7$] (d1) at (4.8,1) {};

\node[dot,label=below:$v_4$] (b2) at (0.9,-1) {};

\node[dot,label=below:$v_5$] (c2) at (2.8,-1) {};
\node[dot,label=below:$v_6$] (d2) at (4.8,-1) {};

\end{tikzpicture}
\end{center}
\caption{A delivery network across four hubs.}
\label{fig:transport-hubs}
\end{figure}

A natural example is a delivery network consisting of a sequence of connected hubs. Each class $S_k$ represents the service options at hub $k$, with services within the same class being substitutes because they perform similar local tasks. A shipment traveling across multiple hubs requires a complementary package of services: it can choose its initial collection and final delivery services, while relying on fixed connections at intermediate hubs to move onward. Shipments may also begin or end at intermediate hubs, generating complementary packages over different consecutive segments. Thus, the system captures an environment with substitution within hubs and complementarity across hubs. Figure \ref{fig:transport-hubs} illustrates a delivery network with four hubs that each hub has two local service options. There are consumers in three hubs $v_1$, $v_2$, $v_3$, and communities $v_4$, $v_5$, $v_6$ and $v_7$.
Consumers in each hub or community can have services (i.e., all directed paths) available to them.

Let  $m\ge3$ and write $q_t(x)=\sum_{h\in S_t}x_h$. Consider the effective domain
$B=\{x\in\{0,1\}^n \mid q_1(x)=q_2(x),\,\, q_t(x)=1\ \text{for }t=3,\ldots,m\}$.
For $x\in B$, if $x_i=1$, $x_j=1$, $i\in S_1$, and $j\in S_2$, then form a pair $(i,j)$. 
Let $\mathcal K(x)$ be the collection of all sets of such defined pairs in which no good appears more than once. For each $K\in \mathcal K(x)$,
write $K_{ij}=1$ if $(i,j)\in K$, and $K_{ij}=0$ otherwise. For any $c\in \R^{S_1\times S_2}_+$, the utility function $u_1: \{0,1\}^n\to \R\cup\{-\infty\}$  given by
\[
u_1(x)=-\min_{K\in\mathcal K(x)}
       \sum_{i\in S_1}\sum_{j\in S_2}c_{ij}(1-K_{ij})
\]
is $\Omega_m$-discrete concave. For another example, let $z_k(x)=x_{b_k}$ for $2\le k\le m-1$, and let
$z_k(x)=1-\prod_{h\in S_k}(1-x_h)$ for $k=1,m$.
For any $\gamma\in\mathbb R$, $a\in\mathbb R^n$, and
$\lambda\in\R_{+}^{m-1}$, the utility function $u_2: \{0,1\}^n\to \R\cup \{-\infty\}$ given by
\[
u_2(x)=\gamma+\sum_{h\in N}a_hx_h
+\sum_{k=1}^{m-1}\lambda_k z_k(x)z_{k+1}(x)
\]
is $\Omega_m$-discrete concave.

\subsection{ Path complements}

Let $N=\{1,\ldots, n\}$ for a positive integer $n$. Let ${\mathcal B}$ be a nonempty set of $2^N$.
Each element in $\mathcal B$ is called \emph{a pair} if it contains only two elements.
Two distinct pairs $A$ and $B$ in $\cal B$ are {\it coupled} if they have one element in common.
Let $H({\cal B})=\{B\in {\mathcal B}\mid |B|=2 \}$ and $V(H({\cal B}))=\cup_{B\in H({\cal B})}B$. The set $H(\cal B)$ is \emph{simple} if for every $h\in V(H(\cal B))$,
at most two distinct elements $B_1$ and $B_2$ in $H(\cal B)$ contain $h$. The set $H(\cal B)$ is \emph{ring free} if it does not contain
any distinct elements $\{h_1,h_2\}, \{h_2,h_3\},\ldots, \{h_{t-1},h_t\}, \{h_t, h_1\}$ that form a ring.
A sequence of distinct pairs $\{h_1,h_2\}, \{h_2,h_3\},\ldots, \{h_{t-1},h_t\}$ in $H(\cal B)$ forms \emph{a path} if
$h_1\ne h_t$ and there exists neither $\{h_0,h_1\}$ nor $\{h_t, h_{t+1}\}$ in $H(\cal B)$ with $h_0\notin \cup_{s=1}^{t-1}\{h_s,h_{s+1}\}$ or
 $h_{t+1}\notin \cup_{s=1}^{t-1}\{h_s,h_{s+1}\}$.
 Let $P$ be the set of all paths formed by pairs in $H(\cal B)$. Let $P^1\subset P$ and $P^2\subset P$ with $P^1\cup P^2=P$, $P^1\cap P^2=\emptyset$, $P^1\ne \emptyset$ and $P^2\ne \emptyset$. 
 An element $B\in \mathcal B$ is said to be \emph{pair-generated} if $B\in H(\cal B)$ or $B\in P$. 
 An element $B\in \mathcal B$ is said to be \emph{path-generated} if it is the union of a path in $P^1$ and a path in $P^2$. 
The set $\cal B$ is said to be \emph{a path complement} if it can contain some unit vectors, any other element in $\cal B$ is generated by pairs or paths, 
and the set $H(\cal B)$ is simple and ring free.  Let $S({\cal B})=\{h\in N\mid \{h\}\in {\cal B}\}$.

\begin{proposition}[Path complements]
\label{prop:path-complement}
Suppose $\mathcal{B}$ is path complements. The set $\Omega_{PC}=\{\pm \mathbf{1}_B \in \pm \{0,1\}^n \mid B\in \mathcal{B}\}$
is a unimodular exchange system. 
\end{proposition}

For any $\gamma\in\mathbb R$ and $\lambda\in\mathbb R_+^{\mathcal B}$, the utility function $u_1:\{0,1\}^n\to \R\cup \{-\infty\}$  given by
\[
\begin{aligned}
u_1(x)
={}\gamma
+\sum_{B\in {\cal B}} \lambda_B\prod_{h\in B}x_h,
\end{aligned}
\]
is an example of $\Omega_{PC}$-discrete concave functions.

Consider another example. Let $P\in P^1,Q\in P^2$ be two paths with $P\cup Q\in\mathcal B$. Take any $c$ and $r$ with $0<c<r<3c$. Then
 $u_2:\{0,1\}^n\to \R\cup \{-\infty\}$  given by
\[
u_2(x)=r\, (\prod_{h\in P}x_h+\prod_{h\in Q}x_h) -c\,(\prod_{h\in P}x_h+\prod_{h\in Q}x_h)^2
\]
is another example of $\Omega_{PC}$-discrete concave functions.

Let us illustrate a practical application of path complements. 
Consider a university offering majors in two separate groups: mathematics and other sciences, e.g., statistics and economics. Let $P_M=\{M_1,M_2,M_3\}$, $P_S=\{S_1,S_2\}$, and $P_E=\{E_1,E_2\}$, with courses ordered from introductory to advanced within each
major. The university accepts two types of enrollment requests: consecutive courses within each major, or two majors for a joint degree combining mathematics with statistics or economics. The family $\mathcal B$ consists of all nonempty course packages within the three majors, including singletons, together with the two
joint-degree majors. Then $H(\mathcal B)=\{\{M_1,M_2\},\{M_2,M_3\},\{S_1,S_2\},
\{E_1,E_2\}\}$ as its edge set.
The pairs $\{M_1,M_2\}$ and $\{M_2,M_3\}$ are coupled and their union
$\{M_1,M_2,M_3\}$
is pair-generated. The three majors form the
maximal paths.  Set $P^1=\{\{M_1,M_2,M_3\}\}$ and $P^2=\{\{S_1,S_2\}, \{E_1,E_2\}\}$.
The two path-generated elements are $\{M_1,M_2,M_3,S_1,S_2\}$ and $\{M_1,M_2,M_3,E_1,E_2\}$. 

The matrix whose columns are the seven non-singleton blocks is given by

\[
\renewcommand{\arraystretch}{1.15}
\begin{array}{r}
M_1\\
M_2\\
M_3\\
S_1\\
S_2\\
E_1\\
E_2
\end{array}
\!\begin{pmatrix}
1&0&0&0&1&1&1\\
1&1&0&0&1&1&1\\
0&1&0&0&1&1&1\\
0&0&1&0&0&1&0\\
0&0&1&0&0&1&0\\
0&0&0&1&0&0&1\\
0&0&0&1&0&0&1
\end{pmatrix}.
\]

\subsection{Consecutive circular systems}

Take an integer $n\ge 1$ and an integer $k\ge 2$.
Let $N(k)=\{1,2,\ldots, kn\}$.
Let ${\cal B}$ be a nonempty set of $2^{N(k)}$.
The family $\cal B$ is {\it circular} if it exactly contains  $\{h, \cdots, h+(n-1)\}$ for every $h\in N(k)$ with $nk+h:=h$ for $h=1,\cdots,n-1$. We call the family \emph{the $n$-consecutive
circular system.}   Consider the system $\{\mathbf{1}_B\in \{0,1\}^{kn}\mid B\in {\cal B}\}$ for $n\ge 1$ and $k\ge 2$. 
So every element $x$ in the system is a $kn$-vector and has exactly $n$ 1's as its coordinates. 
Clearly, the system is the set of unit vectors in $\R^k$ for $n=1$ and $k\ge 2$.
The following proposition holds for any integer $n\ge 1$ and any integer $k\ge 2$ and is surprisingly general.

\begin{proposition}\label{prop:circular-complements}
Let $\mathcal{B}$ be an $n$-consecutive circular with any integers $n\geq 1$ and $k\geq 2$. The system 
$\Omega_{CCS}=\{\pm \mathbf{1}_B \in \pm \{0,1\}^{kn} \mid  B\in {\mathcal B}\}$ is a unimodular exchange system.
\end{proposition}
The special circular systems with $n=2$ and an integer $k\ge 2$  have been studied by \cite{BartholdiOrlinRatliff1980}; see also \cite{BaldwinKlemperer2019}.

Given $\gamma\in\mathbb R$ and $\lambda\in \R^{\mathcal B}$, define  $u_1: \{0,1\}^{kn}\to \R\cup\{-\infty\}$ by
\[
u_1(x)=\gamma+\sum_{B\in\mathcal B}\lambda_B\prod_{h\in B}x_h.
\]
Then $u_1$ is an example of $\Omega_{CCS}$-discrete concave functions.
Consider another example. For each $B\in\mathcal B$, choose a subset $\overline B\subseteq B$ with $|\overline B|\leq \ell$ for a fixed integer $\ell$ with $1\le \ell<n$. 
Then the function $u_2: \{0,1\}^{kn}\to \R\cup\{-\infty\}$ given by 
\[
u_2(x)=\gamma+\sum_{B\in\mathcal B}\lambda_B\prod_{h\in\overline{B}}x_h,
\]
is another example of $\Omega_{CCS}$-discrete concave functions.

A practical example of the circular system is the allocation of shared cloud computing capacity. Each firm reserves four consecutive hours as one contract for an uninterrupted computing task. The 24 hourly slots form a daily cycle, allowing contracts to cross midnight. Hours within each contract are complements, while overlapping contracts create competition for scarce capacity.

 \subsection{Component complements}

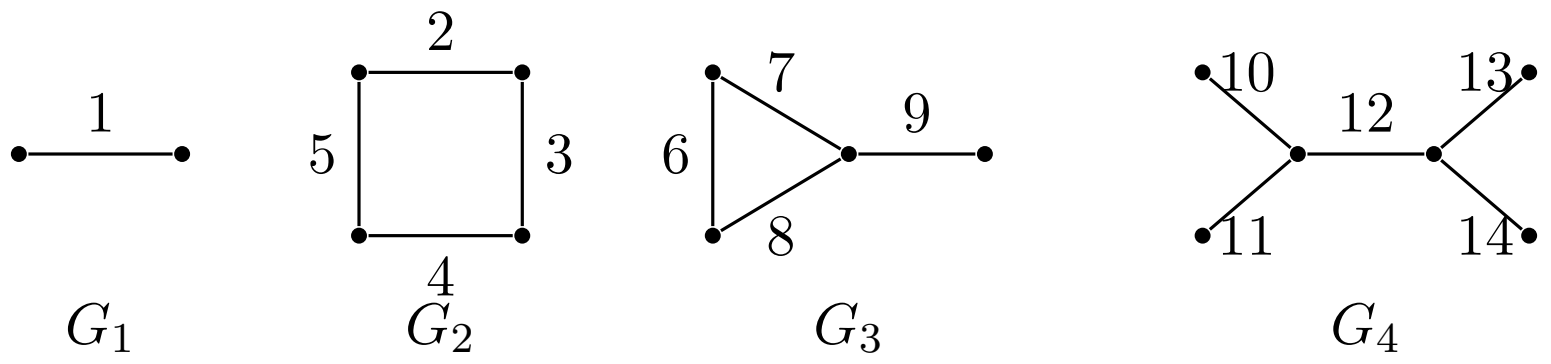
\begin{figure}[htbp]
\centering
\begin{tikzpicture}[
    scale=0.9,
    color=black,
    line width=0.6pt,
    font=\small,
    vertex/.style={circle,fill=black,inner sep=0pt,minimum size=3pt}
]

 \foreach \name/\x/\y in {
    a/0/0, b/1.2/0,
    c/2.5/0.6, d/3.7/0.6, e/3.7/-0.6, f/2.5/-0.6,
    g/5.1/0.6, h/5.1/-0.6, i/6.1/0, j/7.1/0,
    k/8.7/0.6, l/8.7/-0.6, m/9.4/0,
    n/10.4/0, o/11.1/0.6, p/11.1/-0.6
}{
    \node[vertex] (\name) at (\x,\y) {};
}

 \draw (a) -- node[above] {$1$} (b);

 \draw (c) -- node[above] {$2$} (d);
\draw (d) -- node[right] {$3$} (e);
\draw (e) -- node[below] {$4$} (f);
\draw (f) -- node[left]  {$5$} (c);

 \draw (g) -- node[left]  {$6$} (h);
\draw (g) -- node[above] {$7$} (i);
\draw (h) -- node[below] {$8$} (i);
\draw (i) -- node[above] {$9$} (j);

 \draw (m) -- node[above left, xshift=9pt]  {$10$} (k);
\draw (m) -- node[below left, xshift=9pt]  {$11$} (l);
\draw (m) -- node[above]       {$12$} (n);
\draw (n) -- node[above right, xshift=-9pt] {$13$} (o);
\draw (n) -- node[below right, xshift=-9pt] {$14$} (p);
 
 \node at (0.6,-1.28) {$G_1$};
\node at (3.1,-1.28) {$G_2$};
\node at (6.1,-1.28) {$G_3$};
\node at (9.9,-1.28) {$G_4$};

\end{tikzpicture}
\caption{Component complements.}
\label{fig:four-components}
\end{figure}

Let $G=(V,N)$ be an arbitrary network, where $V$ is a nonempty finite set of vertices and $N=\{1, \cdots, n\}$ is
the set of $n\ge 2$ edges. Let $G_1,\ldots,G_m$ be the connected components of $G$.
We divide $G_1$, $\ldots,$ $G_m$ into two disjoint groups $C_1$ and $C_2$. Let $C=C_1\cup C_2$.
A family ${\cal B}\subseteq 2^N$ is said to be \emph{component-complement} if $B$ is either a component of $G$ or a union of a component in $C_1$ and a component in $C_2$.
For simplicity, each element $B$ in $\cal B$ also represents its edge set, i.e., $B$ is the set of all edges it contains. Figure \ref{fig:four-components} illustrates a network with four components that include paths, circuits, and other forms of connected subnetworks.

\begin{proposition}[Component complements]
\label{prop:component-complements}
Suppose that $\mathcal{B}$ is component-complement. The set $\Omega_{CC}=\{\pm \mathbf{1}_B \in \pm  \{0,1\}^n \mid B\in \mathcal{B}\}$
is a unimodular exchange system. 
\end{proposition}
For any $\gamma\in\mathbb R$ and
$\lambda\in\mathbb R_+^{\mathcal B}$, the utility functions $u_1, u_2:\{0,1\}^n\to \R\cup \{-\infty\}$  given by
\[
\begin{aligned}
u_{1}(x)
={}\gamma
+\sum_{B\in {\cal B}} \lambda_B\prod_{h\in B}x_h,
\end{aligned}
\]
and
\[
u_2(x)=\gamma+
\sum_{B\in\mathcal B}\lambda_B
\prod_{h\in B}(1-x_h),
\]
are two examples of $\Omega_{CC}$-discrete concave functions.

Component complements arise naturally when firms compete for operating rights of using such as telecommunications networks, transportation networks, electric power networks, or gas pipeline networks. Connected components or networks create synergies and are more valuable than disjoint pieces of networks. 

Path complements and component complements are logically independent.
On $N=\{1,2,3,4\}$, let
$\mathcal B_{\mathrm{path}}=\{\{1\},\{1,2\},\{3,4\},N\}$
and $\mathcal B_{\mathrm{com}}=\{\{1,2\},\{1,3\},\{1,4\}\}$.
The former is path complement: its two disjoint pairs lie in opposite
groups, and $N$ is their union. It is not component complement:
$\{1\}$ and $\{1,2\}$ force $\{1\}$ and $\{2\}$ to be separate
components, so $N$ contains at least three components.
The latter is component complement: take four single-edge components,
placing $\{1\}$ in $C_1$ and the others in $C_2$.
It is not path complement because good $1$ belongs to three pairs,
violating simplicity.

\subsection{Consecutive intervals}

Let $N=\{1,\ldots, n\}$ for a positive integer $n$. Let ${\cal B}$ be a nonempty set of $2^N$.
For any $a,b\in N$ with $1\le a \le b \le n$, define $\langle a,b\rangle=\{h\in N\mid a\le h\le b\}$.
We call $\langle a,b\rangle$ {\it a consecutive interval}. The family $\cal B$ is {\it consecutive interval} if
every member of $\cal B$ is a consecutive interval. The consecutive intervals are totally unimoudular by \citet{Schrijver1986} and 
are related to the consecutive games studied by \citet{GreenbergWeber1986}; see also~\cite{BaldwinKlemperer2019}.

\begin{proposition}Suppose $\mathcal{B}$ is consecutive interval. The set $\Omega_{CI}=\{\pm \mathbf{1}_B \in \pm \{0,1\}^n\mid B\in \mathcal{B}\}$
is a unimodular exchange system. 
\end{proposition}

For any given $\gamma\in\R$ and $\lambda\in \R^{\mathcal{B}}_+$, the utility function $u_1: \{0,1\}^n\to \R\cup\{-\infty\}$ given by 
\[
\begin{aligned}
u_{1}(x)
={}\gamma
+\sum_{B\in {\cal B}} \lambda_B\prod_{h\in B}x_h,
\end{aligned}
\]
is an example of $\Omega_{CI}$-discrete concave functions. For a second example, let $P,Q\in\mathcal B$ be disjoint adjacent intervals with $P\cup Q\in\mathcal B$. For $0<r<c$, the utility function  $u_2: \{0,1\}^n\to \R\cup\{-\infty\}$ given by 
\[
u_2(x)=
r(\prod_{h\in P}x_h+\prod_{h\in Q}x_h)
-c(\prod_{h\in P}x_h-\prod_{h\in Q}x_h)^2,
\]
 is another example of $\Omega_{CI}$-discrete concave functions.

\subsection{Bihierarchical complements}
\label{subsec:bihierarchical-exchange-systems}

Let $N$ be a finite set of indivisible goods. A family $\mathcal H\subseteq 2^N$
is a \emph{hierarchy} (or \emph{laminar family}) if, for every $B,B'\in\mathcal H$,
either $B\subseteq B'$, $B'\subseteq B$, or $B\cap B'=\emptyset$.
A family $\mathcal B\subseteq 2^N$ is a \emph{bihierarchy} if
$\mathcal B=\mathcal B_1\cup\mathcal B_2$ and $\mathcal B_1\cap\mathcal B_2=\emptyset$ for two hierarchies $\mathcal B_1$ and $\mathcal B_2$. 
Bundles in different hierarchies may share goods.

For a given nonempty bihierarchy $\cal B$,
consider the set
\[
  \Omega_{\mathrm{BH}}=\{\,\pm\mathbf{1}_B\in \pm \{0,1\}^n \mid B\in\mathcal B\}.
\]
The matrix with columns $\mathbf{1}_B$ is totally unimodular
\citep[proof of Theorem~1]{BCKM2013}, and adjoining the negatives of its
columns preserves this property.
We call $\Omega_{\mathrm{BH}}$ \emph{a bihierarchical complements system.}
\begin{proposition}[Bihierarchical Complements]
\label{prop:Bihierarchical-complements}
Suppose that $\mathcal{B}$ is a nonempty bihierarchy. The set $\Omega_{{\rm BH}}$
is a unimodular exchange system. 
\end{proposition}

Let us illustrate an example with $N=\{1,2,3,4,5\}$ of five indivisible items.
Good 1 represents a knife, good 2 a fork, good 3 a spoon, good 4 chopsticks, and good 5 a plate.
Consider the following two disjoint hierarchies whose union forms a bihierarchy.
\[
\begin{aligned}
  \mathcal B_1 &= \bigl\{\{1,2,3,5\},\,\{1,3\},\,\{2,5\}\bigr\},\\
  \mathcal B_2 &= \bigl\{\{1,2,4,5\},\,\{1, 2\},\,\{4,5\}\bigr\}.
\end{aligned}
\]
We say that two sets $B_1$ and $B_2$ of goods \emph{overlap properly} if they
satisfy $B_1\cap B_2\ne \emptyset$,  $B_1\setminus B_2\ne \emptyset$, and $B_2\setminus B_1\ne \emptyset$. A hierarchy does not accept any properly overlapping sets of goods.
Suppose that ${\cal B}_1$ would accept two sets of goods $\{1,2,3\}$ and $\{3,5\}$.
Imagine that if a consumer buys these two sets, then the consumer would
have a complete set $\{1,2,3,5\}$ but waste a spoon 3. This means that
a hierarchy rules out any wasteful use of scarce resources.

For any $\gamma\in\mathbb R$ and $\lambda\in \R^{\mathcal B}_+$, the utility functions $u_1: \{0,1\}^n\to \R\cup\{-\infty\}$ defined by  
\[
u_1(x)=\gamma+\sum_{B\in\mathcal B}\lambda_B\prod_{h\in B}x_h
\]
 is an example of $\Omega_{BH}$-discrete concave functions. For another example,  let $K\subseteq N$ with $K\notin\mathcal B$.  For any $\gamma\in\mathbb R$, and $\lambda\in \R^{\cal B}_+$, the utility function $u_2: \{0,1\}^n\to \R\cup\{-\infty\}$  given by
\[
u_2(x)=\gamma+\sum_{B\in\mathcal B}\lambda_B
\prod_{i\in B\cap K}x_i,
\] 
 is another example of $\Omega_{BH}$-discrete concave functions.


\subsection{Directed supply networks}
\label{subsec:directed-supply-networks}

Let $D=(V,A)$ be an arbitrary but finite directed supply network.
Each node in $V$ represents a group of buyers, suppliers, or intermediaries. Each arc
$e=(u,v;r)\in A$ leaves node $u$ and enters $v$ through route $r$. The nodes $u$ and $v$ are
called the tail and the head of the arc, respectively.
Through the arc, goods can be supplied from $u$ to
$v$ via route $r$. Identify the set $A$ of goods with $N=\{1,\ldots,n\}$.
For each node $v\in V$, let $S_v\subseteq N$ be its outgoing arcs, and let $D_v\subseteq N$ be its incoming arcs. Define
$M\in\{-1,0,1\}^{N\times V}$, with rows indexed by arcs and columns
indexed by nodes, by
\[
M(i,v)=
\begin{cases}
\phantom{-}1, & \text{if } i\in S_v,\\
-1, & \text{if } i\in D_v,\\
0, & \text{otherwise}.
\end{cases}
\]
Let $M_{v}=\mathbf{1}_{S_v}-\mathbf{1}_{D_v}$ denote $v$-th column of the matrix for each node $v\in V$. 
Note that multiple arcs from one node to another, directed paths, and directed cycles are allowed. So, the network can be simple or complicated. 
When the network is simple, the matrix $M$ is totally unimodular \citep{Schrijver1986}. 
The same conclusion also holds when the network is complicated and arbitrary.
Hence, we have 
\begin{proposition}[Directed Supply Networks]
\label{prop:DSN}
Let $D=(V,A)$ be any given nonempty finite directed supply network. The corresponding set $\Omega_{DSN}
=\{\pm M_{v}\mid v\in V\}$ is a unimodular exchange system. 
\end{proposition}

 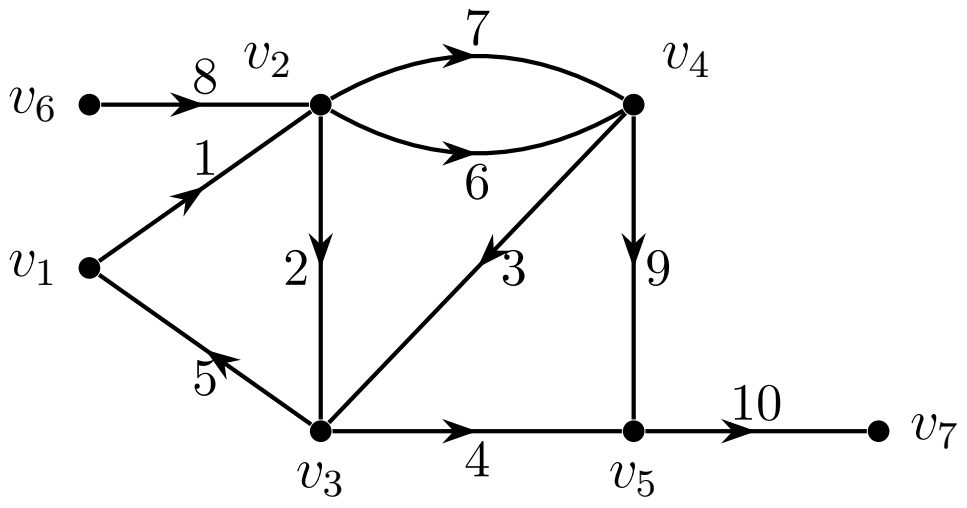
\begin{figure}[!ht]
\centering
\begin{tikzpicture}[
  scale=0.9,transform shape,
  dot/.style={circle,fill=black,inner sep=1.6pt},
  every label/.style={font=\normalsize},
  arc label/.style={font=\small,inner sep=2pt},
  arc/.style={
    line width=0.8pt,
    decoration={
      markings,
      mark=at position 0.5 with {
        \arrow{Stealth[length=2.3mm,width=1.6mm]}
      }
    },
    postaction={decorate}
  }
]
  \node[dot,label=left:$v_1$]        (v1) at (0,0)      {};
  \node[dot,label=above left:$v_2$]  (v2) at (1.7,1.2)  {};
  \node[dot,label=below:$v_3$]       (v3) at (1.7,-1.2) {};
  \node[dot,label=above right:$v_4$] (v4) at (4,1.2)    {};
  \node[dot,label=below:$v_5$]       (v5) at (4,-1.2)   {};
  \node[dot,label=left:$v_6$]        (v6) at (0,1.2)    {};
  \node[dot,label=right:$v_7$]       (v7) at (5.8,-1.2) {};

  \draw[arc] (v1) --
    node[arc label,midway,above] {$1$} (v2);
  \draw[arc] (v2) --
    node[arc label,midway,left] {$2$} (v3);
  \draw[arc] (v4) --
    node[arc label,midway,right,xshift=2.5pt] {$3$} (v3);
  \draw[arc] (v3) --
    node[arc label,midway,below] {$4$} (v5);
  \draw[arc] (v3) --
    node[arc label,midway,below] {$5$} (v1);
  \draw[arc] (v2) to[bend right=30]
    node[arc label,midway,below] {$6$} (v4);
  \draw[arc] (v4) --
    node[arc label,midway,right] {$9$} (v5);
  \draw[arc] (v6) --
    node[arc label,midway,above] {$8$} (v2);
  \draw[arc] (v2) to[bend left=30]
    node[arc label,midway,above] {$7$} (v4);
  \draw[arc] (v5) --
    node[arc label,midway,above] {$10$} (v7);

\end{tikzpicture}
\caption{A directed supply network}
\label{fig:directed-supply-network}
\end{figure}

Figure~\ref{fig:directed-supply-network} illustrates a supply network, where node $v_6$ has suppliers or buyers, while node $v_7$ has only buyers, where all other nodes
can have intermediaries, buyers, or suppliers. There are two arcs $6$ and $7$ through which goods can be delivered from $v_2$ to $v_4$.
We give column $M_{v_3}=(0,-1,-1,1,1,0,0,0,0,0)^\top$ as an illustration.

For $\gamma\in\R$ and $\lambda\in\R_+^V$, the utility functions
$u_1, u_2:\{0,1\}^n\to\R\cup\{-\infty\}$ given by
\[
u_1(x)=\gamma+\sum_{v\in V}\lambda_v
\prod_{i:M(i,v)=1}x_i
\prod_{i:M(i,v)=-1}(1-x_i).
\]
and
\[
u_2(x)=\gamma+\sum_{v\in V}\lambda_v
\prod_{i:M(i,v)=1}x_i,\]
 are examples of $\Omega_{DSN}$-discrete concave functions.

\subsection{Specialist--supervisor complementarity}\label{ex:cographic-complements}

Let \(n=4\), and let \(\Omega\) be the symmetric exchange system represented,
up to sign, by the columns of
\[
\begin{pmatrix}
1&0&0&1&0&0&1&1&0\\
0&1&0&0&1&0&1&0&1\\
0&0&1&0&0&1&0&1&1\\
0&0&0&1&1&1&1&1&1
\end{pmatrix}.
\]

This direction system and the specialist--supervisor interpretation are from \citet[Section~6.1]{BaldwinKlemperer2019}, who note that the system is a basis change of a cographic unimodular system; see \citet{Seymour1980}. The system is unimodular but not totally unimodular: its maximal ($4\times4$) minors are all $0$ or $\pm1$, whereas the minor on rows $1,2,3$ and columns $7,8,9$ has determinant $-2$. 

Consider \(B=\{x\in\{0,1\}^4\mid x_3=x_4\}\). It can be shown that every $\Omega$-discrete concave function $u:B\to\R$ has the following six-parameter representation: 
\[
\begin{aligned}
u(x)={}&c+\alpha_1x_1+\alpha_2x_2
+\alpha_3\min\{x_3,x_4\}\\
&+\lambda_1\min\{x_1,x_3,x_4\}
+\lambda_2\min\{x_2,x_3,x_4\},
\end{aligned}
\]
and $u(x)=-\infty$ for $x\notin B$, where 
\[
\lambda_1\geq 0,\qquad
\lambda_2\geq 0,\qquad
\lambda_1\lambda_2=0,
\]
and $c,\alpha_1,\alpha_2,\alpha_3\in\R$.

Goods \(1,2,3\) may be interpreted as three types of specialists, while
good \(4\) is a supervisor. Specialist \(1\) creates two units of
stand-alone value and specialist \(2\) creates three units of
stand-alone value. Specialist \(3\) is productive only when accompanied
by the supervisor, and the pair \(\{3,4\}\) creates four units of value.
When specialist \(1\) joins this supervised team, the organization
receives an additional synergy of five units.

The restriction \(x_3=x_4\) means that specialist \(3\) and the
supervisor must be employed together. The utility therefore captures
complementarity between specialist \(1\) and the supervised
specialist--supervisor team.

\subsection{Mixed goods}
\begin{figure}[!ht]
\centering
 
\begin{tikzpicture}[scale=0.91, every node/.style={font=\small}]
  \coordinate (g1) at (90:1.85);
  \coordinate (g2) at (18:1.85);
  \coordinate (g3) at (-54:1.85);
  \coordinate (g4) at (-126:1.85);
  \coordinate (g5) at (162:1.85);

   \draw[gray!75,dashed,line width=1.05pt]
    (g1)--(g3) (g3)--(g5) (g5)--(g2) (g2)--(g4) (g4)--(g1);

   \draw[black,line width=1.35pt]
    (g1)--(g2)--(g3)--(g4)--(g5)--cycle;

  \foreach \i/\g in {1/g1,2/g2,3/g3,4/g4,5/g5}{
    \filldraw[white,draw=black,line width=.9pt] (\g) circle (0.4);
    \node at (\g) {\(\i\)};
  }
\end{tikzpicture}

\vspace{0.3em}

\begin{tikzpicture}[every node/.style={font=\small}]
  \draw[black,line width=1.35pt] (-1.55,0)--(-0.95,0);
  \node[anchor=west] at (-0.82,0)
    {Nearby suppliers: substitutes};

  \draw[gray!75,dashed,line width=1.05pt] (-1.55,-0.4)--(-0.95,-0.4);
  \node[anchor=west] at (-0.82,-0.4)
    {Distant suppliers: complements};
\end{tikzpicture}

\caption{The odd-cycle interaction pattern.}
\label{fig:odd-cycle}
\end{figure}
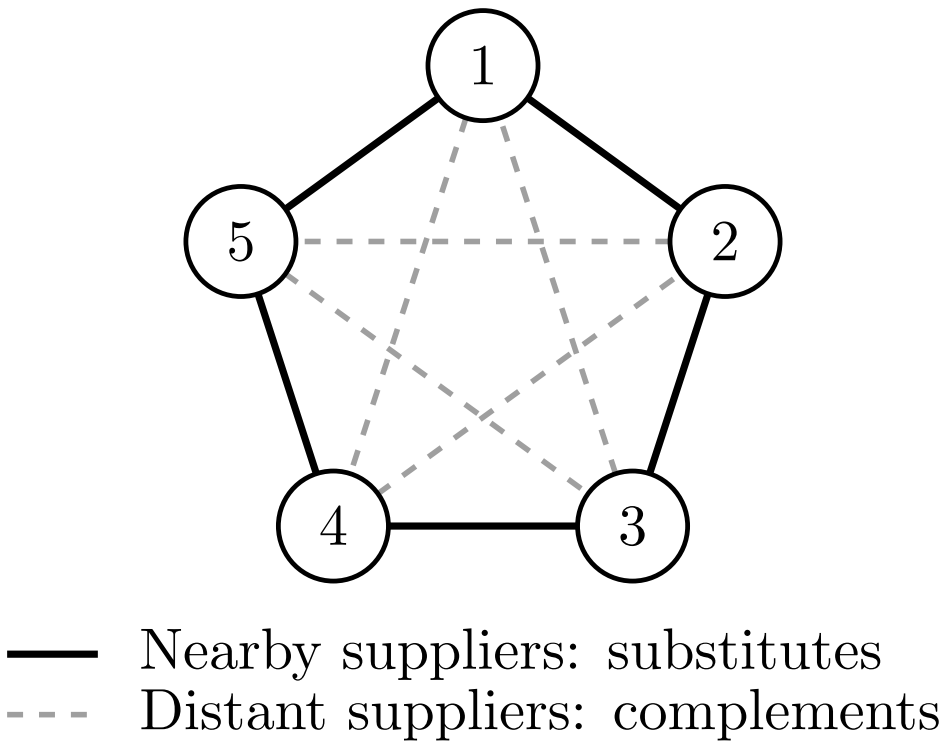

\cite{Seymour1980} shows that every TU matrix can be obtained by some matrix operations over network matrices and two exceptional TU matrices. One matrix is a \(5\times5\) matrix given by
\[
M_1=
\begin{pmatrix}
 1&-1& 0& 0&-1\\
-1& 1&-1& 0& 0\\
 0&-1& 1&-1& 0\\
 0& 0&-1& 1&-1\\
-1& 0& 0&-1& 1
\end{pmatrix}.
\]
A signed reordering gives vectors $d(h)=e(h-1)-e(h)+e(h+1)$, $1\leq h\leq 5$, where indices are read modulo five. Let
$\Omega=\pm\{e(1),\ldots,e(5),d(1),\ldots,d(5)\}$. Figure \ref{fig:odd-cycle} illustrates this cyclic pattern: the solid cycle joins adjacent vertices and the dashed pentagram joins vertices at distance two.

Consider five countries around an ocean coast, ordered cyclically as
\(1,2,3,4,5\). Each has an upstream supplier and a downstream
manufacturer. Manufacturer \(j\) can buy either a  domestic machine \(j\), or a pair of complementary components from its two maritime neighbors \(j-1,j+1\). It also has two independent small lines, using inputs from \(j-2\) and \(j+2\). The effective domain $B^j$ contains eight feasible bundles given by
\[
B^j=\{e(j)+s_j d(j)+t_j e(j-2)+r_j e(j+2)\mid (s_j,t_j,r_j)\in\{0,1\}^3\}.
\]
The manufacturer's value is
\[
u_j(x)=a x_j+(a+b)\min\{x_{j-1},x_{j+1}\}
       +b(x_{j-2}+x_{j+2}),\quad x\in B^j,
\]
and \(u_j(x)=-\infty\) outside \(B^j\), where $a,b\in \R$.   The minimum term makes
the two imported components valuable only as a pair. The geography gives the \(M_1\) pattern an economic meaning: a supplier's maritime neighbors are nearby competitors (substitutes), while its two distance-two suppliers can be partners in complementary component pairs. 

Note that for each individual manufacturer $j$, the construction generates exactly 3 of the 10 unoriented directions in $\Omega$. However, across the five manufacturers $j=1,\ldots,5$, the construction generates all 10 directions in $\Omega$.

\subsection{Complements unimodular systems and supermodularity}
\label{sec:supermodular-pure complement}
Supermodularity or superaddivity is a natural and important condition for modeling complementarities. Proposition~\ref{prop:substitutes-complements} (1) shows that $\Omega$-discrete concavity generated by complements unimodular systems always implies supermodularity. However, the following example demonstrates that there exist supermodular functions that are not $\Omega$-discrete concave for any unimodular system $\Omega$. This gap illustrates why supermodularity alone can be too weak to guarantee equilibrium existence with linear prices.\footnote{\cite{SunYang2014} have shown that there exists a competitive equilibrium with anonymous but nonlinear prices in an auction market when every agent has a superadditive utility over all goods.
Superadditivity is more general than supermodularity.}

Consider $u(x)=x_1x_2+x_1x_3+x_2x_3$ where $x\in \{0,1\}^3$. This function is supermodular. Suppose it were
$\Omega$-discrete concave for some unimodular $\Omega$. Then, it must satisfy Definition~\ref{def:omega-dc}. Take 
\(x=e(h)+e(l), y=0\). For the designated coordinate $h$, the only feasible exchanges are $d=e(h)$ and $d=e(h)+e(l)$. The unit direction $e(h)$ cannot satisfy the exchange inequality, since it would require
\[
1=u(e(h)+e(l))+u(0)
\leq
u(e(h))+u(e(l))=0.
\]
Hence, the $\DC$  condition must use $d=e(h)+e(l)$, so
$e(h)+e(l)\in\Omega$. These columns form
\[
\begin{pmatrix}
1&1&0\\
1&0&1\\
0&1&1
\end{pmatrix},
\]
whose determinant is $-2$. Hence, no unimodular system supports $u$.

By Theorems~\ref{thm:equilibrium} and \ref{thm:necessity},
for an economy with multiple complementary goods to have a competitive equilibrium,
all market participants should have $\Omega_{CU}$-discrete concave utility functions
for a common complements unimodular system $\Omega_{CU}$. These functions are stronger than
supermodular.

\section{Conclusion}

This paper develops a unified utility foundation for competitive equilibrium in economies with indivisible goods. Utility functions are primitives of economic analysis: demand, consumer surplus, indirect utility, and welfare gains and losses are derived from them, while conditions on their structure underpin equilibrium existence and efficiency results. Our central concept, \(\Omega\)-discrete concavity, expresses a discrete analogue of diminishing marginal utility through elementary bundle adjustments permitted by a unimodular exchange system. By defining concavity relative to the appropriate exchange structure, the framework provides a natural and direct basis for studying diverse types of indivisible goods and different preferences that share the structural properties needed for equilibrium.

The equivalence between \(\Omega\)-discrete concavity, the corresponding unimodular demand type, universal gross substitutes, and universal single improvement connects primitive utility comparisons directly to demand behavior. Each characterization offers a distinct perspective on the same underlying structure. The utility formulation describes how gains and losses compare across feasible bundle adjustments; the demand-type formulation identifies the geometry of changes in optimal choices; and the two behavioral conditions describe responses to prices and opportunities for improvement. Their equivalence allows the analysis to move between preferences, geometry, and behavior according to the economic question at hand. In particular, it makes possible the construction and verification of utility specifications without requiring demand to be examined separately at every price vector.

The equilibrium results show how this individual preference structure supports market coordination. When agents have \(\Omega\)-discrete concave utilities for a common unimodular exchange system, competitive equilibrium exists for every feasible integer supply. Agents may differ in their valuations and desired bundles, while the common exchange system ensures compatibility among their demands. The necessity result clarifies the force of this requirement. Under closure of the utility class under linear perturbations, equilibrium existence across the specified numbers of agents and all integer supplies in the convexified aggregate feasible set requires a common unimodular exchange structure. Thus, the sufficiency and necessity results together explain both the reach of the framework and the qualifications needed to characterize universal equilibrium existence.

Discrete separation supplies a further link between utility structure, prices, and welfare. An integer-valued \(\Omega\)-discrete concave function lying below an integer-valued \(\Omega\)-discrete convex function admits an intervening affine function with integer coefficients. This result provides a discrete counterpart to the supporting-price arguments central to equilibrium analysis. With integer-valued utilities, equilibrium prices can be chosen to be integers, so market clearing does not require monetary denominations finer than those in which valuations are expressed. Moreover, every efficient allocation in the stated setting can be supported by integer prices. The framework therefore connects the existence of equilibrium with the decentralization of efficient allocations while respecting the indivisibility of both goods and monetary payments.

The utility constructions demonstrate the framework’s broad and important applications. General consecutive circular systems accommodate complementary blocks of arbitrary length on cycles whose lengths are integer multiples of the block size. They model recurring capacity allocation in which users require uninterrupted service, including computing reservations extending across midnight. Component complements capture the value of securing entire connected networks and complementary combinations of networks across two groups, allowing arbitrary internal network structures. They are relevant to operating rights in transportation, telecommunications, electricity, and gas infrastructure. Path complements, consecutive intervals,
gross substitutes and complements with multiple types of goods, directed supply networks, bihierarchical complements, and specialist–supervisor utilities provide further concrete specifications. 
Together with the transformation of multi-unit adjustments through linked copies of goods, these examples show how exchange geometry can guide the modeling of practical complementarities and substitutes and their mixtures while retaining equilibrium guarantees.

The analysis here focuses on the basic indivisible commodity domain $\{0,1\}^n$. In a companion paper, we will report results for utility functions defined on general integer domains in \(\mathbb{Z}^{n}\), allowing directly multiple units of each indivisible commodity. An important direction for further research is to determine what additional conditions on utility functions and budgets preserve competitive equilibrium when agents face binding financial constraints. This would extend the framework to markets in which affordability, as well as substitution and complementarity, shapes demand and allocation.

\clearpage
\appendix
  
\setcounter{section}{0}
\renewcommand{\thesection}{A.\arabic{section}}

 \counterwithout{theorem}{section}
\setcounter{theorem}{0}
\renewcommand{\thetheorem}{A.\arabic{theorem}}

 \ifdefined\theHtheorem
  \renewcommand{\theHtheorem}{appendix.\arabic{theorem}}
\fi

\counterwithout{lemma}{section}
\setcounter{lemma}{0}
\renewcommand{\thelemma}{A.\arabic{lemma}}

\ifdefined\theHlemma
  \renewcommand{\theHlemma}{appendix.\arabic{lemma}}
\fi

\section{Preliminaries}
We recall a number of basic mathematical concepts for the convenience of the reader. 
For two sets $P,Q\subseteq\R^n$, their \emph{Minkowski sum and difference} are defined by
$P+Q:=\{x+y\mid x\in P,\ y\in Q\}$, and $P-Q:=P+(-Q)$. In particular, $P-P=\{x-y\mid x,y\in P\}$. For a set
$A\subseteq\R^n$, a point $z=\alpha x+\beta y$ is a \emph{linear combination} of any given elements $x, y\in A$ for any
given real numbers $\alpha$ and $\beta$, an \emph{affine combination} of $x$ and $y$ for $\alpha+\beta=1$,
and a \emph{convex combination} of $x$ and $y$ for $\alpha+\beta=1$, $\alpha\ge 0$ and $\beta\ge 0$.
The real \emph{linear span} of $A$ is the set of all linear combinations of its elements, denoted by $\operatorname{span}_{\R}(A)$,
and its \emph{affine hull} is the set of all affine combinations of its elements, denoted by $\aff(A)$.  We write $\operatorname{span}_{\Z}(A)$ for its \emph{integer span}, i.e., the set of all finite integer linear combinations of elements of $A$. 
The \emph{dimension} of a convex set $A$ is the dimension of the affine hull of the set, denoted
by $\dim (A)$. See \cite{Rockafellar1970} in detail.

For a polyhedron $P$, a (nonempty) \emph{face} is a set of the form $F=\text{argmax}_{z\in P}c\cdot z$ for some $c\in\R^n$. An \emph{edge} is a one-dimensional face, and a \emph{vertex} is a zero-dimensional face. We write  $\relint(F)$ for its \emph{relative interior.} 
A set $S\subset \Z^n$ is \emph{hole free} or \emph{discrete convex} if $S=\conv(S)\cap \Z^n$. 
Two nonzero vectors $v,w\in\R^n$ are \emph{parallel} if $v=\alpha w$ for some $\alpha\in\R\setminus\{0\}$.
We use $\| \cdot\|$ or $\|\cdot \|_2$ for the Euclidean norm and $\|x\|_1:=|x_1|+\cdots+|x_n|$ for $x\in \R^n$. 
Let $x\cdot y=\sum_{h=1}^nx_hy_h$ for any $x,y\in \R^n$.

For a differentiable function $f$, we denote its \emph{gradient}
at $x$ by $\nabla f(x)$. For a convex function $f$, its
\emph{subdifferential} at $x$ is denoted by $\partial f(x)$ and
defined by
\[
\partial f(x):=
\{p \mid f(y)\ge f(x)+p\cdot(y-x)  \text{ for all }y\}.
\]
For any $x, y\in \R^n$, define their \emph{meet and join} as
$x\wedge y=(\min\{x_1,y_1\},\cdots, \min\{x_n,y_n\})$ and $x\vee y=(\max\{x_1,y_1\},\cdots, \max\{x_n,y_n\})$, respectively.  
A function $f:\{0,1\}^n\to \R$ is \emph{submodular} if for any $x, y\in \{0,1\}^n$, it holds
\[
f(x)+f(y)\ge f(x\wedge y)+f(x\vee y).
\]
It is \emph{supermodular} if $-f$ is submodular. See \cite{Fuji2005} and \cite{Murota2003} in detail.

An \emph{(undirected) graph} $G=(V,E)$ has a finite set $V$ of \emph{nodes} and a family $E$ of \emph{edges}. An edge $e=\{u,v\}$ links two nodes $u,v\in V$ and $u\ne v$. 
A \emph{path} is a sequence $P=(v_0,e_1,v_1,\ldots,e_t,v_t)$ where
$e_i=\{v_{i-1},v_i\}$ for $i=1,\dots,t$. A path is \emph{simple} if $v_0,\ldots,v_t$ are distinct.   A path satisfying $t\ge1$ and $v_t=v_0$, with $e_1,\ldots,e_t$ distinct and $v_0,\ldots,v_{t-1}$ distinct is called a \emph{circuit}. A graph $G$ is \emph{connected} if any two nodes of the graph are connected by a path. 
A subgraph $G'=(V',E')$ is a subset of the graph $G=(V,E)$ if $V'$ is a subset of $V$, $E'$ is a subset of $E$, and
the two nodes of each edge of $E'$ are contained by $V'$. 
A \emph{(connected) component} of a graph is a maximal connected subgraph of the graph.
A graph has either one component or several components. 
A \emph{directed graph} $D=(V,A)$ has a finite set $V$ of nodes and a set $A$ of directed edges or arcs. An \emph{arc} $a=(u,v)$
has its \emph{tail} $u\in V$ and its \emph{head} $v\in V$. A \emph{directed path} from $v_0$ to $v_t$ is a sequence
$P=(v_0,a_1,v_1,\ldots,a_t,v_t)$ where $a_i=(v_{i-1},v_i)\in A$ for $i=1,\dots,t$.  A directed path satisfying $t\ge1$ and $v_t=v_0$, without repeated nodes or arcs (except for its starting and end point) is called a \emph{directed circuit or cycle}.  
A node is \emph{isolated} if it does not have any edge or arc. Such isolated nodes are excluded from the graphs under investigation.
The \emph{underlying undirected graph} of a directed graph is the graph of the directed graph by ignoring the direction of every arc. 
See \cite{Fuji2005} and \cite{Schrijver1986}.

\section{Proof of Theorem~\ref{thm:extension}}\label{app:extension}

\begin{proof}[Proof of Theorem~\ref{thm:extension}]
If such a set $\Omega^*$ exists, every independent subset of
$\Omega\subseteq\Omega^*$ extends to a unimodular basis, so $\Omega$
is unimodular. Conversely, suppose $\Omega$ is unimodular.
By Proposition 1 of \cite{FujishigeYang2026}, $\Omega$ is contained in
a finite unimodular system $\Omega^*$ spanning $\mathbb R^n$.
Any linearly independent subset of $\Omega^*$ can therefore be
completed to $n$ independent vectors from $\Omega^*$.
Since $\Omega^*$ is unimodular, these $n$ vectors form a unimodular basis of
$\mathbb Z^n$. Thus $\Omega^*$ is the required extension.\end{proof}

\section{Proof of Proposition \ref{lem:adjacent-elementary}}

\begin{proof}
Since $x$ and $y$ are distinct 0-1 vectors, $x-y$ is
a nonzero primitive integer vector. Since $\Omega$ is unimodular,
every vector in $\Omega$ is also primitive. Since
$x-y=\lambda d$, the two primitive integer vectors
$x-y$ and $d$ are parallel. Hence they must coincide
up to sign, so $\lambda=\pm 1$.
\end{proof}

\section{Proof for Proposition  \ref{prop:substitutes-complements} }

\begin{proof}
We first show that the unimodularity of $\Omega$ implies $e(i)-e(j)\notin\Omega$ if $i,j\in\suppp(d)$, and
$e(i)+e(j)\notin\Omega$
if $i\in\suppp(d)$ and $j\in\suppm(d)$. Indeed, suppose $e(i)-e(j)\in\Omega$. Then $d$, $e(i)-e(j)$, and $e(k)$ for all $k\in N\setminus\{i,j\}$ form a
linearly independent subset of $\Omega$.
The determinant of the matrix formed by these vectors
as columns has absolute value $|d_i+d_j|\geq 2$, contradicting unimodularity.
The second case follows analogously, since the corresponding
determinant has absolute value $|d_i-d_j|\geq 2$.

\medskip
\noindent
\textbf{1. Complements.}
Suppose that $i,j$ have the same sign in $d$.
By symmetry of $\Omega$, replace $d$ by $-d$ if necessary
so that $d_i,d_j>0$. Take
$x=z+e(i)$, $y=z+e(j)$, $h=i$.
By $\Omega$-discrete concavity, there exists $d'\in\Omega$
with $d'_i>0$ such that
$x-d',y+d'\in\dom(u)$.
Since $x$ and $y$ differ only in coordinates $i,j$ and both
are 0-1 vectors, coordinatewise
feasibility implies that $d'_k=0$ for
$k\notin\{i,j\}$, $d'_i=1$, and
$d'_j\in\{0,-1\}$. Hence $d'\in\{e(i),e(i)-e(j)\}$.
The first observation rules out $e(i)-e(j)\in\Omega$.
Hence $d'=e(i)$. The exchange inequality gives the supermodularity inequality for goods $i$ and $j$.

\medskip
\noindent
\textbf{2. Substitutes.}
Suppose that $i$ and $j$ have opposite signs in $d$. Take $x=z+e(i)+e(j)$, $y=z$, $h=i$. Again, there exists $d'\in\Omega$ with $d'_i>0$
such that $x-d',y+d'\in\dom(u)$.
Then domain $\{0,1\}^n$ implies that $d'\in\{e(i),e(i)+e(j)\}$.
The second observation rules out $e(i)+e(j)\in\Omega$.
Hence $d'=e(i)$. The exchange inequality gives the submodularity inequality for goods $i$ and $j$.
\end{proof}

\section{Lemma \ref{lem:demand-edge-directions} and its proof}

\begin{lemma}
\label{lem:demand-edge-directions}
Let $u:\{0,1\}^n\to\mathbb R\cup\{-\infty\}$ be
$\Omega$-discrete concave. Fix $p\in\mathbb R^n$. If 
$E=\conv (\{x,y\})$ is an edge of $\conv (D_u(p))$, where
$x,y\in D_u(p)$ are its adjacent vertices, then $x-y\in \Omega$. 
\end{lemma}

\begin{proof}[Proof of Lemma~\ref{lem:demand-edge-directions}]
Fix $p\in\mathbb R^n$. If $\conv(D_u(p))$ has no edges, there is nothing to prove.
Let $E=[x,y]$ be an edge of $\conv (D_u(p))$, with distinct
endpoints $x,y\in D_u(p)$. After interchanging $x$ and $y$ if necessary,
choose $h\in\suppp(x-y)$. By $\Omega$-discrete concavity,
there exists $d\in\Omega$ such that
$d_h>0$,  $x-d,y+d\in B$, and
the exchange inequality \eqref{eq:exchange-inequality} holds. Let
$v(p,z):=u(z)-p\cdot z$ and $M=\max_{z\in B}v(p,z)$. Because $x,y\in D_u(p)$, the sum of their surpluses is $2M$. Each of the
surpluses of $x-d$ and $y+d$ is at most $M$. Since $(x-d)+(y+d)=x+y$, subtracting the corresponding linear price terms
preserves the inequality. Therefore 
\[
2M=v(p,x)+v(p,y)
\leq v(p,x-d)+v(p,y+d)\leq2M.
\]
Thus $x-d,y+d\in D_u(p)$. 

Since $E$ is an edge of $\conv(D_u(p))$, there
exists a nonzero vector $\ell\in\R^n$ such that $E=\argmax_{z\in\conv(D_u(p))}\ell\cdot z$. Let $\alpha:=\max_{z\in\conv(D_u(p))}\ell\cdot z$. As $x,y\in E$ and $(x-d)+(y+d)=x+y$, we have
\[
 \ell\cdot(x-d)+\ell\cdot(y+d)=\ell\cdot x+\ell\cdot y=2\alpha.
\]
Since both $x-d$ and $y+d$ belong to $D_u(p)$, each term on the left is at
most $\alpha$. Hence both equal $\alpha$, and therefore $x-d,y+d\in E$.
Since $d_h>0$, the points $x$ and $x-d$ are distinct. They both lie on the
one-dimensional face $E$, so $E$ is parallel to $d\in\Omega$, i.e.,
there is $\lambda\in\R\setminus\{0\}$ such that $ x-y=\lambda d$. Moreover, since $x_h-y_h=1$, we have $x_h=1$. As $d_h>0$ and 
$x-d\in\{0,1\}^n$, it implies $d_h=1$. Comparing the $h$-th coordinates of $x-y=\lambda d$ gives $\lambda=1$.
\end{proof}

\section{Proof of Proposition~\ref{prop:basic-properties}}

 For $u:B\to\R$, define its polyhedral concave envelope $\widetilde u$ by the following linear programming problem:
\begin{equation}\label{eq:primal-envelope}
\widetilde u(z)=\max\left\{\sum_{a\in B}\lambda_a u(a) \mid \lambda_a\ge0,\ \sum_{a\in B}\lambda_a=1,\ \sum_{a\in B}\lambda_a a=z\right\}.
\end{equation}
Set $\widetilde u(z)=-\infty$ outside $\operatorname{conv}(B)$. By the linear programming duality,
the primal representation \eqref{eq:primal-envelope} is equivalent to the affine-majorant representation \eqref{eq:envelope}. In particular, $\widetilde u$ is a polyhedral concave function on $\R^n$ with effective domain $\operatorname{conv}(B)$.

\begin{proof}[Proof of Proposition~\ref{prop:basic-properties}]
We verify the three properties. Write $B=\dom (u)$.

\smallskip
We first prove concave extensibility. Since $B\subseteq\{0,1\}^n$, we first observe that  $B=\conv (B)\cap\mathbb Z^n$. Indeed, let $z\in\conv (B)\cap\mathbb Z^n$. Since
$\conv (B)\subseteq[0,1]^n$, we have $z\in\{0,1\}^n$.
Write $z=\sum_{k=1}^K\lambda_kx^k$, where $x^k\in B$,
$\lambda_k>0$, and $\sum_k\lambda_k=1$. If $z_h=0$, then
$x_h^k=0$ for every $k$; if $z_h=1$, then $x_h^k=1$ for every $k$.
Thus $x^k=z$ for all $k$, so $z\in B$.  

In particular,  every $x\in B$ is a vertex of $\conv(B)$. Hence the only convex representation of $x$ using points in $B$ assigns weight one to $x$. By \eqref{eq:primal-envelope}, it follows that $\widetilde u(x)=u(x)$. Thus $u$ is concave extensible.

\smallskip
Next, take any $p\in\mathbb R^n$. By Lemma~\ref{lem:demand-edge-directions} and the fact that $D_u(p)\subseteq\{0,1\}^n$, then $D_u(p)=\conv (D_u(p))\cap\mathbb Z^n$
and every edge direction of $\conv(D_u(p))$ belongs to  $\Omega$.\end{proof}

\section{Proof of Lemma \ref{lem: Omega-DC welfare}}

\begin{proof}
Choose $x\in B_1$ and $y\in B_0$ attaining
$V_1(p)$ and $V_0(q)$, respectively.
By $\Omega$-discrete concavity, there exists $d\in\Gamma_h$ that satisfies
$x-d\in B_0$, $y+d\in B_1$, and $u(x)+u(y)\le u(x-d)+u(y+d)$. Hence
\[
\begin{aligned}
V_1(p)+V_0(q)
&=u(x)+u(y)-p\cdot x-q\cdot y\\
&\le u(x-d)+u(y+d)-p\cdot x-q\cdot y\\
&=\bigl[u(x-d)-p\cdot(x-d)\bigr]
  +\bigl[u(y+d)-q\cdot(y+d)\bigr]
  +(q-p)\cdot d\\
&\le V_0(p)+V_1(q)+(q-p)\cdot d,
\end{aligned}
\]
where the last inequality uses $x-d\in B_0$ and $y+d\in B_1$.
Rearranging gives $g(p)-g(q)
\leq (q-p)\cdot d$, and hence $g(p)-g(q)
\leq\max_{d'\in\Gamma_h}(q-p)\cdot d'$.\end{proof}

\section{Proof of Proposition \ref{prop:ugs-welfare}}

\begin{proof} If $x\in D_u(p')$, the equality is immediate.
Otherwise, $\mathrm{UGS}_{\Omega}$ gives $d\in\Omega$
with $d_h=1$ and $x-d\in D_u(p')$. Since $x,x-d\in\dom(u)\subseteq\{0,1\}^n$ and $d_h=1$,
we have $(x-d)_h=x_h-1\ge0$.
Together with $x_h\le1$, this gives $x_h=1$ and
$(x-d)_h=0$. By optimality at $p$ and $p'$, $v(p,x)-\delta
=v(p',x)
<v(p',x-d)
=v(p,x-d)
\le v(p,x)$.
\end{proof}

\section{Proof of Proposition \ref{prop:ugs-price-decrease}}

\begin{proof}
If $x\in D_u(p')$, the equality is immediate.
Otherwise, the price decrease formulation of
$\mathrm{UGS}_{\Omega}$ gives $d\in\Omega$ with $d_h=1$
and $x+d\in D_u(p')$. Since $x,x+d\in\dom(u)\subseteq\{0,1\}^n$ and $d_h=1$,
we have $(x+d)_h=x_h+1\le1$.
Together with $x_h\ge0$, this gives $x_h=0$ and
$(x+d)_h=1$. By optimality at $p$ and $p'$, $v(p,x)
=v(p',x)
<v(p',x+d)
=v(p,x+d)+\delta
\le v(p,x)+\delta$.
\end{proof}

\section{Proof of Proposition \ref{prop:usi-welfare}}

\begin{proof}Fix $p$ and $x$ as stated, and let $M$ be the maximum feasible surplus gain $v(p,x+d')-v(p,x)$ from all $d'\in \Omega$ with $x+d'\in \dom(u)$. By $\mathrm{USI}_{\Omega}$, $M>0$.
Set $q_i=p_i+M(1-2x_i)$, $i=1,\ldots,n$. For every  $d'\in\Omega$ with  $x+d'\in\dom(u)$, domain $\{0,1\}^n$ gives
\[
v(q,x+d')-v(q,x)
=v(p,x+d')-v(p,x)-M\|d'\|_1\le0.
\]
Hence $\mathrm{USI}_{\Omega}$ implies $x\in D_u(q)$. For $y\in D_u(p)$,
\[
V_u(p)-v(p,x)
=v(q,y)-v(q,x)+M\|y-x\|_1\le nM.
\]
Choose $d$ attaining $M$. This gives the lower bound.
The upper bound follows from $v(p,x+d)\le V_u(p)$.
\end{proof}

\section{Proof of Theorem \ref{thm:bk-demand}}

We start by proving Theorem \ref{thm:bk-demand}--the equivalence theorem.
We first prove $\BK\Rightarrow\DC$, which is the most difficult part in establishing the theorem. The proof consists of several steps. 
A crucial step is to establish a max-min duality result. To do so, we first formulate a primal problem that maximizes the total utility after
an elementary exchange between the two bundles, and then derive its dual prices.

 Recall that for any $h\in N$, $\Gamma_h$, $B_1$, $B_0$, $g(p)$, $V_{1}(p)$, and $V_{0}(p)$ are defined in Section 4. Fix $x\in B_1$ and $y\in B_0$. Define the demand correspondences by
\begin{equation}
\begin{aligned}
D_0(p)
&:=\argmax_{b\in B_0}
\{u(b)-p\cdot b\},\\
D_1(p)
&:=\argmax_{b\in B_1}
\{u(b)-p\cdot b\}.
\end{aligned}
\label{eq:slice-demand}
\end{equation}
For the dual formulation, define the corresponding
endowment-adjusted indirect utilities by
\begin{equation}
\begin{aligned}
V_0^x(p)
&:=V_0(p)+p\cdot x,\\
V_1^y(p)
&:=V_1(p)+p\cdot y.
\end{aligned}
\label{eq:slice-value}
\end{equation}
 Thus, the marginal indirect utility is given by \begin{equation}
 g(p) =V_1^y(p)-V_0^x(p)-p\cdot(y-x).
\end{equation}
We now introduce  the primal problem: 
\begin{equation}
W(x,y,h)=
\max_{\substack{d\in\Gamma_h\\
x-d,y+d\in B}}
\left\{
u(x-d)+u(y+d)
\right\},
\label{eq:primal}
\end{equation}
with $W(x,y,h)=-\infty$ when the feasible set is empty.

For prices $p,q\in\R^n$, consider the following dual function: 
\begin{equation}
\Phi(p,q)
=
V_0^x(p)+V_1^y(q)
+\max_{d\in\Gamma_h}(q-p)\cdot d.
\label{eq:dual}
\end{equation}
For any $d\in\Gamma_h$ with $x-d,y+d\in B$, and any $p,q\in\R^n$, we have
\begin{equation}
\begin{aligned}
u(x-d)+u(y+d)
&=\bigl[u(x-d)-p\cdot(x-d)\bigr]+\bigl[u(y+d)-q\cdot(y+d)\bigr]\\
&\quad+p\cdot x+q\cdot y+(q-p)\cdot d\\
&\leq V_0^x(p)+V_1^y(q)+(q-p)\cdot d\\
&\leq\Phi(p,q).
\end{aligned}
\label{eq:dual-bound}
\end{equation}
Here $x-d\in B_0$ and $y+d\in B_1$, so the first two
bracketed terms are bounded by $V_0^x(p)-p\cdot x$ and
$V_1^y(q)-q\cdot y$, respectively. The last inequality follows
because $d\in\Gamma_h$. Maximizing over feasible $d$ and then minimizing
over prices gives weak duality:
\begin{equation}
W(x,y,h)\leq\inf_{p,q\in\R^n}\Phi(p,q).
\label{eq:weak-duality}
\end{equation}

\subsection{Marginal indirect utility bound}

We have the following result, which is parallel to Lemma~\ref{lem: Omega-DC welfare}. Although both lemmas are similar, the proof
of this new lemma is more complicated than the previous one because the assumption here is very different.
\begin{lemma}
\label{lem:price-path} Suppose that  $u$ satisfies the unimodular demand type condition $\UD$. Then, for every $p,q\in\R^n$,
\begin{equation}
g(p)-g(q)
\leq
\max_{d\in\Gamma_h}(q-p)\cdot d.
\label{eq:price-path}
\end{equation}
\end{lemma}

\begin{proof}We prove the inequality by varying prices along the line segment from $q$ to $p$. Let
\[
w(t)=q+t(p-q),\qquad 0\leq t\leq1.
\]
and define
\[
\phi_k(t):=
\max_{b\in B_k}\{u(b)-w(t)\cdot b\},
\qquad k=0,1.
\]
Then $G(t):=g(w(t))=\phi_1(t)-\phi_0(t)$. 

Each $\phi_k(t)$ is a maximum of finitely many affine
functions of $t$, since $B_k$ is finite. Hence, there exists some finite partition $0=t_0<t_1<\cdots<t_L=1$ such that the demand sets $D_0(w(t))$ and $D_1(w(t))$
are constant on every open interval
$I=(t_{\ell-1},t_\ell)$.

Fix an interval $I$
and choose $v^k\in D_k(w(t))$, $k=0,1$. Since the
maximizing sets are constant on $I$, these bundles remain optimal throughout $I$. From the envelope theorem,
\begin{align}\label{eq:envelope1}
G'(t)=\phi_1'(t)-\phi_0'(t)=-(p-q)\cdot v^1+(p-q)\cdot v^0=(q-p)\cdot(v^1-v^0).
\end{align}

For any price $w$, changing only its $h$th coordinate to
$w_h+g(w)$ subtracts the same constant $kg(w)$ from the net
utility of every bundle in $B_k$. It therefore preserves the
ranking within each set $B_k$ and equalizes the two set 
maxima. Thus
\begin{equation}
D_u(w+g(w)e(h))=D_0(w)\cup D_1(w).
\label{eq:adjusted-demand}
\end{equation}
It follows that, throughout the interval, the convex hull of the demand set 
\[
P:=\conv\bigl(D_0(w(t))\cup D_1(w(t))\bigr)
\]
is constant. Since the two demand sets are nonempty
and their elements have $h$th coordinates $0$ and $1$, $P$ has vertices at both
coordinate levels $0$ and $1$.

If no edge crossed between the two coordinate levels, all edge
directions would have $h$th coordinate zero. Since edge directions span
$\operatorname{span}_{\R}(P-P)$, coordinate $h$ would be constant on $P$, a
contradiction. Hence $P$ has a crossing edge $[v^0,v^1]$, oriented
so that $v^0_h=0$ and $v^1_h=1$. Put
$d=v^1-v^0$. Then $d_h=1$ and, because its endpoints are
Boolean, $d$ is a primitive integer vector.
By $\UD$, $d$ is parallel to a vector in $\Omega$. The latter
is also primitive, so symmetry of $\Omega$ gives
$d\in\Gamma_h$. In particular, $\Gamma_h\ne\emptyset$. Since $P$ is constant on the interval,
fix this same edge
and direction $d$ throughout the interval.

We may therefore use these endpoints in the envelope
calculation \eqref{eq:envelope1}, obtaining
\[
G'(t)=(q-p)\cdot d
\leq \max_{r\in\Gamma_h}(q-p)\cdot r.
\]
The bound holds on every open interval of the partition.
Finally, $G$ is continuous and piecewise affine, so
integrating over $[0,1]$ gives the inequality \eqref{eq:price-path}, because
$g(p)-g(q)=G(1)-G(0)$.\end{proof}

The marginal indirect utility bound can equivalently be written as
\begin{equation}
\begin{aligned}
V_0^x(p)+V_1^y(q)+\max_{d\in\Gamma_h}(q-p)\cdot d
\geq{}&V_1^y(p)+V_0^x(q)\\
&+(p-q)\cdot(x-y).
\end{aligned}
\label{eq:indirect-inequality}
\end{equation}
It is this inequality that supplies the lower bound on the dual
function.

\subsection{The Fractional Exchange Lemma}

\begin{lemma}[Fractional Exchange]
\label{lem:fractional}
Suppose that $\Phi$ attains its minimum at $(p^*,q^*)$. Define
$\Omega^*
:=
\argmax_{d\in\Gamma_h}(q^*-p^*)\cdot d$. Then there exists a lottery $\lambda=(\lambda_d)$ over $\Omega^*$ such that $\bar d=\sum_{d\in \Omega^*}\lambda_dd$ and
\begin{equation}
x-\bar d\in\conv (D_0(p^*)),
\qquad
y+\bar d\in\conv (D_1(q^*)).
\label{eq:fractional-clearing-1}
\end{equation}
\end{lemma}

\begin{proof}For each triple $f=(z^0,z^1,d)\in B_0\times B_1\times\Gamma_h$,
define the affine function
\[
L(f,p,q):=
u(z^0)+u(z^1)
+p\cdot(x-z^0-d)
+q\cdot(y-z^1+d).
\]
Substituting the definitions of $V_0^x$, $V_1^y$, and $\Phi$, and using the separability of the three finite maximizations,
\begin{equation}
\Phi(p,q)=\max_{f\in B_0\times B_1\times\Gamma_h}L(f,p,q).
\label{eq:dual-as-max}
\end{equation}

At each $(p,q)$, denote by $F(p,q)$ the set of maximizers. By separability,
$F(p,q)=D_0(p)\times D_1(q)\times
\operatorname*{argmax}_{d\in\Gamma_h}(q-p)\cdot d$. By the standard subdifferential formula for a finite maximum of
affine functions \citep{Rockafellar1970},
\[
\begin{aligned}
\partial\Phi(p,q)&=\operatorname{conv}\bigl\{\nabla L_{(p,q)}(f,p,q) \mid  f\in F(p,q)\bigr\}\\
&=\operatorname{conv}
\Bigl\{
\bigl(x-z^0_f-d_f,\,
y-z^1_f+d_f\bigr) \mid f\in F(p,q)
\Bigr\}.
\end{aligned}
\]
Since $(p^*,q^*)$ minimizes $\Phi$, we have $0\in\partial\Phi(p^*,q^*)$. Let $F^*:=F(p^*,q^*)$. There exists a lottery $\theta=(\theta_f)_{f\in F^*}$
over the active triples, such that the average of
$x-z^0_f-d_f$ and $y-z^1_f+d_f$ under this lottery are both zero vectors.
Let $\bar z_0$ and $\bar z_1$ denote the corresponding expected values of $z^0_f$ and $z^1_f$. For each $d\in \Omega^*$,  define
$\lambda_d:=\sum_{f\in F^*:d_f=d}\theta_f$.
Then $(\lambda_d)_{d\in\Omega^*}$ is a lottery. Thus,
$\bar d:=\sum_{d\in\Omega^*}\lambda_d d
=\sum_{f\in F^*}\theta_f d_f$ belongs to $\conv(\Omega^*)$.

The two subgradient equations therefore give
\[
x-\bar d=\bar z_0\in\conv (D_0(p^*)), \qquad
y+\bar d=\bar z_1\in\conv (D_1(q^*)).
\]
This proves the lemma.
\end{proof}

\subsection{The Unimodular Averaging Lemma}

A polytope is \emph{integral} if all its vertices belong to
$\Z^n$. 
\begin{lemma}[Unimodular Averaging]
\label{lem:averaging}
Fix $h\in N$. Let $Q\subseteq\R^n$ be an integral polytope contained in the
hyperplane $\{r\in \R^n \mid r_h=1\}$. Suppose that every primitive edge
direction of $Q$ belongs to a unimodular exchange system $\Omega$.
Let $d^1,\ldots,d^r\in\Omega$ satisfy $d_h^k=1$ for every $k=1,\cdots, r$. For any
$\lambda_1,\ldots,\lambda_r\geq0$ satisfying $\sum_{k=1}^r\lambda_k=1$ and
$\sum_{k=1}^r\lambda_kd^k\in Q$, we have $\lambda_k>0$ implies $d^k\in Q$ for every $k$.
\label{eq:averaging-conclusion}
\end{lemma}

\begin{proof}
Consider the nonempty polytope of feasible weights
\begin{equation}
T=\left\{\eta\in\R^r \mid 
\eta\geq0,\quad \sum_{k=1}^r\eta_k=1,\quad
\sum_{k=1}^r\eta_kd^k\in Q\right\}.
\label{eq:weight-polytope}
\end{equation}
We first show that every vertex of $T$ is a unit vector.
Fix a vertex $\eta$ of $T$, let
$J=\{k \mid \eta_k>0\}$, and put
\[
z=\sum_{k\in J}\eta_kd^k.
\]
Let $F$ be the smallest face of $Q$ containing $z$, and let
$H=\operatorname{span}_{\R}(F-F)$. Since the edge directions of $F$ span
$H$, choose a basis $g^1,\ldots,g^\ell$ of $H$
from the primitive edge directions of $F$. If $F$ is a point,
the basis is empty. Each $g^t$ belongs to $\Omega$ and satisfies
$g_h^t=0$.

We claim that the combined family
$g^1,\ldots,g^\ell,\ (d^k)_{k\in J}
$ is linearly independent. Suppose
\begin{equation}
\sum_{t=1}^{\ell}\beta_tg^t+
\sum_{k\in J}\gamma_kd^k=0.
\label{eq:linear-dependence}
\end{equation}
Taking the $h$th coordinate gives
$\sum_{k\in J}\gamma_k=0$. It follows from
\eqref{eq:linear-dependence} that
$v:=\sum_{k\in J}\gamma_kd^k$ belongs to $H$. Set $\gamma_k=0$ for $k\notin J$.
If $\gamma\neq0$, then for sufficiently small
$\varepsilon>0$, the two vectors
$\eta+\varepsilon\gamma$ and $\eta-\varepsilon\gamma$
are nonnegative and have coordinates summing to one.
The corresponding weighted sums of the vectors $d^k$
are $z\pm\varepsilon v$. Since $z\in\relint F$ and $v\in H=\operatorname{span}_{\R}(F-F)$,
both $z+\varepsilon v$ and $z-\varepsilon v$
belong to $F$ for sufficiently small $\varepsilon>0$.
Hence $\eta+\varepsilon\gamma,\eta-\varepsilon\gamma\in T$,
contradicting the extremality of $\eta$. Hence $\gamma=0$, and then $\beta=0$
because the $g^t$ form a basis. The combined family is independent.

Since $Q$ is integral, the face $F$ has an integer vertex $b$.
As $z-b\in H$, there are coefficients $\theta_t$ such that
\begin{equation}
-b=\sum_{t=1}^{\ell}\theta_tg^t
-\sum_{k\in J}\eta_kd^k\in\Z^n.
\label{eq:integer-representation}
\end{equation}
The vectors in this representation form a linearly independent
family in $\Omega$. We use the following equivalent form of
unimodularity: for linearly independent $d^1,\ldots,d^r\in\Omega$ and $\alpha\in\R^r$, $\sum_{k=1}^r\alpha_kd^k\in\Z^n$ implies $\alpha\in\Z^r$. Hence every
coefficient in \eqref{eq:integer-representation} is an integer.
In particular, every $\eta_k$, $k\in J$, is a positive integer.
Since these coefficients sum to one, $J$ contains exactly one
element and its weight is one. Thus every vertex of $T$ is a
unit vector.

Finally, express the original feasible vector $\lambda$ as a
convex combination of vertices of $T$. All these vertices are
unit vectors. If $\lambda_k>0$, the $k$th unit vector must occur
with positive coefficient in this representation. It belongs
to $T$, so its image $d^k$ belongs to $Q$. This proves the lemma.
\end{proof}

\subsection{Theorem~\ref{thm:min-max} and its proof}
\begin{theorem}
\label{thm:min-max}
Suppose that $u$ satisfies the unimodular demand type
condition $\UD$. For every $x\in B_1$ and $y\in B_0$, the dual function $\Phi$ attains
its minimum and
\begin{equation}
W(x,y,h)=\min_{p,q\in\R^n}\Phi(p,q)
\geq u(x)+u(y).
\label{eq:maxmin}
\end{equation}
In particular, there exists $d\in\Omega$ such that
$d_h=1$, $x-d,y+d\in B$, and  $u(x)+u(y)\leq u(x-d)+u(y+d)$.
\end{theorem}

\begin{proof}

\medskip
\noindent\textbf{Step 1. The marginal indirect utility inequality gives a dual lower bound.}

By Lemma~\ref{lem:price-path},
\[
V_0^x(p)+V_1^y(q)+\max_{d\in\Gamma_h}(q-p)\cdot d
\geq V_1^y(p)+V_0^x(q)+(p-q)\cdot(x-y).
\]
Since $x\in B_1$ and $y\in B_0$, the definitions give
\[
V_1^y(p)\geq u(x)+p\cdot(y-x),
\qquad
V_0^x(q)\geq u(y)+q\cdot(x-y).
\]
Consequently,
\[
\begin{aligned}
\Phi(p,q)
&\geq V_1^y(p)+V_0^x(q)+(p-q)\cdot(x-y)\\
&\geq u(x)+u(y).
\end{aligned}
\]
Thus $\Phi$ is bounded below. It is a finite maximum of affine
functions and hence is
polyhedral convex.
By the standard linear programming theorem, a polyhedral convex function that is bounded
below attains its minimum. Therefore, $\Phi$ attains its minimum
at some pair $(p^*,q^*)$.

\medskip
\noindent\textbf{Step 2. Fractional exchange.}

Apply Lemma~\ref{lem:fractional} at $(p^*,q^*)$. It gives
weights $\lambda_d\geq0$, summing to one over
$\Omega^*$, and their average
$\bar d=\sum_{d\in \Omega^*}\lambda_d d$
satisfies
\begin{equation}
x-\bar d\in\conv (D_0(p^*)), \,\,\,\,\,\,\,\,\,
y+\bar d\in\conv (D_1(q^*)).
\label{eq:average-membership-1}
\end{equation}

\medskip
\noindent\textbf{Step 3. Unimodularity produces an actual exchange.}

The two polytopes $Q_0:=\{x\}-\conv (D_0(p^*))$ and $
Q_1:=\conv (D_1(q^*))-\{y\}$ are integral and contained in the hyperplane $\{r\in \R^n \mid r_h=1\}$.
We verify that all their primitive edge directions belong to
$\Omega$.

For any price $w$, the adjusted-price identity
\eqref{eq:adjusted-demand} gives
\[
\conv (D_0(w))
=
\{z\in \conv(D_u(w+g(w)e(h))) \mid z_h=0\},
\]
and
\[
\conv (D_1(w))
=
\{z\in \conv (D_u(w+g(w)e(h))) \mid z_h=1\}.
\]
These are faces of the corresponding full demand polytope.
In particular, $\conv (D_0(p^*))$ is a face of
$\conv (D_u(p^*+g(p^*)e(h)))$, and $\conv (D_1(q^*))$ is a face of
$\conv (D_u(q^*+g(q^*)e(h)))$. Every edge of a face of a polytope is an
edge of the original polytope. The condition $\UD$ therefore
implies that every primitive edge direction of
$\conv (D_0(p^*))$ and $\conv (D_1(q^*))$ belongs to $\Omega$.
Translation and reflection preserve this property, since
$\Omega$ is symmetric. Hence every primitive edge direction
of $Q_0$ and $Q_1$ belongs to $\Omega$.

By \eqref{eq:average-membership-1}, $\bar d\in Q_0$ and $\bar d\in Q_1$.
Apply Lemma~\ref{lem:averaging} separately to $Q_0$ and $Q_1$,
using the same exchanges $d\in \Omega^*$ and weights
$\lambda_d$. We obtain, for every $d\in \Omega^*$,
$\lambda_d>0$ implies $d\in Q_0$, and 
$\lambda_d>0$ implies $d\in Q_1$.

Choose one $d\in \Omega^*$ with $\lambda_d>0$. Then
\[
x-d\in\conv (D_0(p^*)),\,\,\,\,\,
y+d\in\conv (D_1(q^*)).
\]
Both points are integer vectors. Since each slice demand set is a subset of $\{0,1\}^n$, its convex hull contains no other
integer points. Consequently,
\[
x-d\in D_0(p^*),\,\,\,\,\,\,
y+d\in D_1(q^*).
\]
In the above proof, we used some ideas from \cite{BCKM2013}, \cite{GPZ2024}, and \cite{NV2024}
to derive a feasible allocation from a fractional allocation.  

\medskip
\noindent\textbf{Step 4. Exact max--min duality.}

Since $d\in \Omega^*$, it maximizes $(q^*-p^*)\cdot d$ over $\Gamma_h$.
Since $x-d\in D_0(p^*)$ and $y+d\in D_1(q^*)$, the two
post-exchange bundles maximize net utility at their respective prices. Hence
\begin{align}
u(x-d)+u(y+d)
&=V_0^x(p^*)-p^*\cdot d
  +V_1^y(q^*)+q^*\cdot d\notag\\
&=V_0^x(p^*)+V_1^y(q^*)
  +(q^*-p^*)\cdot d\notag\\
&=\Phi(p^*,q^*).
\label{eq:attainment}
\end{align}
The constructed exchange is feasible for the primal problem.
Thus \eqref{eq:attainment} and weak duality
\eqref{eq:weak-duality} imply
\[
W(x,y,h)\geq\Phi(p^*,q^*)
=\min_{p,q}\Phi(p,q)\geq W(x,y,h).
\]
Therefore
\[
W(x,y,h)=\min_{p,q\in\R^n}\Phi(p,q)\geq u(x)+u(y).
\]
In particular, $d\in\Omega$, $d_h=1$, $x-d,y+d\in B$, and
\[
u(x)+u(y)\leq u(x-d)+u(y+d).
\]
This proves the theorem.
\end{proof}

 This also completes the proof of $\BK\Rightarrow\DC$.

\subsection{The cycle $\BK\Rightarrow\DC\Rightarrow\GS\Rightarrow\BK$}
\label{app:bk-dc-gs-bk}

We complete the cycle by proving $\DC\Rightarrow\GS$ and
$\GS\Rightarrow\BK$. 

\begin{lemma}[Edge isolation]
\label{lem:app-edge-isolation}
Fix a price vector $p^0\in \R^n$. For every utility function $u:\{0,1\}^n\to\R\cup\{-\infty\}$ and every edge $[a,b]$ of any demand polytope $\conv (D_u(p^0))$, there exists
$p\in\mathbb R^n$ such that $D_u(p)=\{a,b\}$.
\end{lemma}

\begin{proof}
Choose $v\in\mathbb R^n$ such that the edge $[a,b]=\argmax \{v\cdot z\mid z\in \conv(D_u(p^0))\}$.  If $\conv (D_u(p^0))$ itself is this edge, take $v=0$.
For sufficiently small $\varepsilon>0$, the price
$p=p^0-\varepsilon v$ preserves the strict utility gaps
between bundles outside $D_u(p^0)$ and those in $D_u(p^0)$, while
selecting precisely the bundles in $D_u(p^0)$ maximizing $v\cdot z$.
Their convex hull is $[a,b]$. Since the open segment $(a,b)$ contains no point $z\in \{0,1\}^n$, the only
selected bundles are $a$ and $b$.
\end{proof}

\begin{proposition}
\label{prop:app-bk-dc-gs}
$
\DC\Rightarrow\GS\Rightarrow\BK.
$
\end{proposition}

\begin{proof}
\noindent\emph{$\DC\Rightarrow\GS$.}
Fix $p\in\mathbb R^n$, $h\in\{1,\ldots,n\}$,
$\delta>0$, and $x\in D_u(p)$ with
$x\notin D_u(p+\delta e(h))$. Choose
$y\in D_u(p+\delta e(h))$. We must have $x_h=1$ and $y_h=0$. Indeed, if $x_h=0$,
increasing the price of good $h$ cannot displace $x$.
Likewise, if $y_h=1$, then
\[
v(p+\delta e(h), x)
=v(p,x)-\delta
\ge v(p,y)-\delta
=v(p+\delta e(h), y),
\]
contradicting $x\notin D_u(p+\delta e(h))$.

Apply $\DC$ to $x,y$ in coordinate $h$. There exists
$d\in\Omega$ such that $d_h>0$, $x-d,y+d\in B$, and $u(x)+u(y)\le u(x-d)+u(y+d)$. Then domain $\{0,1\}^n$ and $x_h=1$, $y_h=0$ imply $d_h=1$.
Writing the exchange inequality in terms of net utility gives
\[
v(p,x)+v(p+\delta e(h), y)
\le
v(p+\delta e(h), x-d)+v(p,y+d).
\]
By demand optimality,
\[
v(p,x)\ge v(p,y+d),
\qquad
v(p+\delta e(h), y)
\ge v(p+\delta e(h), x-d).
\]
Thus equality holds in both inequalities, and $x-d\in D_u(p+\delta e(h))$. Since $d_h=1$, this is precisely $\GS$.

\smallskip
\noindent\emph{$\GS\Rightarrow\BK$.}
We show that $\GS$ implies $\UD$. Let $[a,b]$ be any
edge of any demand polytope $\conv (D_u(p^0))$. By
Lemma~\ref{lem:app-edge-isolation}, choose $p$ such that
$D_u(p)=\{a,b\}$. Relabel the endpoints and choose a coordinate
$h$ with $a_h=0$ and $b_h=1$.

For sufficiently small $\varepsilon>0$, we have $D_u(p-\varepsilon e(h))=\{b\}$ and $D_u(p+\varepsilon e(h))=\{a\}$. Apply $\GS$ at price $p-\varepsilon e(h)$, starting from
$b$ and increasing the price of good $h$ by $2\varepsilon$.
Since $b$ is no longer demanded, there exists $d\in\Omega$
such that $d_h=1$ and $b-d\in D_u(p+\varepsilon e(h))=\{a\}$. Hence $d=b-a$. Every demand edge therefore has its primitive
direction in $\Omega$, establishing $\UD$ and thus $\BK$.
\end{proof}


\subsection{The cycle $ \DC\Rightarrow\SI\Rightarrow\BK.$}
It remains to prove $\DC\Rightarrow\SI$ and
$\SI\Rightarrow\BK$.

\begin{proposition}
\label{prop:app-bk-dc-si}
$ \DC\Rightarrow\SI\Rightarrow\BK.$
\end{proposition}

\begin{proof}
\noindent\emph{$\DC\Rightarrow\SI$.}
Fix $p\in\mathbb R^n$ and $x\in B\setminus D_u(p)$.
Choose $y\in D_u(p)$ minimizing
$\|x-y\|_1$. Choose $h$ with $x_h\ne y_h$.

Suppose first that $x_h=1$ and $y_h=0$. By $\DC$, there
exists $d\in\Omega$ such that $d_h>0$, $x-d,y+d\in B$, and $u(x)+u(y)\le u(x-d)+u(y+d)$. Domain $\{0,1\}^n$ implies $d_h=1$. Because $x-d,y+d\in\{0,1\}^n$, the domain $\{0,1\}^n$ implies
that $d_l=0$ whenever $x_l=y_l$, and
$d_l=x_l-y_l$ whenever $d_l\ne0$. Hence $y+d$ agrees with $x$
in every coordinate where $d$ is nonzero, while all other
coordinates remain unchanged. Therefore
\[
\|x-(y+d)\|_1
=\|x-y\|_1-\|d\|_1
<\|x-y\|_1,
\]
where the equality follows from domain $\{0,1\}^n$ and the strict inequality follows from $d_h=1$. By the minimality of $y$, the bundle $y+d$ is not demanded.
Thus $v(p,y+d)<v(p,y)$. Since $x-d+y+d=x+y$,
the exchange inequality gives
\[
v(p,x)+v(p,y)
\le v(p,x-d)+v(p,y+d),
\]
and therefore $v(p,x-d)>v(p,x)$. So $x-d\in B$ is a feasible improvement.

If instead $x_h=0$ and $y_h=1$, apply $\DC$ to the pair
$(y,x)$ in coordinate $h$. The same argument provides
a feasible  improvement $d\in \Omega$ from $x$ in this case as well. Hence $\SI$ holds.

\smallskip
\noindent\emph{$\SI\Rightarrow\BK$.}
We again prove $\UD$. Let $[a,b]$ be any edge of
a demand polytope. By Lemma~\ref{lem:app-edge-isolation},
choose $p$ such that $D_u(p)=\{a,b\}$. Put $w=b-a$ and $p_\varepsilon:=p-\varepsilon w$. For sufficiently small $\varepsilon>0$, we have
 $v(p_\varepsilon,b)-v(p_\varepsilon,a)
=\varepsilon\|w\|_2^2>0$, while every bundle outside $\{a,b\}$ remains strictly below
$a$ in net utility. Thus $b$ is the unique bundle strictly better
than $a$ at $p_\varepsilon$.

Since $a\notin D_u(p_\varepsilon)$, the condition $\SI$ gives
$d\in\Omega$ such that $a+d\in B$ and $v(p_\varepsilon,a+d)>v(p_\varepsilon,a)$. By the uniqueness property just established, $a+d=b$.
Therefore $d=b-a$, so the edge direction belongs to $\Omega$.
This proves $\UD$.
\end{proof}

In summary, we have proved the equivalence theorem.

\section{Proof of Proposition \ref{prop:dc-characterization}}

\begin{proof}
\emph{Necessity.}
Suppose that $u$ is $\Omega$-discrete concave.
Fix $p$, $x,y\in D_u(p)$, and $h\in\suppp(x-y)$.
There exists $d\in\Omega$ such that $d_h>0$, $x-d, y+d\in B$ and $u(x)+u(y)\leq u(x-d)+u(y+d)$.
Put
$v(p,z)=u(z)-p\cdot z$ and $M=\max_{z\in B}v(p,z)$.
Since $(x-d)+(y+d)=x+y$, the $\Omega$-exchange inequality gives
\[
2M=v(p,x)+v(p,y)
\leq v(p,x-d)+v(p,y+d)\leq2M.
\]
Thus $x-d,y+d\in D_u(p)$.

\emph{Sufficiency.}
Assume that for every $p\in \R^n$, for any  $x,y\in D_u(p)$ and 
any $h\in \suppp(x-y)$, there exists $d\in \Omega$ such that $d_h>0$ and  $x-d, y+d\in D_u(p)$. Now consider any edge $E=[x,y]$ of the polytope $\conv(D_u(p))$.
By the assumed condition,  it holds 
\[
\frac{(x-d)+(y+d)}2=\frac{x+y}2\in E.
\]
This implies that $x-d$ and $y+d$ are in the
set $E$, because $E$ is an edge. 
Because $x$ and $y$ are in $\{0,1\}^n$ and $d_h>0$,
we have $x-d\ne x$ and hence $x-d=y$.
Therefore $x-y=d\in\Omega$.
Every demand edge $[x,y]$ thus has its direction in $\Omega$.
So $u$ satisfies $\BK$. By the equivalence theorem, $u$ is $\Omega$-discrete concave.
\end{proof}

 \section{Proof of Proposition \ref{prop:max-convolution-closure}}

The preservation of edge directions under Minkowski addition
is a standard property of polytopes; see
\citet[Lemma~3.7]{FujishigeEtAl2017}. The argument below extends this property from polytopes
to arbitrary polyhedra.

\begin{lemma}[Edge directions of Minkowski sums]
\label{lem:minkowski-edges}
Let $P,Q\subseteq\R^n$ be nonempty polyhedra and let
$W\subseteq\Z^n\setminus\{0\}$ be a nonempty finite set.
If every edge of $P$ and $Q$ is parallel
to a vector in $W$, then every edge 
of $P+Q$ is parallel to a vector in $W$.
\end{lemma}
\begin{proof}
Let $E$ be an edge of $P+Q$. Then there exists some
$c\in\R^n$ such that $E$ is equal to $\argmax\{c\cdot x\mid x\in P+Q\}$. Maximizing the linear functional
$c\cdot z$ over $P+Q$ amounts to 
$\max_{x\in P} c\cdot x+ \max_{y\in Q} c\cdot y$. Hence $E$ is the Minkowski sum of
the corresponding exposed faces of $P$ and $Q$.
Since $E$ is one-dimensional, each of these faces has
dimension at most one, and at least one has dimension
one. Its direction is therefore parallel to that of $E$. The conclusion
follows from the assumption.
\end{proof}

 We will also use the following decomposition property; see, for example,
\citet{TranYu2019}.  

\begin{lemma}[Lattice decomposition property]
\label{lem:lattice-decomposition}
Let $P,Q$ be integral polytopes whose edge directions are parallel to vectors in a unimodular exchange system $\Omega$. Then
\begin{equation}\label{eq:lattice-decomposition}
(P+Q)\cap\Z^n=(P\cap\mathbb Z^n)+(Q\cap\Z^n).
\end{equation}
\end{lemma}

\begin{lemma}
\label{lem:aggregate-demand}
For every $j=1,\cdots,m$, write $D^j(p)=D_{u^j}(p)$. For every $p\in\R^n$,
\begin{equation}\label{eq:aggregate-demand}
D_U(p)=D^1(p)+\cdots+D^m(p).
\end{equation}
\end{lemma}

\begin{proof}
For every feasible decomposition $q=\sum_jx^j$, the aggregate surplus decomposes as
\[
\sum_j u^j(x^j)-p\cdot q
=\sum_j\bigl(u^j(x^j)-p\cdot x^j\bigr).
\]
Maximizing over all bundles and all decompositions gives
\[
\max_q\{U(q)-p\cdot q\}
=\sum_{j=1}^m\max_{x^j\in B^j}\{u^j(x^j)-p\cdot x^j\}.
\]
A decomposition attains the maximum if and only if every component $x^j$ maximizes the corresponding individual surplus. This is exactly \eqref{eq:aggregate-demand}.
\end{proof}

\begin{lemma}
\label{lm:aggregate-demand-geometry}
For every $p\in\R^n$, the aggregate demand set $D_U(p)$ is hole free, and every edge direction of $\conv(D_U(p))$ is parallel to a vector in $\Omega$.
\end{lemma}

\begin{proof}
Fix $p$ and write $Q^j=\conv(D^j(p))$. By Proposition~\ref{prop:basic-properties}, $D^j(p)=Q^j\cap\Z^n$ and every edge of $Q^j$ is parallel to a vector in $\Omega$. Lemma~\ref{lem:minkowski-edges} implies that every edge of $Q:=Q^1+\cdots+Q^m$ is also parallel to a vector in $\Omega$. By the aggregate-demand identity,
\[
Q=\conv\bigl(D^1(p)+\cdots+D^m(p)\bigr)=\conv(D_U(p)).
\]
Hence, every edge direction
of $\conv(D_U(p))$ is parallel to a vector in $\Omega$.

Apply Lemma~\ref{lem:lattice-decomposition} successively to the integral polytopes $Q^j$. Every partial Minkowski sum remains an integral polytope with edge directions parallel to vectors in $\Omega$, so
\[
\begin{aligned}
\conv(D_U(p))\cap\Z^n
&=(Q^1+\cdots+Q^m)\cap\Z^n\\
&=(Q^1\cap\Z^n)+\cdots+(Q^m\cap\Z^n)\\
&=D^1(p)+\cdots+D^m(p)=D_U(p).
\end{aligned}
\]
Thus $D_U(p)$ is hole free.
\end{proof}

The following lemma is given by \citet[Definition~2.10 and Lemma~2.11]{BaldwinKlemperer2019}.

\begin{lemma}\label{lem:demand-criterion}
A function $u:S\to \R$ with $S\subset \Z^n$ and a finite nonempty set $\dom(u)$ is concave extensible and $\dom(u)$ is hole free  
if and only if  $D_u(p)$ is hole free  for every $p\in\R^n$.
\end{lemma}

\begin{proof}[Proof of Proposition \ref{prop:max-convolution-closure}]Let $B=\dom (U)$.

\noindent\textit{(i).}
Fix $x,y\in B$ and $h\in\suppp(x-y)$. Choose maximizing decompositions $x=\sum_{j=1}^m x^j$ and  $y=\sum_{j=1}^m y^j$ with $x^j,y^j\in B^j$ such that $U(x)=\sum_{j=1}^m u^j(x^j)$ and $U(y)=\sum_{j=1}^m u^j(y^j)$. Since $x_h>y_h$, there is an agent $k$ with $x_h^k=1$ and $y_h^k=0$. The $\Omega$-exchange inequality for $u^k$ gives
$d\in\Omega$ such that $d_h>0$, $x^k-d,y^k+d\in B^k$, and
\[
u^k(x^k)+u^k(y^k)
\leq u^k(x^k-d)+u^k(y^k+d).
\]
Replace only agent $k$'s bundles in the two decompositions by
$x^k-d$ and $y^k+d$. These are feasible decompositions of $x-d$ and
$y+d$, respectively. Hence $x-d,y+d\in B$ and
\[
\begin{aligned}
U(x-d)+U(y+d)
&\geq
\sum_{j\ne k}\bigl(u^j(x^j)+u^j(y^j)\bigr)\\
&\quad+u^k(x^k-d)+u^k(y^k+d)\\
&\geq U(x)+U(y).
\end{aligned}
\]
This proves the $\Omega$-exchange inequality.

\smallskip

\noindent\textit{(ii)-(iii).}
By Lemma~\ref{lm:aggregate-demand-geometry}, every demand set
of $U$ is hole free. Lemma~\ref{lem:demand-criterion}
therefore implies that $\operatorname{dom}(U)$ is
hole free and $U$ is concave extensible.
\end{proof}

\section{Proof of Theorem \ref{thm:equilibrium}}

\begin{proof}
By Proposition \ref{prop:max-convolution-closure}, $\dom (U)$
is hole free and $U$ is concave extensible. Hence
$q\in \dom (U)$ and
$U(q)=\widehat U(q)$, where $\widehat U$ is the
polyhedral concave envelope of $U$.

Since $\widehat U$ is polyhedral concave in $\R^n$, the supporting hyperplane theorem implies that there exists
$p\in\mathbb R^n$ supporting $\widehat U$ at $q$, so that
$U(z)-p\cdot z
\le U(q)-p\cdot q$ for all $z\in\dom (U)$. Thus $q\in D_U(p)$. By Lemma \ref{lem:aggregate-demand},
$D_U(p)=\sum_{j=1}^m D^j(p)$, there exist $x^j\in D^j(p)$ such that $\sum_{j=1}^m x^j=q$. Therefore, the allocation clears the market and each
agent maximizes utility net of expenditure at the common
price $p$. Hence $(p,(x^j)_{j\in M})$ is a competitive
equilibrium.
\end{proof}

\section{Proof of Theorem~\ref{thm:necessity}}

\begin{proof}

\textbf{Step 1. Construct the common set of demand edge directions.}

Let $E$ be the union, over all $u\in\mathcal U$ and all
$p\in\mathbb R^n$, of both orientations of every primitive edge
direction of $\conv (D_u(p))$. Every vertex of $\conv (D_u(p))$ belongs to $\{0,1\}^n$. Hence, if
$[a,b]$ is an edge, then $b-a\in\{-1,0,1\}^n\setminus\{0\}$. In particular, $b-a$ is primitive. Therefore $E\subseteq\{-1,0,1\}^n\setminus\{0\}$, so $E$ is finite and symmetric. We show that $E$ is unimodular.

\medskip
\noindent
\textbf{Step 2. Isolate any demand edge.}

Fix $r\in E$ and choose an edge $[a,b]$ of a demand polytope
of some $u\in\mathcal U$ with $b-a=r$.
By Lemma~\ref{lem:app-edge-isolation}, there exists $p^*$
such that $D_u(p^*)=\{a,b\}$.
By hypothesis~(i), $w(x):=u(x)-p^*\cdot x$ belongs to
$\mathcal U$, and its unpriced maximizers are exactly $a,b$.

\medskip
\noindent
\textbf{Step 3. Prove that $E$ is unimodular.}

Suppose, to the contrary, that there
exist linearly independent vectors $r^1,\ldots,r^s\in E$, and real coefficients $\alpha_1,\ldots,\alpha_s$, not all
integers, such that $\sum_{j=1}^s\alpha_j r^j\in\mathbb Z^n$. Subtracting the integer parts of the coefficients, we obtain
$\theta_j\in[0,1)$, not all zero, such that 
\[z:=\sum_{j=1}^s\theta_jr^j\in\mathbb Z^n.
\tag{1}\label{eq:boolean-nec-theta}
\]

For each $j=1,\cdots,s$, apply Step 2 to obtain a utility
$w^j\in\mathcal U$ whose unpriced maximizers are exactly two
bundles $a^j,b^j\in B_{w^j}:=\dom(w^j)$ satisfying
$b^j-a^j=r^j$ and 
\[
w^j(a^j)=w^j(b^j)=M_j
=\max_{x\in B_{w^j}}w^j(x).
\tag{2}\label{eq:boolean-nec-edge}
\]

Consider the supply
\[
q:=\sum_{j=1}^s(a^j+\theta_j r^j)
  =\sum_{j=1}^s a^j+z.
\tag{3}\label{eq:boolean-nec-supply}
\]
By \eqref{eq:boolean-nec-theta}, $q\in\mathbb Z^n$. Moreover,  
\[
\bar x^j:=a^j+\theta_j r^j
=(1-\theta_j)a^j+\theta_j b^j\in \conv B_{w^j}
\]
Hypothesis (ii), applied to the $s\le n$ utilities $w^1,\ldots,w^s$, therefore guarantees
a competitive equilibrium $(p,x^1,\ldots,x^s)$ at supply $q$.

At equilibrium, each $x^j$ maximizes
$w^j(x)-p\cdot x$ over $B_{w^j}$. Comparing it with the convex
combination of the two unpriced maximizers in \eqref{eq:boolean-nec-edge} gives
\[
\begin{aligned}
w^j(x^j)-p\cdot x^j
&\ge (1-\theta_j)
       \bigl(M_j-p\cdot a^j\bigr)
   +\theta_j\bigl(M_j-p\cdot b^j\bigr)\\
&=M_j-p\cdot\bar x^j.
\end{aligned}
\tag{4}\label{eq:boolean-nec-individual}
\]
Summing \eqref{eq:boolean-nec-individual} over $j$ and using market clearing together with
\eqref{eq:boolean-nec-supply}, we obtain
\[
\sum_{j=1}^s w^j(x^j)\ge\sum_{j=1}^s M_j.
\tag{5}\label{eq:boolean-nec-welfare}
\]
But $w^j(x^j)\le M_j$ for every $j$. Thus equality holds
term by term, and every $x^j$ is an unpriced maximizer of $w^j$.
By \eqref{eq:boolean-nec-edge}, it follows that $x^j=a^j+t_jr^j$,  $t_j\in\{0,1\}$.
Market clearing and \eqref{eq:boolean-nec-supply} now imply
\[
\sum_{j=1}^s(t_j-\theta_j)r^j=0.
\]
Since $r^1,\ldots,r^s$ are linearly independent,
$t_j=\theta_j$ for every $j$. This is impossible because
$t_j\in\{0,1\}$, whereas the $\theta_j$ belong to $[0,1)$
and at least one is strictly positive. This contradiction proves that $E$ is unimodular.

\medskip
\noindent
\textbf{Step 4. Construct the common unimodular exchange system.}

If $E\ne\emptyset$, set $\Omega=E$. Otherwise, set $\Omega=\{\pm e(h)\mid h\in N\}$. In either case, $\Omega$ is a finite symmetric unimodular exchange
system. By construction, every edge of every demand polytope
$\conv (D_u(p))$ is parallel to a vector in $\Omega$. Hence every
$u\in\mathcal U$ satisfies the unimodular demand type condition
$\mathrm{UD}_{\Omega}$. By Theorem~\ref{thm:bk-demand}, every $u\in\mathcal U$ is
$\Omega$-discrete concave. This completes the proof.
\end{proof}

\section{Proof of Theorem~\ref{thm:separation}}
\label{app:separation}

We first establish an integral supporting hyperplane theorem, which will
also be used to prove discrete separation theorem, the integer price equilibrium theorem, and the second welfare theorem.

\begin{lemma}[Integral supporting hyperplane]
\label{lem:integral-support}
Let $\Omega$ be a unimodular exchange system, and let
$\varphi:\Z^n\to\Z\cup\{-\infty\}$ have a nonempty finite effective
domain. Suppose that, for every $q\in\R^n$, $D_\varphi(q)$ is hole free and every edge direction of $\conv (D_\varphi(q))$ is parallel to a vector
in $\Omega$. Then, for every $z_0\in\dom(\varphi)$, there exists
$p\in\Z^n$ such that
\[
\varphi(z)\leq\varphi(z_0)+p\cdot(z-z_0)
\qquad(z\in\Z^n).
\]
\end{lemma}

\begin{proof}
Put $C=\conv(\dom(\varphi))$,
$L=\operatorname{span}_\R(C-C)$, and $r=\dim (C)$.
If $r=0$, take $p=0$. Assume henceforth that $r>0$.

\smallskip
\noindent
\textbf{Step 1. Choose a real supporting price.}

The upper hull of the lifted points $(z,\varphi(z))$, with
$z\in\dom\varphi$, induces a polyhedral subdivision of $C$.  Its maximal cells are $r$-dimensional and cover $C$. Hence, for every $z_0\in\dom(\varphi)$, there exists $q\in\R^n$ such that $P:=\conv(D_\varphi(q))$ is $r$-dimensional and contains $z_0$; see \citet[Definition~2.15,
Proposition~2.16, and Lemmas~2.17--2.18]{BaldwinKlemperer2019}. By hole freeness, $z_0\in P\cap\Z^n=D_\varphi(q)$.
Thus $q$ supports $\varphi$ at $z_0$:
\[
\varphi(z)-\varphi(z_0)\leq q\cdot(z-z_0)
\qquad(z\in\dom(\varphi)).
\]

\smallskip
\noindent
\textbf{Step 2. Obtain integer increments along a basis of $L$.}
Since $P\subseteq C$ and $\dim P=\dim (C)$, the edge directions
of $P$ span $L$. Choose independent vectors
$d^1,\ldots,d^r\in\Omega$ parallel to edges of $P$ and spanning $L$.

Each $d^k$ is primitive. If $v^k,(v')^k$ are the endpoints of a
corresponding edge, label them so that
$(v')^k-v^k=\lambda_k d^k$ for some positive integer $\lambda_k$.
Then $v^k+d^k$ is an integer point on that edge. Hole freeness
therefore gives $v^k,v^k+d^k\in D_\varphi(q)$. Since $\varphi$ is integer-valued,
\[
q\cdot d^k
=\varphi(v^k+d^k)-\varphi(v^k)\in\Z,
\qquad k=1,\ldots,r.
\]

\smallskip
\noindent
\textbf{Step 3. Extend these increments to an integer price.}
By unimodularity, $d^1,\ldots,d^r$ extend to a basis
$d^1,\ldots,d^n$ of $\Z^n$. Define $p$ by
\[
p\cdot d^k=
\begin{cases}
q\cdot d^k,&k\leq r,\\
0,&k>r.
\end{cases}
\]
These equations have the form $K^\top p=b$, where
$K=(d^1,\ldots,d^n)$ is unimodular and $b\in\Z^n$.
Hence $p=K^{-\top}b\in\Z^n$.

By construction, $p\cdot d^k=q\cdot d^k$ for $k=1,\ldots,r$. Since $d^1,\ldots,d^r$ span $L$, it follows that
$p\cdot v=q\cdot v$ for every $v\in L$. Since $z-z_0\in L$ for every
$z\in\dom\varphi$, Step 1 gives
\[
\varphi(z)-\varphi(z_0)
\leq q\cdot(z-z_0)
=p\cdot(z-z_0)
\qquad(z\in\dom(\varphi)).
\]
For $z\notin\dom\varphi$, the inequality holds because $\varphi(z)=-\infty$.
\end{proof}

\begin{proof}[Proof of Theorem~\ref{thm:separation}]Write $u=-g$ and define
\[
h(z)=
\max_{\substack{x\in\dom (f),\ y\in\dom (g)\\x-y=z}}
\{f(x)-g(y)\},
\]
with $h(z)=-\infty$ when no decomposition exists.
Then $\dom(h)=\dom(f)-\dom(g)$ is nonempty and finite, and $h$ is integer-valued on this domain.
For every $q\in\R^n$,
\[
h(z)-q\cdot z
=
\max_{\substack{x\in\dom (f),\ y\in\dom (g)\\x-y=z}}
\bigl\{[f(x)-q\cdot x]+[u(y)+q\cdot y]\bigr\}.
\]
Maximizing over $z$ is therefore equivalent to maximizing the
two bracketed terms independently. Since all maxima are attained, $D_h(q)=D_f(q)-D_u(-q)$. Put $P=\conv (D_f(q))$ and $Q=\conv (D_u(-q))$.
The two demand sets are hole free because they lie in
$\{0,1\}^n$, and Lemma~\ref{lem:demand-edge-directions}
implies that every edge of $P$ and $Q$ is parallel to a vector
in $\Omega$. The same holds for $-Q$, since $\Omega=-\Omega$.
Applying Lemma~\ref{lem:lattice-decomposition} to $P$ and $-Q$
gives $D_h(q)=(P-Q)\cap\Z^n$. Taking convex hulls gives $\conv (D_h(q))=P-Q$. Moreover, Lemma~\ref{lem:minkowski-edges} implies that
every edge of $P-Q$ is parallel to a vector in $\Omega$.
Thus $h$ satisfies the hypotheses of
Lemma~\ref{lem:integral-support}.

\smallskip
The domain intersection assumption and $f\leq g$ give $0\in\dom (h)$, and
\[h(0)=
\max_{x\in\dom (f)\cap\dom (g)}\{f(x)-g(x)\}\leq0.
\]
By Lemma~\ref{lem:integral-support}, there is $p\in\Z^n$ such that
\[
h(z)\leq h(0)+p\cdot z\leq p\cdot z
\qquad(z\in\Z^n).
\]
For every $x\in\dom f$ and $y\in\dom (g)$,
\[
f(x)-g(y)
\leq h(x-y)
\leq p\cdot(x-y).
\]
Rearranging and then taking the maximum over $x$ and the minimum
over $y$ yields
\[
\max_{x\in\dom (f)}\{f(x)-p\cdot x\}
\leq
\min_{y\in\dom (g)}\{g(y)-p\cdot y\}.
\]

We next choose the integer intercept. Set
\[
a:=\max_{x\in\dom (f)}\{f(x)-p\cdot x\}\in\Z.
\]
The definition of $a$ gives $f(x)\leq a+p\cdot x$ on $\dom (f)$,
and the preceding ordering gives $a+p\cdot y\leq g(y)$ on
$\dom (g)$. Outside these domains the corresponding inequalities
hold automatically. Hence $f(x)\leq a+p\cdot x\leq g(x)$ for all $x\in\{0,1\}^n$.
\end{proof}

\section{Proof of Theorem~\ref{thm:integer-price-equilibrium}}

\begin{proof}
Let $U=u^1\oplus\cdots\oplus u^m$.
Feasibility gives $q\in\dom (U)$, and $U$ is integer-valued
on its finite effective domain.

By Lemma~\ref{lm:aggregate-demand-geometry},
every demand set of $U$ is hole free, and every edge direction of its
convex hull is parallel to a vector in $\Omega$.
Applying Lemma~\ref{lem:integral-support} at $q$, we obtain
$p\in\Z^n$ satisfying
\[
U(z)\leq U(q)+p\cdot(z-q)
\qquad(z\in\Z^n).
\]
Equivalently, $q\in D_U(p)$. Lemma~\ref{lem:aggregate-demand} then gives bundles
$x^1,\ldots,x^m$ such that
\[
x^j\in D^j(p)\quad(j=1,\ldots,m),
\qquad
\sum_{j=1}^m x^j=q.
\]
Thus $(p,(x^j)_{j\in M})$ is a competitive equilibrium with
integer prices.
\end{proof}

\section{Proof of Theorem \ref{thm:second-welfare}}
\begin{proof}
Write $X=(x^j)_{j\in M}$ and define the aggregate utility $U=u^1\oplus\cdots\oplus u^m$. The function $U$ is integer-valued on its nonempty finite
effective domain. Lemma~\ref{lm:aggregate-demand-geometry} shows that for every $\tilde p\in \R^n$, we have $D_U(\tilde p)=\conv(D_U(\tilde p))\cap\Z^n$,
and every edge of $\conv(D_U(\tilde p))$ is parallel to a vector in $\Omega$. Since $X$ is feasible, $q\in\dom (U)$. Applying Lemma~\ref{lem:integral-support}  to $U$ at $q$,  there exists $p\in\Z^n$ such that \[
U(z)\leq U(q)+p\cdot(z-q)
\qquad(z\in\Z^n).
\]
Efficiency implies $U(q)=\sum_{j\in M}u^j(x^j)$. For every $j\in M$ and $y\in\dom (u^j)$, keeping the other
agents' bundles fixed gives
\[
u^j(y)-u^j(x^j)
\leq U(q-x^j+y)-U(q)
\leq p\cdot(y-x^j).
\]
Hence $x^j\in D_{u^j}(p)$ for every $j\in M$.
Since $\sum_{j\in M}x^j=q$, the integer price vector $p$
supports $X$.
\end{proof}

\section{Proof of Theorem \ref{thm:splitting}}

 \begin{proof}
Let $L=\operatorname{span}_{\mathbb R}(\Omega)$ and $r=\dim (L)$.
Choose $b^1,\ldots,b^r\in\Omega$ forming a basis of $L$,
and extend them to a lattice basis $b^1,\ldots,b^n$ of
$\mathbb Z^n$. Write $B=(b^1,\ldots,b^n)$ and let $C$
be the matrix whose columns are the first $r$ coordinates
of $B^{-1}d$, $d\in\Omega$. Since $C$ contains $I_r$ and
all nonsingular $r\times r$ minors are $\pm1$, the standard argument implies that $C$ is totally
unimodular. Hence $A=[C, -C]^\top$ is totally unimodular. Let $Q=\{y\in\mathbb R^r \mid Ay\leq\mathbf 1\}$. We prove by induction on $k\geq 1$ that $Q$ satisfies the following property:
\begin{equation}\label{eq:ID}
kQ\cap\mathbb Z^r
=
\{y^1+\cdots+y^k \mid 
y^1,\ldots,y^k\in Q\cap\mathbb Z^r\}
\qquad(k\geq1).
\end{equation}
Clearly, \eqref{eq:ID} holds for $k=1$. Let $k\geq2$ and assume the assertion for $k-1$. Pick any $x\in kQ\cap\mathbb Z^r$. Define the polytope
\[
R=\{y\in\mathbb R^r \mid Ay\leq\mathbf 1,\;
-Ay\leq(k-1)\mathbf 1-Ax\}.
\]
Since $x/k\in R$ and $R\subseteq[-1,1]^r$, $R$ is nonempty and bounded. Its constraint matrix is totally unimodular and its right-hand side is integral.
By the Hoffman--Kruskal theorem \citep{Schrijver1986}, $R$ is integral.
Thus, it contains an integer point $y\in Q$ such that $x-y\in(k-1)Q$. So $x,y\in \Z^r$ implies $x-y \in \Z^r$. Hence $x\in Q\cap \Z^r+ (1-k) Q\cap \Z^r$.  The reverse inclusion follows from convexity of $Q$. Hence \eqref{eq:ID} holds for all $k\geq 1$. This completes the induction.

For each $h\in N$, let $a_h=\max(\{1\}\cup\{|d_h| \mid d\in\Omega\})$  and
$\beta^h=(B_{h1},\ldots,B_{hr})$. Since $d\in L$, the last $n-r$ coordinates of $B^{-1}d$ are zero, and hence $\sum_{j=1}^r B_{hj}(B^{-1}d)_j=d_h$.
Thus $\beta^h\in a_hQ\cap \Z^r$. By \eqref{eq:ID}, choose
$\alpha^{h,1},\ldots,\alpha^{h,a_h}\in Q\cap\mathbb Z^r$
such that $\beta^h=\sum_{t=1}^{a_h}\alpha^{h,t}$. Define $\gamma^{h,t}\in\mathbb Z^n$ by
\[
\begin{aligned}
\gamma^{h,1}=&(\alpha^{h,1},B_{h,r+1},\ldots,B_{hn}),\\
\gamma^{h,t}=&(\alpha^{h,t},0,\ldots,0),
\qquad t=2,\ldots,a_h.
\end{aligned}
\]

Let $I=\{(h,t)\mid h\in N,\ 1\leq t\leq a_h\}$,
and define $F\in\mathbb Z^{I\times n}$ by taking
$\gamma^{h,t}B^{-1}$ as its row indexed by $(h,t)$.
For every $d\in\Omega$,
\[
\begin{aligned}
(Fd)_{h,t}=\gamma^{h,t}B^{-1}d=\sum_{j=1}^r\alpha^{h,t}_j(B^{-1}d)_j
\in\{-1,0,1\},
\end{aligned}
\]
because $\alpha^{h,t}\in Q\cap\mathbb Z^r$.
Define $S:\mathbb R^I\to\mathbb R^n$ by
$(Sz)_h=\sum_{t=1}^{a_h}z_{h,t}$.
Since $\sum_{t=1}^{a_h}\gamma^{h,t}
=(B_{h1},\ldots,B_{hn})$, we obtain $SF=I_n$.

To prove unimodularity, take any independent family from
$\widehat\Omega$.
The vectors of $\Omega$ corresponding to its lifted vectors
are independent, so extend them to a lattice basis
$v^1,\ldots,v^n$ of $\mathbb Z^n$.
Then $Fv^1,\ldots,Fv^n$, and $e(h,t)-e(h,1)$, $1\le h\le n,\ 2\le t\le a_h$ form a lattice basis of $\mathbb Z^I$. Indeed, applying $S$ shows that these vectors are linearly
independent: $SF=I_n$, while
$S(e(h,t)-e(h,1))=0$.
The remaining difference vectors are themselves linearly
independent. 

To show that they generate $\mathbb Z^I$ over the integers,
take any $z\in\mathbb Z^I$. Since $Sz\in\mathbb Z^n$ and
$v^1,\ldots,v^n$ form a lattice basis of $\mathbb Z^n$,
$F(Sz)$ is an integer combination of $Fv^1,\ldots,Fv^n$.
Moreover, $S(z-F(Sz))=0$, so the coordinates of
$z-F(Sz)$ sum to zero within each block. Hence, within each
block, this vector is an integer combination of the
differences $e(h,t)-e(h,1)$, $t=2,\ldots,a_h$.
Thus the displayed vectors generate $\mathbb Z^I$ over
the integers, proving the claim.

Since this lattice basis extends the original independent
family (after adjusting signs where necessary), every
independent family in $\widehat\Omega$ extends to a lattice basis of $\mathbb Z^I$. Hence $\widehat\Omega$ is unimodular.\end{proof}

\section{Proof of Proposition~\ref{prop:exact-mnatural}}\label{app:exact-mnatural}
\begin{proof}
It suffices to identify the   condition $\text{DC}_{\Omega_{GS}}$ with the $M^\natural$-concavity.
Fix $x,y\in\dom (u)$ and $h\in\suppp(x-y)$. The vectors in $\Omega_{GS}$ with positive $h$-th coordinate are precisely $e(h)$ and $e(h)-e(l)$, $l\neq h$.  If $d=e(h)$, the feasibility requirements $x-d,y+d\in B$ are exactly those in alternative (a) of Definition~\ref{def:mnatural}.

Suppose instead that $d=e(h)-e(l)$. Since $x_h=1$ and $y_h=0$, feasibility in coordinate $l$ requires $x_l=0$ and $y_l=1$. Thus $l\in\suppm(x-y)$. Together with the required membership of the adjusted bundles in $B$, we have $x-d=x-e(h)+e(l)$, and $y+d=y+e(h)-e(l)$. The $\Omega$-exchange inequality is therefore exactly alternative (b).

Conversely, alternative (a) uses the direction $e(h)\in\Omega_{GS}$, and alternative (b) uses $e(h)-e(l)\in\Omega_{GS}$. Hence, the feasible exchanges and their inequalities coincide term by term.
\end{proof}

\section{Proof of Proposition~\ref{prop:exact-gm}}\label{app:exact-gm}
\begin{proof}
It suffices to identify the condition $\text{DC}_{\Omega_{GSC}}$ with the GM-concavity.
Fix $x,y\in\dom (u)$ and $h\in\suppp(x-y)$, and let $h\in S_k$.
The vectors in $\Omega_{GSC}$ with positive $h$th coordinate are
precisely $e(h)$, $e(h)-e(l)$, $l\in S_k\setminus\{h\}$, and $e(h)+e(l)$, $l\in S_k^c$. 

The direction $e(h)$ gives the single-good transfer. If
$d=e(h)-e(l)$, feasibility of $x-d$ and $y+d$ in $\{0,1\}^n$ forces
\(x_l=0\) and \(y_l=1\), and hence
\(l\in\suppm(x-y)\cap S_k. \)
If $d=e(h)+e(l)$, feasibility forces
\(x_l=1\) and \(y_l=0\), and hence
\(l\in\suppp(x-y)\cap S_k^c.\)
Therefore, the feasible $\Omega_{GSC}$ directions are exactly the
three alternatives in Definition~\ref{def:gm-concavity}, and the
corresponding utility inequalities coincide term by term.
\end{proof}

\section{Proof of Proposition \ref{prop:mGSC}}

\begin{proof}
Suppose the containment holds for some partition
$(\widehat S_1,\widehat S_2)$. Reversing the signs of the
coordinates in $\widehat S_2$ transforms every vector in
$\Omega_{mGSC}$ into a vector of the form $\pm e(i)$ or $\pm(e(i)-e(j))$.
The matrix having these vectors as columns is totally unimodular. Hence $\Omega_{mGSC}$ is unimodular.

Conversely, suppose no such partition exists.  Let $\mathcal S$
and $\mathcal C$ denote the sets of pairs corresponding to substitutes and complements directions in $\Omega_{mGSC}$. In the graph with these
edge sets,  give one vertex in each
component sign $+1$. Extend signs along paths, preserving signs
across edges in  $\mathcal S$ and reversing them across edges in $\mathcal C$. If every cycle contained an even number of edges in $\mathcal C$, the signs would be independent of the chosen paths and give the required partition. Hence, some cycle contains an odd number
of edges in $\mathcal C$. After changing coordinate signs and vector signs, the vectors
corresponding to this cycle become
$e(v_1)-e(v_2),\ \ldots,\ e(v_{k-1})-e(v_k),
e(v_k)+e(v_1)$. These vectors are linearly independent, but taking their sum and dividing it by $2$ gives the integer vector $e(v_1)$. Thus they do not generate all integer
vectors in their real span, contradicting unimodularity.
\end{proof}

\section{Proof of Proposition \ref{prop:delivery-network}}

\begin{proof} 
Let $A$ be the matrix whose columns are the vectors in
$\Omega_m$. We use the Ghouila--Houri theorem \citep{Schrijver1986}. Fix $R\subseteq N$. For $k=1,\ldots,m-1$, define
$\alpha_k\in\{0,1\}$ by setting $\alpha_1=1$ if
$R\cap S_1\ne\emptyset$, and $0$ otherwise, and,
for $k=2,\ldots,m-1$, setting $\alpha_k=1$ if $b_k\in R$,
and $0$ otherwise. For each class $S_k$, assign the sign $+1$ to every element
of $R\cap S_k$ if an even number of
$\alpha_1,\ldots,\alpha_{k-1}$ equal one, and the sign
$-1$ otherwise. Let $s_k$ denote the sign assigned to class $S_k$,
for $k=1,\ldots,m$.

All signed sums are taken over rows in $R$. The signed sums of all unit columns and substitution
columns belong to $\{-1,0,1\}$, since all elements of
$R\cap S_k$ receive the same sign. It remains to consider the complementary columns. For
$e(i)+e(j)$, where $i\in S_1$ and $j\in S_2$, and $e(i)+\sum_{k=2}^{t-1}e(b_k)+e(j)$, where $i\in S_1$,  $j\in S_t$, and $3\le t\le m$, the signed sum is
\[
\mathbf 1_{\{i\in R\}}s_1
+\sum_{k=2}^{t-1}\alpha_ks_k
+\mathbf 1_{\{j\in R\}}s_t.
\]
For $\sum_{k=s}^{t-1}e(b_k)+e(j)$, where
$2\le s<t\le m$ and $j\in S_t$, the signed sum is
\[
\sum_{k=s}^{t-1}\alpha_ks_k
+\mathbf 1_{\{j\in R\}}s_t.
\]

By construction, if $\alpha_k=0$, the term $\alpha_ks_k$ is zero and
$s_{k+1}=s_k$. If $\alpha_k=1$, the term is $s_k$ and
$s_{k+1}=-s_k$. For a column starting in $S_1$, $i\in R$ implies
$\alpha_1=1$ and $s_2=-s_1$. Zero intermediate terms
leave the sign unchanged. Hence the nonzero terms
in each signed sum alternate in sign, and their sum
belongs to $\{-1,0,1\}$. The negative columns have opposite signed sums. Hence, the Ghouila--Houri theorem implies
that $A$ is totally unimodular, and hence
$\Omega_m$ is a unimodular exchange system.\end{proof}

\section{Proof of Proposition \ref{prop:path-complement}}

\begin{proof} Let $A$ be the matrix whose columns are the vectors in $\Omega_{PC}$.
Since $H(\mathcal B)$ is simple and ring free, its graph
is a disjoint union of paths. Every column of $A$ corresponds to 
a singleton, a pair, a path, or the union of two paths
$P\in P^1$ and $Q\in P^2$.

We show that $A$ is totally unimodular using the
Ghouila-Houri theorem. Take any subset $R\subseteq N$. On each path $P$, list the vertices of $R\cap P$ in path order and assign alternating signs, starting with $+1$
for $P\in P^1$ and with $-1$ for $P\in P^2$. Let $s_P$ be the sum of the signs assigned to vertices
in $R\cap P$. Then $s_P\in\{0,1\}$ for $P\in P^1$
and $s_P\in\{0,-1\}$ for $P\in P^2$. Assign the sign $+1$ to rows in $R$ corresponding to
singletons outside the paths. Every nonnegative column of $A$ then has signed sum in
$\{-1,0,1\}$. This is immediate for singleton and
pair columns, while path and path-generated columns
have signed sums $s_P$ and $s_P+s_Q$, respectively. The negative columns have opposite signed sums.
Thus, the Ghouila-Houri theorem implies that $A$
is totally unimodular, and hence $\Omega_{PC}$ is a unimodular exchange system.\end{proof}

\section{Proof  of Proposition \ref{prop:circular-complements}}

\begin{proof}
Let $m:=nk$. For $h\in N(k)$, let $B_h=\{h,h+1,\ldots,h+n-1\}$ and let
$v_h=\mathbf{1}_{B_h}$, where all subscripts are interpreted modulo $m$. 
Let $A$ be the matrix whose columns are the vectors in $\Omega_{CCS}$.
 Let $\{v_h\mid h\in H\}$ be a set of linearly independent
vectors taken from the columns of $A$.
Suppose \[x=\sum_{h\in H}a_hv_h\in\mathbb Z^{m}.\] Set $a_h=0$ for $h\notin H$. Since $x_j=\sum_{t=0}^{n-1}a_{j-t}$, subtracting the
corresponding expression for $x_{j-1}$ gives
\[
a_j-a_{j-n}=x_j-x_{j-1}\in\mathbb Z.
\]
The coefficients in each residue class modulo $n$ have the
same fractional part.

For every $r=1,\ldots,n$, we have $\sum_{t=0}^{k-1}v_{r+tn}=\mathbf{1}$.
If $H$ contained every index from two distinct residue classes
modulo $n$, subtracting their vector sums would give a  linear dependence among $\{v_h\mid h\in H\}$, contradicting independence.

Thus $H$ contains at most one entire residue class. Every class not entirely contained in $H$ has an index
$h\notin H$, for which $a_h=0$. Since coefficients in the same
class differ by integers, all coefficients in that class are integers.  If no entire residue class is contained in $H$, we have already proved that all coefficients are integers. Otherwise,  let $R$ be the remaining class to be checked.
For every $j\in R$, the indices $j-1,\ldots,j-n+1$, belong to the other residue classes
modulo $n$. Their coefficients are therefore integers, so $a_j=x_j-\sum_{t=1}^{n-1}a_{j-t}\in\Z$.  Hence all $a_h$ are integers. Allowing negative vectors does not
change the conclusion. Hence
$\Omega_{CCS}$ is a unimodular exchange system.
\end{proof}

\section{Proof of Proposition \ref{prop:component-complements}}
\begin{proof} Let $A$ be the matrix whose columns are the nonnegative vectors of $\Omega_{CC}$. Rows corresponding to edges in the same component are
identical; keep one row per nonempty component to obtain $M$.
Its columns with two $1$'s have their nonzero entries in different row classes $C_1$ and $C_2$, so changing the signs of the rows in $C_2$ makes each column have one $1$ and one
$-1$. Hence the matrix is totally unimodular. The remaining columns have at most one $1$, so $M$ is totally unimodular as well.
Also repeating rows and adjoining column negatives preserve total unimodularity.
Hence $\Omega_{CC}$ is a unimodular exchange system.
\end{proof}

\section{Proof of Proposition \ref{prop:DSN}}

\begin{proof}
Let $M$ be the matrix whose columns are the vectors in $\Omega_{DSN}$.
Consider any linearly independent vectors $M_v$, $v\in W$, taken from the columns from $M$.
Suppose
$\sum_{v\in W}\alpha_vM_v\in\mathbb Z^n$, where
$\alpha_v\in\mathbb R$. Set $\alpha_v=0$ for $v\notin W$.
Then $\alpha_u-\alpha_v\in\mathbb Z$ for every arc $e=(u,v;r)\in A$.

The columns in each connected component of the underlying undirected network sum to the $n$-vector of zeros, so independence ensures a vertex outside $W$ in each component.
The coefficient of the vertex is zero by assumption. So its adjacent coefficients differ by integers; hence, all coefficients in that component are integers. Therefore, $\alpha_v\in\mathbb Z$ for every $v\in W$.
Hence, $\Omega_{DSN}$ is a unimodular exchange system.
\end{proof}

\end{document}